\documentclass[11pt]{article}
\usepackage[dvipsnames]{xcolor}
\usepackage[margin=2.5cm]{geometry}
\usepackage{authblk,abstract}
\usepackage{graphicx,caption,booktabs,cite}
\usepackage{mathtools,amssymb,amsthm}
\usepackage[utf8]{inputenc}
\usepackage{enumitem}
\usepackage[all]{xy}
\usepackage{simpler-wick}
\usepackage{mathrsfs}
\usepackage{tikz}
\usepackage{dsfont}
\usepackage{physics}
\usetikzlibrary{arrows.meta,decorations.pathreplacing}
\usetikzlibrary{decorations.markings}

\usepackage[english]{babel}
\definecolor{purple}{rgb}{0.4,.2,0.7}
\usepackage[hyperfootnotes=true,colorlinks=true,linkcolor=blue,
            citecolor=purple,urlcolor=black]{hyperref}
\numberwithin{equation}{section}
\begin{document}
\global\long\def\aad{(a\tilde{a}+a^{\dagger}\tilde{a}^{\dagger})}%

\newcommand{\mbc}{\mathbb{C}}
\newcommand{\ads}{\text{AdS}}
\newcommand{\mh}{\mathcal{H}}
\newcommand{\ntot}{n_{\text{tot}}}
\newcommand{\open}
{\mathcal{H}^{\text{open}}_0}
\newcommand{\mbp}{\mathbb{P}}
\newcommand{\midarrow}{\tikz \draw[-triangle 90] (0,0) -- +(.1,0);}
\newcommand{\td}{\tilde{\Delta}}
\newcommand{\phiLm}{\Phi^{(L)}_{\Delta_V,-}}
\newcommand{\phiLp}{\Phi^{(L)}_{\Delta_V,+}}
\newcommand{\su}{\widetilde{SU(1,1|1)}}
\newcommand{\mpsi}{\mathbf{\Psi}}
\newcommand{\mphi}{\mathbf{\Phi}}
\newcommand{\scL}{\mathcal{H}^{\rm sch}_L}
\newcommand{\scR}{\mathcal{H}^{\rm sch}_R}

\global\long\def\ad{{\rm ad}}%

\global\long\def\bij{\langle ij\rangle}%

\global\long\def\df{\coloneqq}%

\global\long\def\bs{b_{\alpha}^{*}}%

\def\JX#1{{\color{purple}{[#1]}}}
\def\jx#1{{\color{purple}{[#1]}}}

\global\long\def\dd{{\rm d}}%

\global\long\def\dg{{\rm {\rm \dot{\gamma}}}}%

\global\long\def\ddt{\frac{{\rm d^{2}}}{{\rm d}t^{2}}}%

\global\long\def\ddg{\nabla_{\dot{\gamma}}}%

\global\long\def\del{\mathcal{\delta}}%

\global\long\def\Del{\Delta}%

\global\long\def\dtau{\frac{\dd^{2}}{\dd\tau^{2}}}%

\global\long\def\ul{U(\Lambda)}%

\global\long\def\udl{U^{\dagger}(\Lambda)}%

\global\long\def\dl{D(\Lambda)}%

\global\long\def\da{\dagger}%

\global\long\def\id{{\rm id}}%

\global\long\def\ml{\mathcal{L}}%

\global\long\def\mm{\mathcal{\mathcal{M}}}%

\global\long\def\mf{\mathcal{\mathcal{F}}}%

\global\long\def\kpp{k^{\prime}}%

\global\long\def\lr{\leftrightarrow}%
\newcommand{\me}{\mathcal{E}}
\global\long\def\lf{\leftrightarrow}%

\global\long\def\ma{\mathcal{A}}%

\global\long\def\mb{\mathcal{B}}%

\global\long\def\md{\mathcal{D}}%

\global\long\def\mbr{\mathbb{R}}%

\global\long\def\mbz{\mathbb{Z}}%

\global\long\def\mh{\mathcal{\mathcal{H}}}%

\global\long\def\mi{\mathcal{\mathcal{I}}}%

\global\long\def\ms{\mathcal{\mathcal{\mathcal{S}}}}%

\global\long\def\mg{\mathcal{\mathcal{G}}}%

\global\long\def\mfa{\mathcal{\mathfrak{a}}}%

\global\long\def\mfb{\mathcal{\mathfrak{b}}}%

\global\long\def\mfb{\mathcal{\mathfrak{b}}}%

\global\long\def\mfg{\mathcal{\mathfrak{g}}}%

\global\long\def\mj{\mathcal{\mathcal{J}}}%

\global\long\def\mk{\mathcal{K}}%

\global\long\def\mmp{\mathcal{\mathcal{P}}}%

\global\long\def\mn{\mathcal{\mathcal{\mathcal{N}}}}%

\global\long\def\mq{\mathcal{\mathcal{Q}}}%

\global\long\def\mo{\mathcal{O}}%

\global\long\def\qq{\mathcal{\mathcal{\mathcal{\quad}}}}%

\global\long\def\ww{\wedge}%

\global\long\def\ka{\kappa}%

\global\long\def\nn{\nabla}%

\global\long\def\nb{\overline{\nabla}}%

\global\long\def\pathint{\langle x_{f},t_{f}|x_{i},t_{i}\rangle}%

\global\long\def\ppp{p^{\prime}}%

\global\long\def\qpp{q^{\prime}}%

\global\long\def\we{\wedge}%

\global\long\def\pp{\prime}%

\global\long\def\sq{\square}%

\global\long\def\vp{\varphi}%

\global\long\def\ti{\widetilde{}}%

\global\long\def\wg{\widetilde{g}}%

\global\long\def\te{\theta}%

\global\long\def\tr{{\rm Tr}}%

\global\long\def\ta{{\rm \widetilde{\alpha}}}%

\global\long\def\sh{{\rm {\rm sh}}}%

\global\long\def\ch{{\rm ch}}%

\global\long\def\Si{{\rm {\rm \Sigma}}}%

\global\long\def\si{{\rm {\rm \sigma}}}%

\global\long\def\sch{{\rm {\rm Sch}}}%

\global\long\def\vol{{\rm {\rm {\rm Vol}}}}%

\global\long\def\reg{{\rm {\rm reg}}}%

\newcommand{\zb}{\bar{z}}
\newcommand{\be}{\begin{equation}}
\newcommand{\ee}{\end{equation}}
\newcommand{\tx}{\text}
\newcommand{\tb}{\textbf}
\newcommand{\ra}{\rangle}
\newcommand{\la}{\langle}
\newcommand{\aux}{\mathcal{H}_{\rm aux}}

\title{\LARGE\bfseries Towards a Complete Solution of  $\mathcal{N}=2$ Supersymmetric\\
       Double-Scaled SYK with Matter}
\author{Jiuci Xu}
\affil{Center for Theoretical Physics - a Leinweber Institute,\\
       Massachusetts Institute of Technology, Cambridge, MA 02139, USA}
\affil{\normalfont\small\href{mailto:jiucixu@mit.edu}{\texttt{jiucixu@mit.edu}}}
\date{}
\maketitle

\begin{abstract}
The $\mathcal N=2$ double-scaled SYK model with matter offers a tractable setting for studying BPS black hole microstates. We show that the Hilbert space for any fixed sequence of neutral matter insertions decomposes into a direct sum of one-particle sectors. For a single neutral insertion, we determine the exact joint spectrum of the left and right boundary Hamiltonians. In addition to the fully BPS ground state and the continuum with $E_L,E_R>0$, we find families of half-BPS states with zero energy on one boundary and a gapped continuum on the other. Using an auxiliary $\mathcal N=2$ quantum mechanics, we derive the fully BPS and half-BPS spectral weights and compute exact two-point and crossed four-point functions with BPS and finite-energy boundary conditions. We use these correlators to study adiabatic transport of BPS states in coupling space. Although generic neutral matter insertions break supersymmetry, we construct supersymmetry-preserving deformations with the same transition amplitudes between BPS states and the continuum. The half-BPS states encode these amplitudes and allow us to compute the exact second moment of the non-Abelian Berry curvature per BPS state. In the Schwarzian limit, we construct a unitary map matching both boundary Hamiltonians and the length operator in the scalar one-particle sector to their counterparts in $\mathcal N=2$ Jackiw--Teitelboim supergravity coupled to matter. We predict the curvature moment on the super-JT disk for two independent, normalized neutral operators. Motivated by exactly marginal deformations of $\mathcal N=4$ super Yang--Mills theory, we consider two operators of infrared dimension one. Near the edge of the BPS window, the curvature moment is dominated by excitations at the gap scale and grows as the inverse cube of the gap for any fixed positive operator dimensions.
\end{abstract}
\clearpage

\setcounter{tocdepth}{2}
{%
  \small
  \setlength{\parskip}{0pt}
  \let\origaddvspace\addvspace
  \renewcommand{\addvspace}[1]{\origaddvspace{.5em}}
  \tableofcontents
}
\clearpage

\section{Introduction}

A supersymmetric black hole with a macroscopic horizon has an
exponentially large number of microstates even at zero temperature.
At fixed charges these states saturate the same BPS bound and
have exactly the same energy. Counting them has led to precise
tests of black hole thermodynamics~\cite{Strominger:1996entropy},
including recent calculations of the supersymmetric index and
the dimension of the BPS Hilbert space from the gravitational
path integral~\cite{Iliesiu:2022counting,Boruch:2023microstates}.

The same degeneracy makes it difficult to tell whether BPS
black holes are chaotic. At finite temperature, one expects
nearby energy levels in a given symmetry sector to exhibit the
level repulsion characteristic of random matrices~\cite{Cotler:2016fpe}.
Within the BPS subspace all energy spacings vanish, and time
evolution gives every state the same phase.

One proposal is to look for level repulsion in the spectrum
of $POP$, where $P$ projects onto the BPS subspace and $O$ is
a simple Hermitian operator~\cite{Lin:2022notime,Lin:2022zxd}.
The spectral form factor of $POP$ reveals when random matrix
correlations set in, with time conjugate to the eigenvalues
of $POP$. This onset time appears to grow with system size
in several BPS sectors with horizonless bulk descriptions.
For BPS black holes with a macroscopic horizon, it is conjectured
to remain of order one~\cite{Chen:2024bpschaos}.

A complementary approach is to study adiabatic transport in
the space of supersymmetry-preserving deformations. Even when
the BPS energies and degeneracy are protected, the BPS subspace
can move within the full Hilbert space as the couplings vary.
After an adiabatic cycle the Hamiltonian returns to its initial
value, yet a black hole can return in a different superposition
of BPS microstates~\cite{Wilczek:1984zee,deBoer:2008berry}.
For an infinitesimal loop in the plane of two deformations $V$
and $W$, the non-Abelian Berry curvature $F_{VW}$ gives the
generator of this rotation per unit area.
Level repulsion in the spectrum of the Hermitian operator
$iF_{VW}$ has been proposed as a diagnostic of BPS
chaos~\cite{Chen:2026berry}.

These two diagnostics of chaos involve different matrix elements.
Consider a smooth family of supersymmetric Hamiltonians $H(x)$
with an isolated BPS subspace of fixed dimension, and measure
energies relative to the BPS bound. For a BPS state $|a\rangle$
and a deformation $V=\partial_x H$, differentiating
$H|a\rangle=0$ gives
\begin{equation}
 P V P=0,\qquad
 \langle n|\partial_x a\rangle
 =-\frac{\langle n|V|a\rangle}{E_n},\qquad E_n>0 .
 \label{eq:intro-variation}
\end{equation}
Thus a state that remains BPS throughout the transport can acquire
components along excited states of the \emph{original} Hamiltonian.
The corresponding curvature $F_{VW}$ compares the two orders in which $V$ and $W$ matter insertions connect
a pair of BPS states through these excitations. The weight
$E_n^{-2}$ of each intermediate state enhances the contribution
from just above the gap. To quantify the adiabatic response, we
compute the second moment per BPS state,
$\operatorname{Tr}_{\rm BPS}(F_{VW}F_{VW}^\dagger)/D_{\rm BPS}$,
where $D_{\rm BPS}=\operatorname{Tr} P$. This requires
four-point functions with alternating BPS and positive-energy
boundary segments~\cite{Lin:2026constrained}.

In this paper we compute these correlators exactly in the
double-scaling limit of the $\mathcal N=2$ supersymmetric
Sachdev--Ye--Kitaev (SYK) model. We solve for the joint spectrum
of the left and right Hamiltonians in the presence of a neutral
matter insertion. In particular, we find families of
\emph{half-BPS states} with zero energy on one boundary and
positive energy on the other. Their wavefunctions encode the
transitions in \eqref{eq:intro-variation}.

The $\mathcal N=2$ SYK model has an exponentially large number
of supersymmetric ground states and a low-energy description
in terms of the $\mathcal N=2$ super-Schwarzian
theory~\cite{Fu:2016syk,Stanford:2017localization}. The same
theory describes quantum fluctuations of the $\mathrm{AdS}_2$
throat of certain $1/16$-BPS black holes in $\mathrm{AdS}_5\times S^5$,
dual to heavy states of $\mathcal N=4$ super Yang--Mills theory
(SYM)~\cite{Boruch:2022ads5}. In the charge sectors of interest,
a gap separates the BPS states from the near-BPS continuum.
Euclidean evolution for times much longer than the inverse gap
projects onto the BPS subspace~\cite{Lin:2022notime,Lin:2022zxd}.
For the second moment of $F_{VW}$, we impose this projection on
two opposite boundary segments and sum over positive-energy states
on the other two. At fixed $R$-charge $j$, pairing $V$ with $V$
and $W$ with $W$ gives the uncrossed and crossed configurations
\begin{equation}\label{eq:intro-curvature-disks}
 \frac{\overline{\operatorname{Tr}_{\rm BPS}
 (F_{VW}F_{VW}^\dagger)}}{2\,\overline{D_{\rm BPS}}}
 =
 \underbrace{
 \begin{tikzpicture}[baseline=-0.55ex]
  \draw (0,0) circle (1);
  \draw[red,thick] (-1,0) arc (-90:0:1);
  \draw[blue,thick] (1,0) arc (90:180:1);
  \node at (0,1.24) {$V$};
  \node at (1.26,0) {$W$};
  \node at (0,-1.24) {$W$};
  \node at (-1.26,0) {$V$};
  \node[above left,inner sep=2pt] at (135:1) {\small BPS};
  \node[above right,inner sep=2pt] at (45:1) {\small $E>0$};
  \node[below right,inner sep=2pt] at (315:1) {\small BPS};
  \node[below left,inner sep=2pt] at (225:1) {\small $E>0$};
 \end{tikzpicture}
 }_{\textstyle\mathcal T_{q,j}}
 -\operatorname{Re}\,
 \underbrace{
 \begin{tikzpicture}[baseline=-0.55ex]
  \draw (0,0) circle (1);
  \draw[blue,thick] (-1,0) -- (1,0);
  \draw[red,thick] (0,1) -- (0,-1);
  \node at (0,1.24) {$V$};
  \node at (1.26,0) {$W$};
  \node at (0,-1.24) {$V$};
  \node at (-1.26,0) {$W$};
  \node[above left,inner sep=2pt] at (135:1) {\small BPS};
  \node[above right,inner sep=2pt] at (45:1) {\small $E>0$};
  \node[below right,inner sep=2pt] at (315:1) {\small BPS};
  \node[below left,inner sep=2pt] at (225:1) {\small $E'>0$};
 \end{tikzpicture}
 }_{\textstyle\mathcal X_{q,j}}\, .
\end{equation}
The overline denotes the disorder average. In the uncrossed disk,
the two positive-energy segments share the same energy and give
a weight $E^{-4}$. In the crossed disk, their energies vary
independently and the weight is $1/(E^2 E'^2)$.

In the double-scaling limit, we can compute how the disorder-averaged
four-point function depends on both continuum energies. Individual
levels of the finite-$N$ spectrum are no longer resolved.
The Hamiltonian is $H=\{Q,Q^\dagger\}$,
where $Q$ is a random homogeneous polynomial of odd degree $p$ in
$N$ complex fermions. We take
\begin{equation}
 N,p\longrightarrow\infty,\qquad
 \lambda=\frac{2p^2}{N}\ \text{fixed},\qquad q=e^{-\lambda}.
 \label{eq:intro-double-scaling}
\end{equation}
In double-scaled SYK (DSSYK), disorder averaging pairs the
random couplings. Drawing each pair as a chord gives a diagram
whose weight factorizes over pairs of chords in the
limit \eqref{eq:intro-double-scaling}~\cite{Cotler:2016fpe,
Berkooz:2018qkz,Berkooz:2018jqr}.\footnote{For
a review of DSSYK, see~\cite{Berkooz:2024review}. For further
work on chord dynamics, correlators and operator algebras,
see~\cite{Rabinovici:2023yex,Goel:2023svz,Okuyama:2023oneloop,
Okuyama:2024yya,xu2024von,Aguilar-Gutierrez:2025dictionary,
Aguilar-Gutierrez:2025sectors,Cao:2025island,Rajgadia:2026emergent,
Dong:2026wedge}. Recent developments include quantum groups and
bulk geometry~\cite{Berkooz:2022mfk,Blommaert:2023opb,Almheiri:2024ayc,
Almheiri:2024xtw,Belaey:2025edge,vanderHeijden:2025quantum,
Schouten:2025DSSYK}, dilaton gravity~\cite{Blommaert:2023wad,
Blommaert:2024hologram,Bossi:2024oneloop,Blommaert:2025wormholes,
Cui:2025gluing}, connections to Schur indices~\cite{Gaiotto:2024schur,
Lewis:2025schur,Berkooz:2025class}, deformations of
DSSYK~\cite{Aguilar-Gutierrez:2026askey} and proposals for de Sitter
holography~\cite{Lin:2022nss,Narovlansky:2023lfz,Milekhin:2023bjv,
Milekhin:2024vbb,Tietto:2025observer,Okuyama:2025dsjt,
Narovlansky:2025microscopic,Blommaert:2025collective,
Marini:2026soft,Blommaert:2026quantization,Marini:2026shockwave}.}
In the supersymmetric model, the orientation of a chord
distinguishes its $Q$ and $Q^\dagger$ endpoints. This description
has yielded the exact density of states and two-point
function~\cite{Berkooz:2020xne}, as well as the BPS wormhole
wavefunction and the superchord algebra in the presence of
matter~\cite{Boruch:2023bte}. For a related study of the BPS
wormhole length, see~\cite{Aguilar-Gutierrez:2025bps}.

A cut through a chord diagram prepares a two-sided
state~\cite{Lin:2022rbf,Lin_2023}. We consider neutral matter
operators $V$ and $W$ of weights $\Delta_V$ and $\Delta_W$,
respectively. Both contain equal numbers of fermions and their
conjugates. They preserve $U(1)_R$ charge but generically break
supersymmetry. Either insertion can therefore take a BPS state into the
continuum within the same charge sector.
Contracting two such insertions gives a matter chord.
The particle number counts the matter chords crossing the cut.
Without matter the boundary Hamiltonians coincide. A single open
matter chord allows the two boundaries to carry different energies.

We show that for generic weights the Hilbert space of any fixed
sequence of ordered neutral insertions decomposes into an orthogonal
sum of irreducible one-particle representations of the superchord
algebra. Both boundary Hamiltonians $H_L$ and $H_R$
preserve each summand. The supercharge chords between successive
insertions determine the effective weights and fermion parity.
An imbalance of orientations can give a charged representation
even for two neutral insertions. Equation~\eqref{eq:mpchord-character}
gives the multiplicities.

For a single insertion $V$ of weight $\Delta_V>0$, we find a simple
family of seed states labeled by the chord levels on either
side of the insertion. Their $Q_LQ_R$ descendants close under
both Hamiltonians, giving two recursion relations for the joint
wavefunctions. The energy bands on either side are independent
of $\Delta_V$. The weight controls how the two energies are
correlated in the joint spectral measure.

The continuum with $E_L,E_R>0$ exists for any real eigenvalue
$j$ of the difference $J_L-J_R$ of the two boundary $R$-charges.
Normalizability of the BPS wormhole selects the window $|j|<1$.
For a given $V$ and $j$ in this window, the neutral one-particle
sector contains a unique fully BPS chord state with $E_L=E_R=0$.
Together with two half-BPS branches, it exhausts the spectrum
with one specified boundary held at zero energy,
as shown in \eqref{eq:one-bps-resolution}.%
\footnote{Holding $j$ fixed as $N$ grows tracks the BPS window
as it moves in fermion number. At fixed fermion number and
fixed $p$, a state eventually leaves this window, an example of
fortuity~\cite{Chang:2024covering,Chang:2024fortuity}.}

The BPS states are only formally supercharge descendants.
Their seeds have divergent norm, so the usual argument that a
$Q$-exact BPS state has zero norm fails. A cutoff on the number
of open chords reveals a finite boundary term. To evaluate it,
we construct an isometry that factorizes the seed inner product
in an auxiliary $\mathcal N=2$ quantum mechanics. The resulting
spectral weights separate the exact two-point function into
transitions within the BPS subspace and transitions to the
continuum, with the sum rule \eqref{eq:half-bps-2pt-sum-rule}.

The same one-particle states suffice for crossed four-point
functions. Cutting along the $W$ chord leaves the $V$ chord open.
Up to the mutual crossing weight, the closed $W$ chord inserts
$q^{\Delta_W\widehat N}=e^{-\Delta_W\hat\ell}$,
where $\widehat N$ counts open supercharge chords and
$\hat\ell=\lambda\widehat N$ is the length
operator~\cite{xu2024chord,Aguilar-Gutierrez:2025mxf}. We
express the answers for four BPS segments and for two adjacent
or opposite BPS segments in terms of the $U_q(\mathfrak{su}(1,1))$
$6j$-symbol of bosonic DSSYK~\cite{Berkooz:2018jqr}. Opposite
BPS segments pair a left half-BPS bra with a right half-BPS
ket, retaining both excitation energies needed for the curvature.

In the Schwarzian limit $q\to1^-$ near the lower spectral edge,
we construct a unitary map between the one-particle seed
subspace and the invariant scalar component
of $\mathcal N=2$ Jackiw--Teitelboim (JT) supergravity coupled
to a long $\su$ matter multiplet with a neutral superprimary
of dimension $\Delta_V$~\cite{PeningtonWitten:2024superJT}.
The same map matches both boundary Hamiltonians and identifies
the renormalized chord length $l_L+l_R$ with the wormhole length
$2\rho$. The crossed correlator thus measures the response of the
wormhole length to a matter insertion.

To apply these results to the Berry curvature, we must distinguish
a neutral matter insertion from a supersymmetry-preserving deformation.
Adding the matter operator directly to the Hamiltonian can split the BPS
degeneracy. By conjugating the Hamiltonian and supercharges
together, we construct deformations that preserve supersymmetry
and reproduce the matrix elements of the matter operators between
BPS states and the continuum. We then compute the second moment
per BPS state exactly at finite $q$. The two orderings of the
deformations enter $F_{VW}$ with opposite signs, giving the relative
minus sign between the two disks in \eqref{eq:intro-curvature-disks}.

Taking the Schwarzian limit at fixed $j$, we predict the curvature
moment on the super-JT disk for two independent, normalized neutral
matter operators. In units $2C_{\rm Sch}=1$ the gap is
$\mathcal E_{\rm gap}=(1-|j|)^2/16$. As $|j|\to1^-$, the second
independent continuum integral in the crossed disk suppresses its
contribution relative to the uncrossed disk by a factor of order
$\sqrt{\mathcal E_{\rm gap}}$.

The uncrossed configuration therefore fixes the leading dependence
of the curvature moment on the gap. For any fixed $\Delta_V,\Delta_W>0$,
the moment grows as $\mathcal E_{\rm gap}^{-3}$ with the coefficient
in \eqref{eq:berry-edge}. The root-mean-square change in a BPS state
vector per unit area of an infinitesimal loop thus grows as
$\mathcal E_{\rm gap}^{-3/2}$.

The case $\Delta_V=\Delta_W=1$ is motivated by the adiabatic
transport of $1/16$-BPS states along the conformal manifold of
$\mathcal N=4$ SYM~\cite{Chen:2026berry}. Varying the complex
gauge coupling sources the axion and dilaton, whose homogeneous
modes have infrared dimension one in the black hole
throat~\cite{DHoker:1999axion,Ezroura:2024spectrum}.
For two independent neutral insertions of this weight, we predict
\begin{equation}
 \mathcal M^{\rm JT}_j(1,1)
 \sim \frac{5}{128\,\mathcal E_{\rm gap}^{\,3}}
 =\frac{160}{(1-|j|)^6},\qquad |j|\to1^- .
\end{equation}
This limit compares different charge sectors. The $\mathrm{AdS}_5$
black holes considered here remain in the $j=0$ sector as the SYM
coupling varies, so we also give the finite-gap expression for
$\mathcal M^{\rm JT}_0(1,1)$. Computing the corresponding moment
in SYM requires matching the transition amplitudes from BPS states
to the continuum for the two marginal operators. Their infrared
dimensions alone determine neither the normalization of these
amplitudes nor the relations imposed by supersymmetry. We leave
this matching to future work.

At strictly infinite $N$, our calculation determines the scale of
the response to the chosen insertions but cannot resolve level
repulsion in the curvature spectrum.

\paragraph{Organization of the paper.}
Section~\ref{sec:chords} reviews how the chord description emerges
in the double-scaling limit and how the boundary supercharges act
in the presence of matter. In Section~\ref{sec:multiparticle}, we
show that each multiparticle sector decomposes into one-particle
representations preserved by both boundary Hamiltonians.
Section~\ref{sec:finite-energy} reviews the spectrum without matter
and determines the joint positive-energy spectrum of $H_L$ and $H_R$
for a single neutral insertion. In Section~\ref{sec:bps-spectrum},
we construct the half-BPS and fully BPS states by imposing zero
energy on one or both boundaries and determine their spectral
weights. Section~\ref{sec:correlators} uses these states to compute
exact two-point and crossed four-point functions at finite $q$.
Section~\ref{sec:schwarzian} takes the Schwarzian limit and constructs
a unitary map that matches both Hamiltonians and the wormhole length
to their counterparts in the scalar sector of super-JT gravity.
Section~\ref{sec:bps-berry} connects the correlators to the second
moment of the BPS Berry curvature and determines how it grows as
the gap to the continuum closes. Section~\ref{sec:outlook} summarizes
our results and discusses open questions about the underlying
quantum group, BPS black hole entropy and finite-$N$ corrections.

\section{States and algebras in $\mathcal{N}=2$  double-scaled SYK}\label{sec:chords}

We first review how disorder averaging and the double-scaling
limit lead to the chord description of $\mathcal N=2$ SYK.
The disorder average gives a sum over Wick pairings, each represented
by a chord diagram. 

We follow the superchord construction of~\cite{Boruch:2023bte}. The ordered sequence of open chords
along a cut defines a two-sided state. We review how the boundary
supercharges act on these states, first without matter and then
with an arbitrary number of ordered matter insertions. In
Section~\ref{sec:multiparticle}, we use this action to reduce the
multiparticle spectral problem to the one-particle problem.

\subsection{Double-scaling limit of $\mathcal{N}=2$ SYK}\label{sec:chord-origin}

The microscopic $\mathcal N=2$ SYK model~\cite{Fu:2016syk,Berkooz:2020xne,Boruch:2023bte}
contains $N$ complex fermions with
$\bar\psi_i=\psi_i^\dagger$, $\{\psi_i,\bar\psi_j\}=\delta_{ij}$
and $\{\psi_i,\psi_j\}=0$. For $I=\{i_1<\cdots<i_r\}$, write
$\Psi_I=\psi_{i_1}\cdots\psi_{i_r}$ and $\bar\Psi_I=\Psi_I^\dagger$.
The supercharges and Hamiltonian are
\[
 Q=\sum_{|I|=p}C_I\Psi_I,\qquad \bar Q=Q^\dagger,\qquad
 H=\{Q,\bar Q\}.
\]
We take $p$ odd, so $Q^2=\bar Q^2=0$. We also introduce a matter
operator $V$ of weight $\Delta_V$,
\[
 V=\sum_{|I|=|J|=p_V}K_{I\bar J}\Psi_I\bar\Psi_J,
 \qquad \Delta_V=\frac{p_V}{p}.
\]
The equal numbers of fermions and conjugate fermions make
$V$ neutral under $U(1)_R$ and even under fermion parity.
The couplings $C_I$ and $K_{I\bar J}$ are independent zero-mean
complex Gaussians, subject to $K_{I\bar J}^*=K_{J\bar I}$ so that
$V$ is Hermitian. We use the normalized trace
$\operatorname{tr}=2^{-N}\operatorname{Tr}$ and fix the variances so that
$\overline{\operatorname{tr}(Q\bar Q)}
=\overline{\operatorname{tr}(V^2)}=1$.

To compute a moment of $H$ and $V$, expand each $H$ in
supercharges and place the insertions around a circle in trace order.
The disorder average, denoted by an overline, gives a sum over Wick
pairings of the couplings~\cite{Boruch:2023bte,Dong:2026wedge}.
Each $C_I$ contracts only with $C_I^*$, so we draw a directed
chord from $Q$ to $\bar Q$. Contracting two insertions of $V$
gives an unoriented matter chord. Cut the disk horizontally
and read the open chords of the lower half from left to right.
We denote an upward arrow by $O$, a downward arrow by $X$, and
an open matter chord by $V$. For example, one pairing gives
\[
 \overline{\operatorname{tr}\big[(Q V\bar Q)^2\big]}
 \quad\supset\quad
 \begin{tikzpicture}[baseline=-0.5ex,scale=1.05]
  \draw[thick] (0,0) circle (1);
  \draw[thick,decoration={markings,mark=at position 0.32 with
    {\arrow{Stealth}}},postaction={decorate}] (225:1)--(135:1);
  \draw[thick,decoration={markings,mark=at position 0.68 with
    {\arrow{Stealth}}},postaction={decorate}] (45:1)--(315:1);
  \draw[blue,thick] (270:1)--(90:1);
  \draw[dashed,gray] (-1.18,0)--(1.18,0);
  \node at (225:1.32) {$Q$};
  \node at (135:1.32) {$\bar Q$};
  \node at (45:1.32) {$Q$};
  \node at (315:1.32) {$\bar Q$};
  \node[blue] at (90:1.32) {$V$};
  \node[blue] at (270:1.32) {$V$};
 \end{tikzpicture}
 \quad\xrightarrow{\ \text{lower half}\ }\quad
 |O\,V\,X\rangle .
\]

In the double-scaling limit \eqref{eq:intro-double-scaling} at fixed
$\Delta_V$, the weight of a diagram factorizes over pairs of chords.
Indeed, for any fixed moment, the sizes of the pairwise intersections
of the index sets become independent Poisson variables, while the
probability of a triple overlap vanishes. For two supercharge chords the mean
overlap is $p^2/N=\lambda/2$. If the chords cross, a shared index
$i$ would give two consecutive $\psi_i$'s or $\bar\psi_i$'s after
anticommuting the other fermions past them. The trace then vanishes.
The probability of no overlap is $e^{-\lambda/2}=q^{1/2}$, and
exchanging two odd strings gives the crossing weight $-q^{1/2}$.
For a supercharge chord crossing $V$, the index set of
the supercharge must be disjoint from both sets of $p_V$ indices
in $V$. Since $V$ is even, the crossing weight is
$e^{-2pp_V/N}=q^{\Delta_V}$ for either orientation.

We define a second neutral matter operator $W$ in the same way, with
independent couplings and weight $\Delta_W=p_W/p$. Denote the
index sets of $V$ and $W$ by $(I_V,J_V)$ and $(I_W,J_W)$,
respectively. In the crossed ordering
$VWVW$, the fermions at a shared index $i$ occur in the order
$\psi_i\psi_i\bar\psi_i\bar\psi_i$ or
$\psi_i\bar\psi_i\bar\psi_i\psi_i$, up to exchanging $\psi_i$
and $\bar\psi_i$. Both products vanish by nilpotency. Thus
neither index set of $V$ can overlap either index set of $W$.
The four intersection sizes
\[
 |I_V\cap I_W|,\qquad |I_V\cap J_W|,\qquad
 |J_V\cap I_W|,\qquad |J_V\cap J_W|
\]
are independent Poisson variables, each of mean $p_Vp_W/N$.
For disjoint supports the two even strings commute and the
trace factorizes. Overlaps internal to either operator are absorbed
in its two-point normalization. The crossing weight is therefore
the probability that all four intersections are empty,
\[
 e^{-4p_Vp_W/N}=q^{2\Delta_V\Delta_W}.
\]

\subsection{The bulk Hilbert space and superchord algebra}

We first consider cuts with no open matter chords. The letters
$O$ and $X$ must then alternate.
Indeed, two consecutive $O$'s or two consecutive $X$'s give a
null state by $Q^2=\bar Q^2=0$. We therefore label a nonempty
word by the number $n$ of complete pairs and by its first and
last letters,
\be\label{eq:states}
\begin{split}
&|n,\mathrm{OX}\rangle=|\overbrace{\mathrm{OXOX}\cdots\mathrm{OX}}^{n\text{ pairs of OX }}\rangle,\qq|n,\mathrm{XO}\rangle=|\overbrace{\mathrm{XOXO}\cdots\mathrm{XO}}^{n\text{ pairs of XO }}\rangle,\\
&|n,\mathrm{XX}\rangle=|\overbrace{\mathrm{XOXO}\cdots\mathrm{XO}}^{n\text{ pairs of XO }}\text{X}\rangle,\qq|n,\mathrm{OO}\rangle=|\overbrace{\mathrm{OXOX}\cdots\mathrm{OX}}^{n\text{ pairs of OX }}\text{O}\rangle.
\end{split}
\ee
The first row contains $2n$ open chords and the second contains
$2n+1$. Since each open supercharge chord is fermionic, these
states have even and odd fermion parity, respectively. At $n=0$,
the two even labels denote the same empty word
$|\Omega\rangle\equiv|\varnothing\rangle$, while $|0,XX\rangle$
and $|0,OO\rangle$ denote the single letters $X$ and $O$.

We represent a ket by the lower half of a chord diagram. For
example, $n$ pairs of alternating $O$ and $X$ chords give
\be
|n, OX \rangle = \begin{tikzpicture}[baseline={([yshift=-0.1cm]current bounding box.center)},scale=1]
    \draw[thick] (0,-0.5) arc (0:-180: 2);
    \draw[thick,-] (-3.85,-1.236) -- (-3.85,-1) node {$\uparrow$} -- (-3.85, -0.5);  
    \draw[thick,-] (-3.68,-1.55) -- (-3.68,-1) node {$\downarrow$} -- (-3.68, -0.5); 
    \draw[thick,-] (-3.458,-1.87) -- (-3.458,-1) node  {$\uparrow$} -- (-3.458, -0.5); 
    \draw[thick,-] (-3.27,-2.04) -- (-3.27,-1) node {$\downarrow$} -- (-3.27,-0.5); 
    \node at (-2 ,-1) {$\cdots$};
    \draw[thick,-] (-0.92,-2.19) -- (-0.92,-1) node {$\uparrow$} -- (-0.92, -0.5); 
    \draw[thick,-] (-0.72,-2.04) -- (-0.72,-1) node {$\downarrow$} -- (-0.72, -0.5);  
    \draw [thick, decorate, decoration={brace, amplitude=10pt}] (-4,-0.4) -- (0,-0.4);
    \node at (-2,-0.2) [above,font=\small\sffamily]{$n$ pairs of up and down chords};
\end{tikzpicture}  .
\ee
The upper half represents a bra. To compute the inner product,
we join the open chords across the cut in all ways that preserve
their orientation. Thus an $O$ in the ket can join only an $O$
in the bra, and likewise for $X$. We sum over the resulting
diagrams. The weight of each diagram is the product of the
following factors over all unordered pairs of chords.
\begin{itemize}
    \item Two crossing chords contribute $-q^{1/2}$.
    \item Two noncrossing chords with the same orientation
    contribute $q^{1/2}$.
    \item Two noncrossing chords with opposite orientations
    contribute $q^{-1/2}$.
\end{itemize}
To compare the orientations of two noncrossing chords, slide
their endpoints along the boundary until the chords coincide,
without letting the chords cross. The arrows then either agree
or oppose one another. In the following example, $\simeq$
denotes this deformation. The arrows point in opposite
directions, giving
\be
\begin{tikzpicture}[baseline={([yshift=-0.1cm]current bounding box.center)},scale=1]
    \draw[black] (0,0) circle (1);
    \draw[thick, decoration={markings, mark=at position 0.6 with {\arrow{Stealth}}}, postaction={decorate}]
        (-1,0) .. controls (-0.45,-0.45) .. (0,-1);
    \draw[thick, decoration={markings, mark=at position 0.6 with {\arrow{Stealth}}}, postaction={decorate}]
        (0.5,-0.866) .. controls (0.8,-0.2) .. (1,0);
\end{tikzpicture}  \simeq \begin{tikzpicture}[baseline={([yshift=-0.1cm]current bounding box.center)},scale=1]
    \draw[black] (0,0) circle (1);
    \draw[thick, decoration={markings, mark=at position 0.6 with {\arrow{Stealth}}}, postaction={decorate}]
        (-1,0) .. controls (-0.45,-0.45) .. (0,-1);
    \draw[thick, decoration={markings, mark=at position 0.6 with {\arrow{Stealth}}}, postaction={decorate}]
        (0,-1) .. controls (-0.25,-0.25) .. (-1,0);
\end{tikzpicture}
= q^{-1/2}.
\ee
For a diagram with four chords, we must account for all six
pairs. Consider the example
\be
\begin{tikzpicture}[baseline={([yshift=-0.1cm]current bounding box.center)},scale=1]
    \draw[black] (0,0) circle (1);
    \draw[thick, decoration={markings, mark=at position 0.4 with {\arrow{Stealth}}}, postaction={decorate}]
        (-1,0) .. controls (-0.45,-0.45) .. (0,-1);
    \draw[thick, decoration={markings, mark=at position 0.6 with {\arrow{Stealth}}}, postaction={decorate}]
        (0.259,-0.966) -- (-0.85,0.45);
    \draw[thick, decoration={markings, mark=at position 0.6 with {\arrow{Stealth}}}, postaction={decorate}]
        (0.5,-0.866) .. controls (0.8,-0.2) .. (1,0);
    \draw[thick, decoration={markings, mark=at position 0.6 with {\arrow{Stealth}}}, postaction={decorate}]
        (-0.707,-0.707) -- (0.95,0.26);
    \node at (-1.2,0.2) {$1$};
    \node at (-.9,0.7) {$2$};
    \node at (1.2,0.5) {$3$};
    \node at (1.2, - 0.4) {$4$};
\end{tikzpicture} = (-q^{1/2})^2 q^{-1/2} q^{1/2}= q,
\ee
where chord $3$ crosses both $1$ and $2$. The pair $(1,2)$
contributes $q^{-1/2}$ and the pair $(3,4)$ contributes
$q^{1/2}$. Chord $4$ points opposite to $1$ and in the same
direction as $2$, so the factors from $(1,4)$ and $(2,4)$
cancel.

A nonzero inner product requires the same numbers of $O$ and
$X$ chords on both sides of the cut. In particular, words of
different lengths are orthogonal, but $|n,OX\rangle$ and
$|n,XO\rangle$ can have a nonzero overlap. With the inner
product just described, the open-chord Hilbert space is
\be
\open=\bigoplus_{n=0}^{\infty}\operatorname{span}
\{|n,XO\rangle,|n,OX\rangle,|n,XX\rangle,|n,OO\rangle\}.
\ee
The subscript $0$ denotes the absence of matter. For now we
record only the chords that meet the cut. We will account for
chords that have already closed when we construct the supercharges.

A left creation operator prepends a letter to the word. For
example, adding an $O$ to a word that starts and ends with $X$
gives
\be
O^{\dagger}_L |n,XX\rangle = |n+1,OX\rangle.
\ee
If the new letter coincides with the first letter of the word,
the result vanishes. For $n\geq1$ the two left creators act as
\be
O_{L}^{\da}\begin{bmatrix}|n,OX\rangle\\
|n,XO\rangle\\
|n,XX\rangle\\
|n,OO\rangle
\end{bmatrix}=\begin{bmatrix}0\\
|n,OO\rangle\\
|n+1,OX\rangle\\
0
\end{bmatrix},\quad X_{L}^{\da}\begin{bmatrix}|n,OX\rangle\\
|n,XO\rangle\\
|n,XX\rangle\\
|n,OO\rangle
\end{bmatrix}=\begin{bmatrix}|n,XX\rangle\\
0\\
0\\
|n+1,XO\rangle
\end{bmatrix}.
\ee 
On the empty word the creators simply give
$O_L^\dagger|\Omega\rangle=|0,OO\rangle$ and
$X_L^\dagger|\Omega\rangle=|0,XX\rangle$.

The adjoint operators $O_L$ and $X_L$ close an open chord from
the left. Only the two ends of an alternating word can contribute,
since deleting an interior letter would leave two identical
neighbors. Closing the leftmost $O$ crosses no other chord.
If $n_O$ and $n_X$ count the letters \emph{remaining} after
the deletion, the noncrossing pairs give $q^{(n_O-n_X)/2}$.
For a leftmost $X$ the exponent changes sign. For instance,
closing the first $O$ in $|n,OX\rangle$ leaves $n-1$ letters
$O$ and $n$ letters $X$, so
\be
O_L |n, OX \rangle = O_L \begin{tikzpicture}[baseline={([yshift=-0.1cm]current bounding box.center)},scale=0.75]
    \draw[thick] (0,-0.5) arc (0:-180: 2);
    \draw[thick,-] (-3.458,-1.87) -- (-3.458,-1) node  {$\uparrow$} -- (-3.458, -0.5); 
    \draw[thick,-] (-3.27,-2.04) -- (-3.27,-1) node {$\downarrow$} -- (-3.27,-0.5); 
    \node at (-2 ,-1) {$\cdots$};
    \draw[thick,-] (-0.92,-2.19) -- (-0.92,-1) node {$\uparrow$} -- (-0.92, -0.5); 
    \draw[thick,-] (-0.72,-2.04) -- (-0.72,-1) node {$\downarrow$} -- (-0.72, -0.5);  
    \draw [thick, decorate, decoration={brace, amplitude=10pt}] (-3.46,-0.4) -- (0,-0.4);
    \node at (-2,0) [above,font=\small\sffamily]{$n$ pairs};
\end{tikzpicture}  
=\begin{tikzpicture}[baseline={([yshift=-0.1cm]current bounding box.center)},scale=0.75]
    \draw[thick] (0,-0.5) arc (0:-180: 2);
    \draw[thick, decoration={markings, mark=at position 0.6 with {\arrow{stealth}}}, postaction={decorate}]
        (-3.458,-1.87) .. controls (-3.75,-1) .. (-4,-0.5);
    \draw[thick,-] (-3.27,-2.04) -- (-3.27,-1) node {$\downarrow$} -- (-3.27,-0.5); 
    \node at (-2 ,-1) {$\cdots$};
    \draw[thick,-] (-0.92,-2.19) -- (-0.92,-1) node {$\uparrow$} -- (-0.92, -0.5); 
    \draw[thick,-] (-0.72,-2.04) -- (-0.72,-1) node {$\downarrow$} -- (-0.72, -0.5);  
    \draw [thick, decorate, decoration={brace, amplitude=10pt}] (-3.,-0.4) -- (0,-0.4);
    \node at (-3.27,-0.6) [above,font=\small\sffamily]{$X$};
    \node at (-1.5,0) [above,font=\small\sffamily]{$n-1$ pairs};
\end{tikzpicture} 
= q^{-1/2} |n-1,XX\rangle 
.
\ee
Closing the rightmost chord from the left gives
$(-q^{1/2})^{n_O+n_X}$ because the chord crosses all the
remaining ones. If both ends of the word carry the
desired letter, we sum the two contributions. For $n\geq1$ we
obtain
\be
O_{L}\begin{bmatrix}|n,OX\rangle\\
|n,XO\rangle\\
|n,XX\rangle\\
|n,OO\rangle
\end{bmatrix}=\begin{bmatrix}q^{-1/2}|n-1,XX\rangle\\
-q^{n-1/2}|n-1,XX\rangle\\
0\\
|n,XO\rangle+q^{n}|n,OX\rangle
\end{bmatrix},\quad X_{L}\begin{bmatrix}|n,OX\rangle\\
|n,XO\rangle\\
|n,XX\rangle\\
|n,OO\rangle
\end{bmatrix}=\begin{bmatrix}-q^{n-1/2}|n-1,OO\rangle\\
q^{-1/2}|n-1,OO\rangle\\
|n,OX\rangle+q^{n}|n,XO\rangle\\
0
\end{bmatrix}.
\ee
For a single chord there is only one term,
$O_L|0,OO\rangle=X_L|0,XX\rangle=|\Omega\rangle$.
All annihilators vanish on the empty word.

A right creator appends a letter to the word. To anticommute
with the left creators, it must pass through all the letters
already present. This gives the parity factor
$(-1)^F=(-1)^{n_O+n_X}$ of the input word. For example, moving
$X_R^\dagger$ past the $2n+1$ left creators in $|n,OO\rangle$
gives
\be \label{eq:def-XR}
\begin{aligned}
X_R^{\dagger}|n, O O\rangle & =X_R^{\dagger}\left(O_L^{\dagger} X_L^{\dagger} \cdots O_L^{\dagger} X_L^{\dagger} O_L^{\dagger}\right)|\Omega\rangle \\
& =(-1)\left(O_L^{\dagger} X_L^{\dagger} \cdots O_L^{\dagger} X_L^{\dagger} O_L^{\dagger}\right) X_R^{\dagger}|\Omega\rangle \\
& =-|n+1, O X\rangle.
\end{aligned}
\ee
Following the sign convention of \cite{Boruch:2023bte}, we
include an additional minus sign for $O_R^\dagger$. Thus
$X_R^\dagger|\Omega\rangle=|0,XX\rangle$ and
$O_R^\dagger|\Omega\rangle=-|0,OO\rangle$. For $n\geq1$ the
right creators act as
\be
O_{R}^{\da}\begin{bmatrix}|n,OX\rangle\\
|n,XO\rangle\\
|n,XX\rangle\\
|n,OO\rangle
\end{bmatrix}=\begin{bmatrix}-|n,OO\rangle\\
0\\
|n+1,XO\rangle\\
0
\end{bmatrix},\quad X_{R}^{\da}\begin{bmatrix}|n,OX\rangle\\
|n,XO\rangle\\
|n,XX\rangle\\
|n,OO\rangle
\end{bmatrix}=\begin{bmatrix}0\\
|n,XX\rangle\\
0\\
-|n+1,OX\rangle
\end{bmatrix}.
\ee
For the adjoint, the parity factor acts \emph{after} deletion.
Thus
$X_R|0,XX\rangle=|\Omega\rangle$ and
$O_R|0,OO\rangle=-|\Omega\rangle$. For $n\geq1$ the right
annihilators act as
\be
O_{R}\begin{bmatrix}|n,OX\rangle\\
|n,XO\rangle\\
|n,XX\rangle\\
|n,OO\rangle
\end{bmatrix}=\begin{bmatrix}-q^{n-1/2}|n-1,XX\rangle\\
q^{-1/2}|n-1,XX\rangle\\
0\\
-q^{n}|n,XO\rangle-|n,OX\rangle
\end{bmatrix},\quad X_{R}\begin{bmatrix}|n,OX\rangle\\
|n,XO\rangle\\
|n,XX\rangle\\
|n,OO\rangle
\end{bmatrix}=\begin{bmatrix}-q^{-1/2}|n-1,OO\rangle\\
q^{n-1/2}|n-1,OO\rangle\\
q^{n}|n,OX\rangle+|n,XO\rangle\\
0
\end{bmatrix}. 
\ee
These rules give the superchord algebra. Let $\hat n_O$ and
$\hat n_X$ count the two types of open chords. We write
$\{A,B\}_r=AB+rBA$ for the deformed anticommutator, with the
order of the operators fixed as written. Commuting an annihilator
past a creator gives
\be
\begin{aligned} \label{eq:superchord-1}
&\{O_{L},O_{L}^{\da}\}_{\sqrt{q}}=\{O_{R},O_{R}^{\da}\}_{\sqrt{q}}	=q^{(\hat{n}_{O}-\hat{n}_{X})/2}, \\
&\{X_{L},X_{L}^{\da}\}_{\sqrt{q}}=\{X_{R},X_{R}^{\da}\}_{\sqrt{q}}	=q^{(\hat{n}_{X}-\hat{n}_{O})/2},\\
&\{O_{L},O_{R}^{\da}\}_{\sqrt{q}}=\{O_{R},O_{L}^{\da}\}_{\sqrt{q}}	=-q^{(\hat{n}_{O}+\hat{n}_{X})/2},\\
&\{X_{L},X_{R}^{\da}\}_{\sqrt{q}}=\{X_{R},X_{L}^{\da}\}_{\sqrt{q}}	=q^{(\hat{n}_{O}+\hat{n}_{X})/2},\\
&\{X_{L}^{\da},O_{R}\}_{\sqrt{q}}=\{X_{R}^{\da},O_{L}\}_{\sqrt{q}}=\{O_{L}^{\da},X_{R}\}_{\sqrt{q}}=\{O_{R}^{\da},X_{L}\}_{\sqrt{q}}=0.
\end{aligned}
\ee 
In the first two lines the new chord closes on the same side,
so its weight depends on the difference of the two occupation
numbers. In the next two lines it closes on the opposite side
and crosses every open chord, so only their sum enters. The
relative minus sign comes from the convention for $O_R^\dagger$.

Two creators acting at opposite ends anticommute, as do two
annihilators acting at opposite ends,
\be \label{eq:superchord-2}
\begin{aligned}
& \{X_{L},X_{R}\}	=\{O_{L},O_{R}\}=\{O_{L},X_{R}\}=\{X_{L},O_{R}\}=0,\\
& \{X_{L}^{\da},X_{R}^{\da}\}	=\{O_{L}^{\da},O_{R}^{\da}\}=\{O_{L}^{\da},X_{R}^{\da}\}=\{O_{R}^{\da},X_{L}^{\da}\}=0.
\end{aligned}
\ee 
To construct the supercharges, we must also keep track of the
chords that have closed below the cut. A newly opened chord
cannot cross any of these chords, but each still contributes
a factor $q^{1/2}$ or $q^{-1/2}$ according to its orientation.
A pair of closed chords pointing in opposite directions thus
has unit combined weight with the new chord. It suffices to
record their net orientation \cite{Boruch:2023bte},
\be
m = \#\text{left-moving closed chords} - \#\text{right-moving closed chords}.
\ee
Here left-moving and right-moving refer to the arrows on
closed chords, whereas $L$ and $R$ specify the end of the cut
at which an operator acts. A basis state in the zero-particle
sector is labeled by an open word $u$ and an integer $m$,
\be
|u,m\rangle\ \longleftrightarrow\ |u\rangle\otimes|m\rangle
\quad\text{in}\quad \open\otimes\ell^2(\mathbb Z).
\ee 
The factor $\ell^2(\mathbb Z)$ is auxiliary. When we sew the two
halves of the disk, chords that have already closed on opposite
sides of the cut still contribute pairwise weights. The chord
inner product therefore couples diagrams with different values of $m$.

The left supercharge $Q_L$ inserts the starting point of an
oriented chord at the left boundary. It can either open an
$O$ or close an existing $X$. Marking the insertion by a red
dot, we find
\be
Q_L \begin{tikzpicture}[baseline={([yshift=-0.1cm]current bounding box.center)},scale=0.5]
    \draw[thick] (0,-0.5) arc (0:-180: 2);
    \draw[thick, decoration={markings, mark=at position 0.6 with {\arrow{stealth}}}, postaction={decorate}]
    (-2,-0.5) -- (-2,-2.5);
\end{tikzpicture} 
= \begin{tikzpicture}[baseline={([yshift=-0.1cm]current bounding box.center)},scale=0.5]
    \draw[thick] (0,-0.5) arc (0:-180: 2);
    \draw[thick, decoration={markings, mark=at position 0.6 with {\arrow{stealth}}}, postaction={decorate}]
        (-3.458,-1.87) -- (-3.458,-0.5) ;
    \draw[thick, decoration={markings, mark=at position 0.6 with {\arrow{stealth}}}, postaction={decorate}]
    (-2,-0.5) -- (-2,-2.5);
    \node at (-3.458,-1.87) [circle,fill,red,inner sep=1pt]{}; 
\end{tikzpicture} 
+\begin{tikzpicture}[baseline={([yshift=-0.1cm]current bounding box.center)},scale=0.5]
    \draw[thick] (0,-0.5) arc (0:-180: 2);
    \draw[thick, decoration={markings, mark=at position 0.65 with {\arrow{stealth}}}, postaction={decorate}]
    (-3.458,-1.87) .. controls (-2.7,-1.5) ..  (-2,-2.5);
    \node at (-3.458,-1.87) [circle,fill,red,inner sep=1pt]{}; 
\end{tikzpicture}\,.
\ee
An $O$ opened on the left has the opposite orientation to each
left-moving chord below the cut and the same orientation as
each right-moving one. Their combined weight is $q^{-m/2}$.
Closing an $X$ on the left instead produces a right-moving
chord and decreases $m$ by one. We include the interaction with
previously closed chords when a chord opens and update $m$
when it closes, so each pair is counted once. This gives
\be
Q_{L}=q^{-\hat{m}/2}O_{L}^{\da}+\tilde{\beta}X_{L},
\ee
where $\tilde\beta$ and $\tilde\beta^\dagger$ shift the
closed-chord label by one unit,
\be
\tilde{\beta}|m\rangle  = |m-1\rangle,\quad \tilde{\beta}^\da |m\rangle = |m+1\rangle, \quad q^{\hat{m}/2}|m\rangle = q^{m/2}|m\rangle.
\ee
Applying the same rules to the two orientations at each
boundary gives the four supercharges
\be \label{eq:supercharge-1}
\begin{aligned}
& Q_L=q^{-\hat{m} / 2} O_L^{\dagger}+\tilde{\beta} X_L ,\quad  \bar{Q}_L=q^{\hat{m} / 2} X_L^{\dagger}+\tilde{\beta}^{\dagger} O_L, \\
& Q_R=q^{\hat{m} / 2} O_R^{\dagger}+\tilde{\beta}^{\dagger} X_R, \quad \bar{Q}_R=q^{-\hat{m} / 2} X_R^{\dagger}+\tilde{\beta} O_R.
\end{aligned}
\ee 
Combining the shifts of $m$ with the relations
\eqref{eq:superchord-1} and \eqref{eq:superchord-2} gives
the supersymmetry algebra in the zero-particle sector,
\be
\{Q_s,\bar Q_t\}=\delta_{st}H,\quad
\{Q_s,Q_t\}=\{\bar Q_s,\bar Q_t\}=0,\quad s,t\in\{L,R\}.
\ee
Without matter the two boundaries thus have the same Hamiltonian
$H$, although their supercharges act differently.

Since $H$ commutes with both boundary $R$-charges, we can
diagonalize it at fixed $J_L$ and $J_R$. In the chord
description their sum and difference take the form~\cite{Boruch:2023bte}
\[
 J_L+J_R=\hat n_O-\hat n_X,\qquad
 J_L-J_R=-m+\frac{2}{\lambda}\partial_m,\qquad q=e^{-\lambda}.
\]
The open chords fix the sum of the charges. The difference
depends both on the net orientation $m$ of the closed chords and
on the generator of shifts in $m$. Although $m$ is an integer,
the derivation of the charge operators uses an auxiliary chord
made of $p'$ fermions. Opening and immediately closing this chord
shifts $m$ by $\pm\delta$, where $\delta=p'/p$. The derivative
arises by expanding the coefficient function $f(m\pm\delta)$
to first order in $\delta$ before restricting $m$ to integer values.

Keeping the open chords fixed, we write the charge eigenstate as a formal sum
\[
 |j\rangle=\sum_{m\in\mathbb Z}c_j(m)|m\rangle .
\]
The charge eigenvalue equation fixes the $m$-dependence of the coefficients,
\[
 (J_L-J_R)|j\rangle=j|j\rangle
 \quad\Longrightarrow\quad
 \partial_m c_j(m)=\frac{\lambda}{2}(m+j)c_j(m).
\]
Solving with $c_j(0)=1$, we obtain
\be\label{eq:charge-basis}
|j\rangle=\sum_{m=-\infty}^{\infty}q^{-m^{2}/4-jm/2}|m\rangle.
\ee
Since $0<q<1$, the coefficients grow exponentially in $m^2$,
so the sum does not converge in $\ell^2(\mathbb Z)$. Its role
is purely algebraic. Each term in \eqref{eq:supercharge-1}
either multiplies $c_j(m)$ by a known factor or shifts its
argument, so we can determine the action on $|j\rangle$
without summing the series.
For example, $q^{\pm m/2}c_j(m)=c_{j\mp1}(m)$, so the factors
$q^{\pm\hat m/2}$ shift the charge label. We denote these shifts by
\be \label{eq:beta-action}
\beta |j\rangle = |j-1\rangle, \quad \beta^\dagger |j\rangle = |j+1\rangle.
\ee
Likewise, comparing $c_j(m\pm1)$ with $c_{j\pm1}(m)$ gives
$\tilde\beta|j\rangle=q^{-j/2-1/4}|j+1\rangle$ and
$\tilde\beta^\dagger|j\rangle=q^{j/2-1/4}|j-1\rangle$.
Substituting into \eqref{eq:supercharge-1}, we obtain
\be \label{eq:supercharge-2}
\begin{split}
    Q_{R}	&=\beta[O_{R}^{\da}+q^{j/2-1/4}X_{R}], \\
\overline{Q}_{R}	&=\beta^{\da}[X_{R}^{\da}+q^{-j/2-1/4}O_{R}], \\
Q_{L}	&=\beta^{\da}[O_{L}^{\da}+q^{-j/2-1/4}X_{L}], \\
\overline{Q}_{L}	&=\beta[X_{L}^{\da}+q^{j/2-\frac{1}{4}}O_{L}].
\end{split}
\ee
The powers of $q$ in \eqref{eq:supercharge-2} are evaluated at
the charge of the input state. Each $Q_s$ raises the charge on
its own boundary by one unit. Thus $Q_L$ raises $j$ and $Q_R$
lowers it, while both raise $J_L+J_R$ by one. The barred
supercharges reverse these shifts. They therefore act within
each charge lattice $j_0+\mathbb Z$, where $j_0$ is the fractional
part of $j$.

We compute physical inner products directly in the charge basis
$|u,j\rangle$~\cite{Boruch:2023bte}, without taking the norm of
the formal series \eqref{eq:charge-basis}. Distinct charge sectors
are orthogonal. At fixed $j$ we normalize the empty state
$|\Omega,j\rangle$ to unity and sew the open chords as above.
Completing the span of these states in the chord inner product
gives the physical Hilbert space $\mathcal H_0$.

In the sector $J_L+J_R=0$, the right boundary has charge
$j_R=-j/2$. In units where a supercharge carries one unit of
$R$-charge, each microscopic fermion carries $1/p$. The allowed
values of $j$ in this sector are therefore spaced by $2/p$ and
become dense in $\mathbb R$ in the double-scaling limit.
As we show in Section~\ref{ssec:bps-no-matter}, normalizability
of the BPS wormhole state restricts $j$ to $|j|<1$. This
condition comes from summing over the open chords at fixed $j$.
All four supercharges annihilate this state, so acting with
them cannot produce a BPS state in a neighboring charge sector.

Each Hamiltonian preserves both boundary charges. Keeping the intermediate charge
shift in the anticommutator and writing $\sigma_L=1$ and
$\sigma_R=-1$, we find for $s=L,R$
\be
\begin{aligned}
H_s &=\{Q_s,\bar Q_s\}
 =\{O_s^\dagger,X_s^\dagger\}+\{X_s,O_s\}\\
&\quad+q^{\sigma_s j/2-1/4}\{O_s^\dagger,O_s\}_{\sqrt q}
      +q^{-\sigma_s j/2-1/4}\{X_s^\dagger,X_s\}_{\sqrt q}.
\end{aligned}
\ee
On $\mathcal H_0$ these two expressions agree. A matter chord
separates the two ends of the cut and allows the boundary
energies to differ.

\subsection{Including matter}

We now allow the cut to intersect the neutral matter chords of
Section~\ref{sec:chord-origin}. Each insertion $V$ preserves
$U(1)_R$ charge. Its couplings $K_{I\bar J}$ are drawn independently
of the supercharge couplings $C_I$, so for a generic insertion
$[Q,V]\ne 0$ and $[\bar Q,V]\ne 0$. In particular,
even if $|a\rangle$ is BPS, $QV|a\rangle=[Q,V]|a\rangle$
need not vanish. The insertion can thus create an excitation
without changing the charge.

Having traded the closed-chord label for $j$, we now use $m$ to
count the open matter chords.
In the $m$-particle sector
$\mathcal H_m$, the ordered insertions $V_1,\ldots,V_m$ divide
the cut into $m+1$ intervals. A state at fixed $j$ is specified
by the word
\begin{equation} \label{eq:state-m}
   \lvert u_0\,V_1\,u_1\,\cdots\,V_m\,u_m\rangle ,
\end{equation}
where each $u_i$ is an alternating word in $X$ and $O$, possibly
empty. Alternation is required only within an interval. For
example, $XV_1X$ is allowed even though two adjacent $X$'s
would give zero. We suppress $j$ in the word notation. The
neutral insertions leave the charge shifts in
\eqref{eq:supercharge-2} unchanged.

When we sew two diagrams, a supercharge chord connecting different
intervals acquires a factor $q^{\Delta_a}$ for each matter
chord $V_a$ it crosses \cite{Lin_2023,xu2024von}. A crossing of
two neutral matter chords $V_a$ and $V_b$ contributes
$q^{2\Delta_a\Delta_b}$, as derived in Section~\ref{sec:chord-origin}.
For one insertion $V$ of weight $\Delta_V$, we denote the one-particle
space by $\mathcal H_{\Delta_V}$ and its fixed-charge subspace by
$\mathcal H_{\Delta_V,j}$. Summing over all allowed weights $\Delta$
and charges $j$ gives
\begin{equation}
  \mathcal H_1=\bigoplus_\Delta\mathcal H_\Delta
  =\bigoplus_\Delta\bigoplus_j\mathcal H_{\Delta,j}.
\end{equation}
On a given charge lattice the sum over $j$ runs over $j_0+\mathbb Z$.
At fixed $j$, we use the labels of
\eqref{eq:states} separately on each side of the matter chord.
For example, the blue chord below separates $n_L$ pairs on the
left from $2n_R+1$ supercharge chords on the right,
\begin{equation}
 |n_L,OX,n_R,XX\rangle =
 \begin{tikzpicture}[baseline={([yshift=-0.1cm]current bounding box.center)},scale=1]
   \draw[thick] (0,-0.5) arc (0:-180:2);
   \foreach \x/\y/\letter in {-3.85/-1.236/\uparrow,-3.68/-1.55/\downarrow,
       -2.28/-2.46/\uparrow,-2.15/-2.48/\downarrow,-1.85/-2.48/\downarrow,
       -1.72/-2.46/\uparrow,-1.59/-2.45/\downarrow,-0.32/-1.55/\uparrow,
       -0.15/-1.236/\downarrow}
     \draw[thick] (\x,\y) -- (\x,-1) node {$\letter$} -- (\x,-0.5);
   \node at (-3,-1) {$\cdots$};
   \node at (-1,-1) {$\cdots$};
   \draw[thick,blue] (-2,-2.5) -- (-2,-0.5);
   \draw[thick,decorate,decoration={brace,amplitude=10pt}] (-4,-0.4) -- (-2.1,-0.4);
   \draw[thick,decorate,decoration={brace,amplitude=10pt}] (-1.72,-0.4) -- (-0.15,-0.4);
   \node[above] at (-3,-0.2) {$n_L$ pairs};
   \node[above] at (-1,-0.2) {$n_R$ pairs};
 \end{tikzpicture} .
\end{equation}
States with different numbers of open matter chords are
orthogonal, since their matter endpoints cannot all be paired.
The full chord Hilbert space is therefore
\begin{equation}
  \mathcal{H} = \bigoplus_{m=0}^\infty \mathcal{H}_m. 
\end{equation}

To describe the boundary operators, let $A$ be $X$ or $O$ and
let $\bar A$ denote the other letter. Write $n_A^{(i)}=n_A(u_i)$
for the number of letters $A$ in $u_i$ and
$n_{\mathrm{tot}}^{(i)}=n_X^{(i)}+n_O^{(i)}$ for its length.
A superscript $(<i)$ or $(>i)$ denotes a sum over all intervals
to the left or right of $u_i$. For instance,
$n_A^{(<i)}=\sum_{k<i}n_A^{(k)}$. Since the matter insertions
are even, $(-1)^{F^{(<i)}}=(-1)^{n_{\mathrm{tot}}^{(<i)}}$.

Each neutral matter chord contributes its weight to both
number operators in \eqref{eq:superchord-1}. Thus $\hat n_A$
has eigenvalue $\sum_i n_A^{(i)}+\sum_a\Delta_a$. The matter
weights cancel in $\hat n_O-\hat n_X$ and give a factor
$q^{\Delta_a}$ per insertion in $q^{(\hat n_O+\hat n_X)/2}$.
We reserve $\widehat N$ for the number of open supercharge
chords alone, $\sum_i n_{\mathrm{tot}}^{(i)}$.

Let $A_s^{(i)}$ and $A_s^{(i)\dagger}$ act on $u_i$ by the
single-interval rules, including the right-boundary sign
convention of \eqref{eq:def-XR}. The factors from all other
intervals are evaluated on the input word. A boundary creator
can add a letter only to the adjacent exterior interval. A
right creator must also pass through all intervals preceding
$u_m$, so
\begin{equation}\label{eq:OXR-1}
 A_L^\dagger=A_L^{(0)\dagger},\qquad
 A_R^\dagger=(-1)^{F^{(<m)}}A_R^{(m)\dagger}.
\end{equation}
An annihilator can reach any interval. Within
that interval it can remove only an endpoint, since deleting
a letter strictly inside $u_i$ would break alternation.
For $A_L$ to act on $u_i$, the chord must cross $V_1,\ldots,V_i$
and all the supercharge chords to the left of $u_i$. Each
crossed supercharge chord contributes $-q^{1/2}$. The chords
to the right of $u_i$ do not cross it and contribute $q^{1/2}$
for each $A$ and $q^{-1/2}$ for each $\bar A$. Summing over
the interval in which the chord closes gives
\begin{equation}\label{eq:OXL-2}
 A_L=\sum_{i=0}^{m}
 (-q^{1/2})^{n_{\mathrm{tot}}^{(<i)}}
 \left(\prod_{a=1}^{i}q^{\Delta_a}\right)
 q^{(n_A^{(>i)}-n_{\bar A}^{(>i)})/2}\,A_L^{(i)} .
\end{equation}
For $A_R$ the crossed matter chords are $V_{i+1},\ldots,V_m$.
Each supercharge chord to the right of $u_i$ contributes a
minus sign from the crossing and another from the right
operator's parity factor. These signs cancel. The parity of
$u_i$ is already included in $A_R^{(i)}$, leaving only the
sign $(-1)^{F^{(<i)}}$ from the other intervals. Thus
\begin{equation}\label{eq:OXR-2}
 A_R=\sum_{i=0}^{m}
 (-1)^{F^{(<i)}}q^{(n_A^{(<i)}-n_{\bar A}^{(<i)})/2}
 \left(\prod_{a=i+1}^{m}q^{\Delta_a}\right)
 q^{n_{\mathrm{tot}}^{(>i)}/2}\,A_R^{(i)} .
\end{equation}
Empty products equal one. Equations~\eqref{eq:OXR-1}--\eqref{eq:OXR-2}
give the action of the superchord algebra on a multiparticle
word directly from the chord rules. They also follow by
iterating the coproduct of \cite{Boruch:2023bte}.

For a single matter chord we denote the two intervals by $L$
and $R$ and write the state as $|u_L V u_R\rangle$.
Each annihilator has one term that closes a chord on its own
side of $V$ and one that crosses $V$ with weight
$q^{\Delta_V}$. Equations~\eqref{eq:OXL-2} and \eqref{eq:OXR-2}
then reduce to
\[
 \begin{aligned}
 A_L&=q^{(n_A^{(R)}-n_{\bar A}^{(R)})/2}A_L^{(L)}
     +(-q^{1/2})^{n_{\mathrm{tot}}^{(L)}}q^{\Delta_V} A_L^{(R)},\\
 A_R&=(-1)^{F^{(L)}}q^{(n_A^{(L)}-n_{\bar A}^{(L)})/2}A_R^{(R)}
     +q^{\Delta_V} q^{n_{\mathrm{tot}}^{(R)}/2}A_R^{(L)} .
 \end{aligned}
\]
With these operators, the supercharges in \eqref{eq:supercharge-2}
satisfy $\{Q_s,\bar Q_t\}=\delta_{st}H_s$ with $[H_L,H_R]=0$.
In Sections~\ref{sec:finite-energy} and~\ref{sec:bps-spectrum}
we determine their joint spectrum, including the half-BPS
states with zero energy on just one side.

\paragraph{Two-particle example.}
Consider two ordered insertions $V,W$ of weights
$\Delta_V,\Delta_W$ with one $X$ in each interval. At fixed
$j$, the word $|XVXWX\rangle$ denotes
$|0,XX,0,XX,0,XX,j\rangle$. Both $X_L$ and $X_R$ can remove
any one of the three $X$'s,
\begin{equation*}
 \begin{aligned}
 X_L\lvert XVXWX\rangle
 &=q\bigl(\lvert VXWX\rangle-q^{\Delta_V}\lvert XVWX\rangle
                   +q^{\Delta_V+\Delta_W}\lvert XVXW\rangle\bigr),\\
 X_R\lvert XVXWX\rangle
 &=q\bigl(q^{\Delta_V+\Delta_W}\lvert VXWX\rangle-q^{\Delta_W}\lvert XVWX\rangle
                   +\lvert XVXW\rangle\bigr).
 \end{aligned}
\end{equation*}
The two surviving $X$ chords each contribute $q^{1/2}$ in
magnitude, giving the common factor $q$. The middle term
has a minus sign because one $X$ lies to the left of the
deletion. The chord crosses $V$ when closed from the left
and $W$ when closed from the right. With both exterior intervals
empty, only the matter factors remain,
$X_L|VXW\rangle=q^{\Delta_V}|VW\rangle$ and
$X_R|VXW\rangle=q^{\Delta_W}|VW\rangle$.

This example illustrates the distinction between exterior and
interior intervals. Boundary creators act only on the exterior
intervals, while an annihilator can also reduce the number of
interior chords. Thus the boundary operators preserve the space
of words with at most $k$ interior chords. Modulo words with
fewer than $k$ such chords, the interior configuration is fixed
and only the two exterior intervals remain dynamical. In
Section~\ref{sec:multiparticle} we identify the effective matter
insertion between these intervals and use the adjoint relations
of the boundary operators to obtain an orthogonal decomposition
into one-particle representations.

\section{Decomposition of multi-particle sectors}\label{sec:multiparticle}

In this section we show that the multi-particle sector with a fixed number of ordered matter insertions  can be decomposed  into an direct sum of irreducible one-particle representationss of the superchord algebra, similar to bosonic DSSYK previously studied in \cite{Lin_2023}.

In bosonic DSSYK, two insertions $V,W$ give chord primaries of weights $\Delta_V+\Delta_W+k$, where $k$ counts the chords between them \cite{Lin_2023}. In the $\mathcal N=2$ theory, the orientations
of these chords also matter. Even when $V$ and $W$ are neutral,
an excess of $X$ or $O$ chords between them gives a charged primary.

Let us start with two-particle sector. Consider two distinct neutral insertions $V,W$ in this order,
with $\Delta_V,\Delta_W>0$ and $0<q<1$. A state in
$\mathcal H^{\mathrm{open}}_{VW}$ is a superposition of words
$|u_L\,V\,w\,W\,u_R\rangle$, where each of $u_L,w,u_R$ is
alternating sequence of $O$ and $X$ chords and may be empty. Let $F_k$ be the closed span of
words with at most $k$ interior chords, $|w|\leq k$, and set
$F_{-1}=0$. As we saw in Section~\ref{sec:chords}, a boundary
operator can shorten $w$ but cannot lengthen it. For $|w|=k$,
the terms that shorten $w$ vanish in the quotient $F_k/F_{k-1}$.
The interior word is then fixed, and only the two exterior words
remain dynamical under the action of superchord algebra.

The two boundaries thus see $VwW$ as a single insertion $M_w$.
Each interior letter contributes one unit to the corresponding
number operator, and crossing the block from the left gives
the factor $q^{\Delta_V}(-q^{1/2})^k q^{\Delta_W}$.
This fixes the effective weights and fermion parity,
\begin{equation}
 \Delta_{X,w}=D+n_X(w),\qquad
 \Delta_{O,w}=D+n_O(w),\qquad
 \epsilon_w=k\bmod 2,\qquad D=\Delta_V+\Delta_W .
 \label{eq:mpchord-weights}
\end{equation}
With both exterior intervals empty, any deletion shortens $w$.
The quotient class $[\,|VwW\rangle\,]_k \in F_k/F_{k-1}$ is therefore a chord
primary, annihilated by $X_L,X_R,O_L,O_R$. Its representative
in $F_k\ominus F_{k-1}$ is
$\chi_w=(1-P_{\leq k-1})|VwW\rangle$, where $P_{\leq k-1}$
projects orthogonally onto $F_{k-1}$ in the chord inner product.

Acting on $\chi_w$ with boundary creators generates its descendants.
Since $F_k$ and $F_{k-1}$ are invariant under the creators and their
adjoints, these descendants stay in $F_k\ominus F_{k-1}$. Thus
primaries at different interior lengths generate orthogonal
subspaces. At a given length, primaries of equal weights can
overlap. As we show in Appendix~\ref{app:example-decompose},
orthonormalizing the primaries makes the subspaces they generate
mutually orthogonal. For generic weights we obtain
\begin{equation}
 \mathcal H^{\mathrm{open}}_{VW}
 \simeq \widehat{\bigoplus}_{\,w\ \mathrm{alternating}}
 \mathcal H^{\mathrm{open},\epsilon_w}_{\Delta_{X,w},\Delta_{O,w}} .
 \label{eq:mpchord-fusion}
\end{equation}
Each summand is the irreducible one-particle representation generated
by a primary of the indicated weights and parity. The empty word
gives one even primary of weights $(D,D)$. At length $2n>0$, the
words $(XO)^n$ and $(OX)^n$ give two copies of weights $(D+n,D+n)$.
At length $2n+1$, the two odd primaries have weights $(D+n+1,D+n)$
and $(D+n,D+n+1)$.

To see how a two-particle state decomposes into these representations,
consider the sector with $\hat n_X-\hat n_O=3$ at fixed $j$. Each of
the three intervals must contain one more $X$ than $O$, so its word
has the form $w_h=(XO)^hX$. We write the original seeds and their
orthogonal projections as
\[
 |S_{n_L,m,n_R}\rangle=|w_{n_L}\,V\,w_m\,W\,w_{n_R}\rangle,
 \qquad
 |S^{(n)}_{a,b}\rangle=(1-P_{\leq 2n})|S_{a,n,b}\rangle .
\]
We obtain $|S^{(n)}_{a,b}\rangle$ from $\chi_{w_n}$ by creating one
$X$ on each side and then adding $a$ pairs on the left and $b$
on the right. Writing
$\rho_V=q^{2\Delta_V+1}$, $\rho_W=q^{2\Delta_W+1}$ and
$\rho_n=\rho_V\rho_W q^{2n}$, we find
\begin{align}
 |S_{n_L,m,n_R}\rangle
 &=\sum_{n+p+s=m} C_{n,p,s}\,
       |S^{(n)}_{n_L+p,n_R+s}\rangle ,
 \label{eq:mpseed-expansion}\\
 C_{n,p,s}
 &=\rho_V^p\rho_W^s
 \frac{(\rho_W^2q^{2n};q^2)_p\,(\rho_V^2q^{2n};q^2)_s}
      {(\rho_n^2;q^2)_{p+s}}
 \frac{(q^{2n+2};q^2)_{p+s}}
      {(q^2;q^2)_p(q^2;q^2)_s}.
 \label{eq:mpseed-coefficients}
\end{align}
Here $(z;q^2)_h=\prod_{\ell=0}^{h-1}(1-zq^{2\ell})$ and the sum
runs over nonnegative $n,p,s$. The index $n$ selects the primary,
while $p$ and $s$ count the additional exterior pairs in its
descendant. Every term has the same total number of pairs
$M=n_L+m+n_R$. For each $0\leq n\leq M$, the single primary
$\chi_{w_n}$ contributes $M-n+1$ descendants to this fixed-$M$
sector, one for each way to distribute $M-n$ exterior pairs.
Appendix~\ref{app:example-decompose} derives the coefficients and
shows how to separate the two primaries of weights $(D+1,D+1)$.

To extend the decomposition to more than two particles, let $m$
now denote the number of ordered matter insertions. We group
states by the total interior length $k=\sum_\ell|w_\ell|$.
Modulo shorter configurations, the boundary operators preserve
the entire tuple $(w_1,\ldots,w_{m-1})$. If insertion $i$ has
weights $\Delta_{X,i},\Delta_{O,i}$ and parity $\epsilon_i$, the
two boundaries see a single insertion with
\begin{equation}
 \Delta_{A,\mathrm{eff}}
 =\sum_{i=1}^m\Delta_{A,i}+\sum_{\ell=1}^{m-1}n_A(w_\ell)
 \quad(A=X,O),\qquad
 \epsilon_{\mathrm{eff}}=\sum_{i=1}^m\epsilon_i+k\pmod 2 .
 \label{eq:mpchord-many}
\end{equation}
For neutral, even insertions, set $D=\sum_i\Delta_i$. A tuple
with $r$ interior $X$ chords and $s$ interior $O$ chords gives
weights $(D+r,D+s)$ and parity $(r+s)\bmod 2$.

For generic weights the multiplicity $m_{r,s}$ counts these tuples.
Assign a factor $x$ to each $X$ and $y$ to each $O$. A single
interval contributes $1$ for the empty word, $2(xy)^n$ for length
$2n>0$ and $(x+y)(xy)^n$ for length $2n+1$. Summing over these
possibilities gives the generating function for a single interior
interval, $G(x,y)=(1+x)(1+y)/(1-xy)$. In the $m$-particle sector,
the $m-1$ interior intervals can be filled independently, so their
generating functions multiply,
\begin{equation}
 \sum_{r,s\geq 0}m_{r,s}x^r y^s
 =G(x,y)^{m-1}
 =\left(\frac{(1+x)(1+y)}{1-xy}\right)^{m-1}.
 \label{eq:mpchord-character}
\end{equation}
For example, a single interior chord can occupy any of the $m-1$
intervals, so $m_{1,0}=m_{0,1}=m-1$. If null states occur, the
multiplicity is the rank of the corresponding primary Gram matrix.

Each primary and its boundary descendants form a one-particle
representation. Thus, for fixed ordered neutral insertions
$V_1,\ldots,V_m$, the $m$-particle sector decomposes as
\begin{equation}\label{eq:mpchord-many-fusion}
 \mathcal H^{\mathrm{open}}_{V_1\cdots V_m}
 \simeq
 \widehat{\bigoplus}_{r,s\geq 0}
 \left(\mathcal H^{\mathrm{open},\epsilon_{r,s}}_{D+r,D+s}\right)^{\oplus m_{r,s}},
 \qquad \epsilon_{r,s}=(r+s)\bmod 2 .
\end{equation}
Both boundary Hamiltonians preserve each copy in this orthogonal
sum. In particular, $m_{0,0}=1$ gives a single neutral representation
of weight $D$, corresponding to empty interior intervals. We turn
next to the joint spectrum of the two Hamiltonians in a neutral
one-particle representation.

\section{The finite-energy spectrum}\label{sec:finite-energy}

As we showed in Section~\ref{sec:multiparticle}, every multiparticle
sector decomposes into an orthogonal sum of one-particle
representations, each preserved by both boundary Hamiltonians.
We therefore focus on the zero- and one-particle sectors for the
remainder of the paper. We begin by reviewing the diagonalization
of the common Hamiltonian $H_L=H_R$ in the zero-particle
sector~\cite{Berkooz:2020xne}. Our main result in this
section is the joint spectrum of $H_L$ and $H_R$ in the one-particle sector. A single neutral matter chord allows the two
boundaries to carry independent energies, and we determine the
corresponding simultaneous eigenstates and their joint spectral
measure. Here we restrict to the continuum with $E_L,E_R>0$.
Section~\ref{sec:bps-spectrum} treats states with zero energy on
one or both boundaries.

\subsection{The zero-particle sector}

At fixed charge $j$, the bosonic continuum of $H$ on
$\mathcal H_0$ consists of two branches $s=\pm1$ with energies
\cite{Berkooz:2020xne}
\begin{equation}\label{eq:continuum-branches}
 E_s(\theta)=2q^{-1/4}
 \left(\cosh\frac{\lambda(j-s)}{2}+\cos\theta\right),
 \qquad q=e^{-\lambda},\qquad 0\leq\theta\leq\pi .
\end{equation}
At each even chord number $2n>0$ there are two bosonic words,
$|n,XO,j\rangle$ and $|n,OX,j\rangle$, and $H$ mixes their
orientations. The key simplification established in \cite{Berkooz:2020xne}  is that a single sequence
of supercharge descendants suffices to construct every continuum
eigenstate on a given branch. 
In our charge convention these sequences are
\begin{equation} \label{eq:npm-def}
 |n;-\rangle=Q_R|n,XX,j+1\rangle,\qquad
 |n;+\rangle=-\bar Q_R|n,OO,j-1\rangle .
\end{equation}
The charges $j$ of $|n;\pm\rangle$ follow from \eqref{eq:supercharge-2}, since
$Q_R$ lowers the charge by one and $\bar Q_R$ raises it by one.
We choose the phases so that the empty state has a positive coefficient on both branches. The supercharge fixes the relative
normalization of the two families in \eqref{eq:npm-def} within each descendant, leaving
just one coefficient per $n$ to determine. The two branches of finite energy states $|T_s(\theta)\rangle$ can be written as:
\begin{equation}\label{eq:wavefunc-0}
 |T_s(\theta)\rangle
 =\sum_{n\geq0}\frac{q^{n/4}H_n(\cos\theta;q^2)}
 {(q^2;q^2)_n}\,|n;s\rangle .
\end{equation}
We write $(a;q^2)_n=\prod_{k=0}^{n-1}(1-aq^{2k})$ and use a list
of arguments to denote a product of these factors, and $H_n$ is the $n$-th $q$-Hermite polynomial.  The continuum
normalization is
\begin{equation}\label{eq:continuum-zero-norm}
 \langle T_s(\theta)|T_t(\varphi)\rangle
 =\delta_{st}\,\frac{q^{\frac{1}{4}-\frac{sj}{2}} E_s(\theta)}{\mu_0(\theta)}
 \delta(\theta-\varphi),\qquad
 \mu_0(\theta)=\frac{(q^2,e^{\pm2i\theta};q^2)_\infty}{2\pi}.
\end{equation}

To see how \eqref{eq:wavefunc-0} serves as energy eigenstates, apply the chord rules to either family of descendants. The Hamiltonian acts within that family,
\begin{equation}\label{eq:action-H}
 H|n;s\rangle=|n+1;s\rangle
 +2q^{-1/4}\cosh\frac{\lambda(j-s)}{2}\,|n;s\rangle
 +q^{-1/2}(1-q^{2n})|n-1;s\rangle .
\end{equation}
which coincides with the recursion relation of $q$-Hermite polynomials up to normalizations and a constant shift. 

The images of $Q_R$ and $\bar Q_R$ are
orthogonal by nilpotency. On each branch the squared norm of the
level-$n$ seed is $q^{\frac{1}{4}-sj/2-n/2}(q^2;q^2)_n$.
Thus $q$-Hermite orthogonality gives the factor
$q^{\frac{1}{4}-sj/2}/\mu_0(\theta)$ in
\eqref{eq:continuum-zero-norm}, while $\{Q_R,\bar Q_R\}=H$
gives the energy $E_s(\theta)$.

For $|j|<1$ both $s=\pm1$ branches are gapped as seen from \eqref{eq:continuum-branches}. At $j=s$ the lower edge
$\theta=\pi$ reaches zero. This endpoint of the continuous spectrum does not itself give a normalizable BPS state.

\subsection{The one-particle sector}

We now determine the joint spectrum of $H_L$ and $H_R$ in the
presence of a neutral matter chord $V$ of weight $\Delta_V$. Although
the two boundaries can now carry different energies, a single
family of $Q_LQ_R$ descendants in $\mathcal H_{\Delta_V,j}$,
indexed by the two chord levels $m,n$, closes under both $H_L$
and $H_R$. We use this family to construct simultaneous
eigenstates of the two Hamiltonians and, in
Section~\ref{sec:bps-spectrum}, their BPS limits.
The left and right energies in this channel lie on opposite branches of
\eqref{eq:continuum-branches}, with independent angles
$\theta_L,\theta_R\in[0,\pi]$,
\begin{equation}\label{eq:one-particle-energies}
 \begin{aligned}
 E_L(\theta_L,j)&=E_+(\theta_L)
 =2q^{-1/4}\left(\cosh\frac{\lambda(j-1)}2+\cos\theta_L\right),\\
 E_R(\theta_R,j)&=E_-(\theta_R)
 =2q^{-1/4}\left(\cosh\frac{\lambda(j+1)}2+\cos\theta_R\right).
 \end{aligned}
\end{equation}
Notably, the energy eigenvalues are independent of $\Delta_V$. The matter weight
instead controls the correlations between the two sides in the joint wavefunction, which is also discovered in bosonic DSSYK \cite{xu2024von,Aguilar-Gutierrez:2025mxf}.

To present the wavefunctions of energy eigenstates, set $D=\Delta_V+\tfrac12$ and
$\rho=q^{2D}$. The charge shifts of $Q_L$ and $Q_R$ cancel, so
the seed states $|S_{m,n}\rangle=|m,XX,n,XX,j\rangle$ have the same
charge $j$ as their descendants $Q_L Q_R|S_{m,n}\rangle$. Writing
$\boldsymbol\theta=(\theta_L,\theta_R)$, we find
\begin{equation}\label{eq:continuum-one-state}
 \begin{aligned}
 |\Delta_V,j;\boldsymbol\theta\rangle
 &=Q_LQ_R|\omega_{\Delta_V,j}(\boldsymbol\theta)\rangle ,\\
 |\omega_{\Delta_V,j}(\boldsymbol\theta)\rangle
 &=\sum_{m,n\geq0}\frac{q^{(m+n)/4}
 Q_{m,n}(\cos\theta_L,\cos\theta_R;q^2,\rho)}
 {(q^2;q^2)_m(q^2;q^2)_n}\,|S_{m,n}\rangle .
 \end{aligned}
\end{equation}
The bivariate polynomials $Q_{m,n}$ generalize the continuous
$q$-Hermite polynomials in \eqref{eq:wavefunc-0} and are normalized
by $Q_{0,0}=1$ \cite{Berkooz:2018jqr}. With this convention the
overlap is
\begin{equation}\label{eq:overlap}
 \langle\Delta_V,j;\boldsymbol\theta|\Delta_V,j;\boldsymbol\varphi\rangle
 =\frac{C_{\Delta_V} E_L(\theta_L,j)E_R(\theta_R,j)}
 {\mu_0(\theta_L)\mu_0(\theta_R)\gamma_D(\theta_L,\theta_R)^2}
 \,\delta(\theta_L-\varphi_L)\delta(\theta_R-\varphi_R),
\end{equation}
where
\begin{equation}\label{eq:continuum-vertex}
 C_{\Delta_V}=\langle S_{0,0}|S_{0,0}\rangle=q^{1/2}(1-q^{2\Delta_V}),
 \qquad
 \gamma_D(\theta_L,\theta_R)^2
 =\frac{(q^{4D};q^2)_\infty}
 {(q^{2D}e^{\pm i\theta_L\pm i\theta_R};q^2)_\infty}.
\end{equation}
The alternating signs in the denominator means taking the product of all sign configurations. The vertex function 
$\gamma_D^2$ couples the two $q$-Hermite measures $\mu_0(\theta_{L/R})$. The same
vertex enters the BPS correlators in Section~\ref{sec:correlators}.

We can trace this coupling to a single term in the action of
$H_L$. When $H_L$ removes a pair on the right, both chords cross
$V$ and the $2m+1$ open chords on the left. The resulting
factor is $q^{2\Delta_V+2m+1}=\rho q^{2m}$. To see how the
continuum energies follow from the chord rules, write
$2x=q^{1/4}E_L-c_-$ and $2y=q^{1/4}E_R-c_+$, where
$c_\pm=2\cosh\frac{\lambda(j\pm1)}{2}$. Using $x,y$ as the
polynomial arguments in \eqref{eq:continuum-one-state}, we obtain
the left eigenvalue equation
\begin{equation}\label{eq:recursion-Q}
 2x Q_{m,n}=Q_{m+1,n}+(1-q^{2m})Q_{m-1,n}
             +\rho q^{2m}Q_{m,n+1}.
\end{equation}
The right equation follows by exchanging $(m,x)$ and $(n,y)$.

Following the asymptotic argument of \cite{Berkooz:2020xne}, we take $m,n\to\infty$
at fixed $\Delta_V$. Since $0<q<1$, the terms coupling the two
recurrences vanish as $\rho q^{2m}$ and $\rho q^{2n}$. The
remaining recurrences have constant coefficients and admit
plane waves $e^{i(m\theta_L+n\theta_R)}$. Substitution gives
$x=\cos\theta_L$ and $y=\cos\theta_R$, yielding the continuum
energies \eqref{eq:one-particle-energies}. Thus the matter weight
drops out of the dispersion relations even though it couples the
two sides at finite chord number. In the limit $\rho\to0$ the
recurrences decouple at every chord number, so $Q_{m,n}$ reduces
to $H_m(x;q^2)H_n(y;q^2)$ and the vertex tends to one.

The two energy factors in \eqref{eq:overlap} follow from the
supercharge algebra. Both $\bar Q_L$ and $\bar Q_R$ annihilate
every $|S_{m,n}\rangle$, and the superposition in
\eqref{eq:continuum-one-state} solves the two eigenvalue
equations. Suppressing $\Delta_V,j$ on the states $\omega_{\Delta_V,j}$, we obtain
\begin{equation}\label{eq:QbQ}
 \begin{aligned}
 \langle\Delta_V,j;\boldsymbol\theta|\Delta_V,j;\boldsymbol\varphi\rangle
 &=\langle\omega(\boldsymbol\theta)|H_LH_R|\omega(\boldsymbol\varphi)\rangle\\
 &=E_L(\varphi_L,j)E_R(\varphi_R,j)
   \langle\omega(\boldsymbol\theta)|\omega(\boldsymbol\varphi)\rangle .
 \end{aligned}
\end{equation}
Appendix~\ref{app:Q-def} solves the coupled recurrences and
evaluates the remaining overlap $\langle\omega(\boldsymbol{\theta}) | \omega(\boldsymbol{\varphi})\rangle$.

To see how the other channels arise, we apply the zero-particle
decomposition into supercharge images~\cite{Berkooz:2020xne}
independently at the two boundaries. For $E_L,E_R>0$ we have
\begin{equation}\label{eq:B1j}
 \mathds{1}_{E_{L,R}>0}=\left(\frac{Q_L\bar Q_L}{H_L}+\frac{\bar Q_LQ_L}{H_L}\right)
   \left(\frac{Q_R\bar Q_R}{H_R}+\frac{\bar Q_RQ_R}{H_R}\right).
\end{equation}
Each factor is a sum of two orthogonal projectors. In the sector
$J_L+J_R=0$ relevant to a neutral insertion, the $Q_LQ_R$ channel
contains one copy of the $(+,-)$ continuum in
\eqref{eq:one-particle-energies}. Charge conjugation exchanges $X$
and $O$ and sends $j\to-j$, giving one copy of the $(-,+)$
continuum in the $\bar Q_L\bar Q_R$ channel.

In the mixed channels $M_+=Q_L\bar Q_R$ and $M_-=\bar Q_LQ_R$,
both boundaries lie on the same branch $s$ of
\eqref{eq:continuum-branches}. Since $M_s$ shifts $j$ by $2s$,
we construct the joint energy eigenstates at charge $j$ by acting with
$M_s$ on a superposition of the following two families of states 
\[
 |m,XX,n,OO,j-2s\rangle,\qquad |m,OO,n,XX,j-2s\rangle,
 \qquad m,n\geq0 .
\]
The two families of $M_\pm$ descendants mix under $H_L$ and $H_R$.
Together they give two independent copies of the continuum
$(E_s(\theta_L),E_s(\theta_R))$ for each $s$.

When either energy vanishes, the projectors in \eqref{eq:B1j}
no longer resolve the identity. We can still continue the polynomial coefficients
in \eqref{eq:continuum-one-state} to zero energy, but the continuum
normalization \eqref{eq:overlap} no longer applies. We next show
how to extract the half-BPS and fully BPS states and determine
their norms.

\section{The BPS spectrum}\label{sec:bps-spectrum}

In Section~\ref{sec:finite-energy}, each supercharge acting on a seed $\omega_{\Delta_V,j}(\boldsymbol{\theta})$ supplied a factor of the corresponding energy in the squared
norm \eqref{eq:overlap}. Applying the same argument at zero energy
would give a vanishing norm for the BPS wormhole state.\footnote{We
follow the terminology of \cite{Boruch:2023bte}. Without matter, $|\Psi_j\rangle$ represents the zero-temperature
thermofield double at fixed charge $j$. In the super-JT description,
the spatial slice of the wormhole connects the left and right
asymptotic boundaries.}
The key observation in the subsequent discussion is that this state is only \emph{formally
$Q$-exact}. Acting with $Q$ on a seed of divergent norm reproduces the BPS wavefunction at every fixed chord number. When we regulate the inner product with a chord number cutoff, the BPS equations cancel all terms below the
cutoff, leaving a single boundary term that survives as we remove the cutoff.

We first show how this mechanism explains the cancellation in the direct calculation of the BPS norm without matter \cite{Boruch:2023bte}. We then extend the construction to a single neutral matter chord. In this case we can set either boundary energy to zero independently.
This gives a fully BPS state and continuous families of half-BPS
states, whose spectral measures enter the correlators in Section~\ref{sec:correlators}.

\subsection{The BPS wormhole without matter}
\label{ssec:bps-no-matter}

On the zero-particle sector $\mathcal H_0$ the two boundaries share the Hamiltonian
$H=\{Q_L,\bar Q_L\}=\{Q_R,\bar Q_R\}$. A state of zero energy is
therefore annihilated by all four supercharges. It suffices to
impose the two left BPS equations. Writing $Q=Q_L$ and
$\bar Q=\bar Q_L$ in this subsection, we have
\begin{equation}\label{eq:bps-1}
 Q|\Psi_j\rangle=\bar Q|\Psi_j\rangle=0 .
\end{equation}
To relate the solution to the continuum of Section~\ref{sec:finite-energy},
we introduce the two values of $\cos\theta$ at zero energy,
\begin{equation}\label{eq:xj-def}
 x_{j,\pm}=-\cosh\frac{\lambda(j\pm1)}{2},
 \qquad q=e^{-\lambda}.
\end{equation}
In the branch convention of \eqref{eq:continuum-branches},
$E_s(\theta)=0$ at $\cos\theta=x_{j,-s}$. For $|j|<1$ both
values lie outside the continuum interval $[-1,1]$.

With the coefficient of the empty word set to one, the solution
of \cite{Boruch:2023bte} takes the form
\begin{equation}\label{eq:psi-def}
 |\Psi_j\rangle=|\varnothing,j\rangle+
 \sum_{n\geq1}\frac{q^{5n/4}}{(q^2;q^2)_n}
 \left[
 H_n(x_{j,-};q^2)|n,XO,j\rangle
 +H_n(x_{j,+};q^2)|n,OX,j\rangle
 \right].
\end{equation}
The BPS equations admit the formal solution \eqref{eq:psi-def}
for any real $j$. It defines a normalizable state precisely when
$|j|<1$, or equivalently $|j_R|<\tfrac12$ in the convention
$j_R=-j/2$ of~\cite{Boruch:2023bte}. Within this window its squared norm is
\begin{equation}\label{eq:zero-BPS-norm}
 Z_j\equiv\langle\Psi_j|\Psi_j\rangle
 =\frac{1}{(q^{1+j},q^{1-j},q^2;q^2)_\infty}.
\end{equation}
Since $\langle\varnothing,j|\Psi_j\rangle=1$, the BPS state
contributes a discrete weight $1/Z_j$ to the spectral measure at charge $j$.
Up to normalization, it is the only bosonic state orthogonal to
both continuum branches. Indeed, the longest words in $|n;-\rangle$
and $|n;+\rangle$ are $|n+1,XO,j\rangle$ and $|n+1,OX,j\rangle$,
respectively. Together with the empty word, these descendants
therefore span all finite bosonic words by induction on $n$.
The $q$-Hermite transform \eqref{eq:wavefunc-0} resolves the
descendants, leaving at most one independent state orthogonal to them.

As $j\to1^-$, the gap between the BPS state and the $s=+$
continuum closes. At fixed $0<q<1$, the only factor in the
denominator of \eqref{eq:zero-BPS-norm} that vanishes is
$1-q^{1-j}\sim\lambda(1-j)$, so
\[
 Z_j\sim\frac{1}{\lambda(1-j)(q^2;q^2)_\infty^3}.
\]
This is the familiar spreading of a bound state as it approaches
the continuum. With the normalization of the empty state $|\varnothing, j\rangle$ in $|\Psi_j\rangle$ held at one, the
contribution of any fixed number of chords to $Z_j$ remains
finite. For every fixed $M$, the probability of finding at most
$2M$ open chords in the normalized state $|\Psi_j\rangle/\sqrt{Z_j}$
therefore tends to zero. The wavefunction spreads to arbitrarily
large chord numbers, corresponding to increasingly long wormholes.
At $j=1$, $\ket{\Psi_j}$ ceases to be normalizable.

In the direct calculation of \cite{Boruch:2023bte}, the
sum over states with up to $2M$ open chords reduces to a product of two
$q$-Hermite polynomials of degree $M$.
To see why, we continue the $q$-Hermite polynomials in
\eqref{eq:wavefunc-0} to $x_{j,-}$ and define
\begin{equation}\label{eq:alpha-def}
 \alpha_n^-(j)=\frac{H_n(x_{j,-};q^2)}{\sqrt{(q^2;q^2)_n}},
 \qquad \alpha_0^-(j)=1 .
\end{equation}
We suppress $j$ when the charge is fixed. With this normalization
the \textit{formal} seed is
\begin{equation}\label{eq:Phi-def}
 |\Phi_{j-1}\rangle=\sum_{n\geq0}
 \frac{q^{n/4}}{\sqrt{(q^2;q^2)_n}}\,\alpha_n^-|n,XX,j-1\rangle .
\end{equation}
A single sequence of seed coefficients then reproduces both orientations $XO$ and $OX$ in
\eqref{eq:psi-def},
\begin{equation}\label{eq:key-obs}
 |\Psi_j\rangle=q^{\frac j2-\frac14}Q|\Phi_{j-1}\rangle,
\end{equation}
with empty word $|\emptyset,j\rangle$ arising from closing the single $X$ at $n=0$. For $n\geq1$ the $XO$ coefficient agrees immediately with \eqref{eq:psi-def}. The $OX$ coefficient follows from the
$q$-Hermite shift identity,
\begin{equation}\label{eq:qHermite-shift-identity}
 \alpha_n^-(j)+q^{(j-1)/2}\sqrt{1-q^{2n}}\,\alpha_{n-1}^-(j)
 =q^n\alpha_n^-(-j).
\end{equation}
Since $x_{-j,-}=x_{j,+}$, the right-hand side supplies the
second polynomial in \eqref{eq:psi-def}. This proves \eqref{eq:key-obs} at each fixed chord number.

The qualification \emph{formally} is essential. Since
$\bar Q|\Psi_j\rangle=0$, the BPS state is orthogonal to every
state $Q|v\rangle$ with $|v\rangle$ in the domain of $Q$.
If the seed in \eqref{eq:key-obs} belonged to this domain, the
BPS state would be orthogonal to itself. In fact, truncating
\eqref{eq:Phi-def} at $n=M$ gives
\begin{equation}
 |\Phi_{j-1}^{(M)}\rangle=\sum_{n=0}^M
 \frac{q^{n/4}\alpha_n^-}{\sqrt{(q^2;q^2)_n}}|n,XX,j-1\rangle,\qquad
 \big\|\Phi_{j-1}^{(M)}\big\|^2
 =q^{\frac14-\frac j2}\sum_{n=0}^M|\alpha_n^-|^2 .
\end{equation}
Since $x_{j,-}<-1$, this sum diverges as $M\to\infty$ and the
seed lies outside $\mathcal H_0$. For every finite $M$, the
descendant $Q|\Phi_{j-1}^{(M)}\rangle$ is orthogonal to the BPS
state. With the prefactor in \eqref{eq:key-obs}, this descendant
reproduces the BPS wavefunction exactly through level $M$.\footnote{We
call the summation index $n$ in the seed expansion \eqref{eq:Phi-def}
the \emph{level}. At level $n$, a fermionic word has $2n+1$ open
chords and a bosonic word has $2n$. This label makes it easy to
follow the action of $Q$ on each term of the seed. Closing an $X$
leaves the level unchanged, while opening an $O$ raises it by one.}
But $Q$ can also open one more chord on the last term of the
seed, producing an extra term at level $M+1$. In the overlap
with $|\Psi_j\rangle$, this one term cancels the contributions
from all lower levels, no matter how large we take $M$.

To remove this extra term, let $P_M$ project onto levels
$n\leq M$, retaining up to $2M$ open chords in the bosonic
sector and $2M+1$ in the fermionic sector. We then have
\begin{equation}\label{eq:key-obs-cutoff}
 |\Psi_j^{(M)}\rangle\equiv P_M|\Psi_j\rangle
 =q^{\frac j2-\frac14}P_M Q|\Phi_{j-1}^{(M)}\rangle .
\end{equation}
We can now move $Q$ across the inner product at finite $M$.
Using $P_M^2=P_M$ and $\bar Q|\Psi_j\rangle=0$, we find
\begin{equation}\label{eq:norm-limit}
 \begin{aligned}
 \langle\Psi_j^{(M)}|\Psi_j^{(M)}\rangle
 &=q^{\frac j2-\frac14}
 \langle\Phi_{j-1}^{(M)}|\bar Q P_M|\Psi_j\rangle\\
 &=q^{\frac j2-\frac14}
 \langle\Phi_{j-1}^{(M)}|[\bar Q,P_M]|\Psi_j\rangle .
 \end{aligned}
\end{equation}
This commutator explains the cancellation in appendix C of \cite{Boruch:2023bte}. At each level $n<M$,
the contribution from opening an $X$ at level $n$ cancels the
one from closing an $O$ at level $n+1$ by the BPS equation.
At $n=M$ the projection removes the second contribution. The
uncanceled term is
\begin{equation}\label{eq:zero-BPS-boundary-term}
 [\bar Q,P_M]|\Psi_j\rangle
 =\frac{q^{5M/4}}{(q^2;q^2)_M}H_M(x_{j,+};q^2)
 |M,XX,j-1\rangle .
\end{equation}
Only the last term of $\langle\Phi_{j-1}^{(M)}|$ overlaps with
this vector. The squared norm of $|M,XX,j-1\rangle$ is
$q^{\frac14-\frac j2-\frac M2}(q^2;q^2)_M$. Substituting into
\eqref{eq:norm-limit} gives
\begin{equation}\label{eq:zero-BPS-finite-cutoff-norm}
 \langle\Psi_j^{(M)}|\Psi_j^{(M)}\rangle
 =q^M\alpha_M^-(-j)\alpha_M^-(j)
 =\frac{q^M}{(q^2;q^2)_M}H_M(x_{j,+};q^2)H_M(x_{j,-};q^2).
\end{equation}
This is precisely the boundary term found in
Ref.~\cite[Eq.~(C.24)]{Boruch:2023bte}. The two polynomials
come from the last components of the truncated BPS state and
its formal seed, respectively.

For $|j|<1$ the $q$-binomial theorem gives
\begin{equation}
 \lim_{M\to\infty}(-1)^M q^{M(1\pm j)/2}H_M(x_{j,\pm};q^2)
 =\frac{1}{(q^{1\pm j};q^2)_\infty}.
\end{equation}
Substituting these limits into \eqref{eq:zero-BPS-finite-cutoff-norm}
recovers $Z_j$ in \eqref{eq:zero-BPS-norm}. For $|j|>1$, the
evenness of the hyperbolic cosine in \eqref{eq:xj-def} gives
the same asymptotics with $1\pm j$ replaced by $|1\pm j|$.
The squared norm then grows as $q^{-M(|j|-1)}$. At $|j|=1$,
one of the two polynomials reduces to $H_M(-1;q^2)$, whose
magnitude grows linearly with $M$, as does the squared norm.

Within the BPS window, $\bar Q|\Psi_j^{(M)}\rangle$ tends to
zero in norm, yet its overlap with the growing seed remains
finite. This is how a formally
$Q$-exact state acquires a nonzero BPS norm. We will use the same
cutoff prescription in the presence of matter.

\subsection{Fully BPS and half-BPS wormholes with matter}\label{ssec:bps-matter}

Without matter, setting either boundary energy to zero forces the
other to vanish as well. A single neutral matter chord $V$
allows one boundary to remain excited while the other is in a BPS
state. We work in the sector $J_L+J_R=0$ of a single matter chord
of weight $\Delta_V>0$ at fixed $|j|<1$. For either choice of BPS
boundary, the spectrum on the opposite boundary consists of a
unique fully BPS state $|\Phi_{\Delta_V,j}\rangle$ and two
continuous half-BPS branches.

We denote the bosonic half-BPS states by $|\Phi_s^{(A)}(\theta)\rangle$,
where $A=L,R$ labels the BPS boundary, $s=\pm1$ labels the branch,
and $\theta$ is the spectral angle on the other boundary with continuous energy.
When we need to specify the matter weight, we write
$|\Phi_{\Delta_V,s}^{(A)}(\theta)\rangle$. The fully BPS state
obeys both pairs of BPS equations,
\begin{equation}\label{eq:full-BPS}
 Q_A|\Phi_{\Delta_V,j}\rangle=\bar Q_A|\Phi_{\Delta_V,j}\rangle=0,
 \qquad A=L,R .
\end{equation}
A half-BPS state obeys the pair on boundary $A\in \{L,R\}$,
\begin{equation}\label{eq:BPS-left}
 Q_A|\Phi_s^{(A)}(\theta)\rangle
 =\bar Q_A|\Phi_s^{(A)}(\theta)\rangle=0 .
\end{equation}
The Hamiltonian on the opposite boundary commutes with these
supercharges, so we can diagonalize it within the half-BPS sector.
We find
\begin{align}
 H_R|\Phi_s^{(L)}(\theta)\rangle
 &=E_R^s(\theta,j)|\Phi_s^{(L)}(\theta)\rangle ,
 \label{eq:energy-right}\\
 H_L|\Phi_s^{(R)}(\varphi)\rangle
 &=E_L^s(\varphi,j)|\Phi_s^{(R)}(\varphi)\rangle .
 \label{eq:energy-left-half-bps}
\end{align}
On either side the two energy bands are precisely those of
\eqref{eq:continuum-branches},
\begin{equation}\label{eq:Er-def}
 E_R^s(\theta,j)=E_L^s(\theta,j)=E_s(\theta)
 =2q^{-1/4}\left(\cosh\frac{\lambda(j-s)}{2}+\cos\theta\right),
 \qquad 0\leq\theta\leq\pi .
\end{equation}
Both bands are gapped for $|j|<1$. In the correlators of
Section~\ref{sec:correlators}, these half-BPS states describe
transitions between BPS states and excited states.

We obtain the wavefunctions by continuing one or both arguments
of the bivariate polynomials in \eqref{eq:continuum-one-state}.
In the $Q_LQ_R$ channel, \eqref{eq:one-particle-energies} assigns the
$+$ branch to the left and the $-$ branch to the right. Setting
$E_L=0$ therefore fixes $\cos\theta_L=x_{j,-}$, while setting
$E_R=0$ fixes $\cos\theta_R=x_{j,+}$. Continuing both arguments
gives the fully BPS state
\begin{align}
 |\Phi_{\Delta_V,j}\rangle
 &=Q_LQ_R|\omega_{\Delta_V,j}\rangle ,
 \label{eq:full-bps-Phi-1}\\
 |\omega_{\Delta_V,j}\rangle
 &=\sum_{m,n\geq0}\frac{q^{(m+n)/4}
 Q_{m,n}(x_{j,-},x_{j,+};q^2,\rho)}
 {(q^2;q^2)_m(q^2;q^2)_n}\,|S_{m,n}\rangle .
 \label{eq:omega-full-bps}
\end{align}
Here $\rho=q^{2\Delta_V+1}$ and $|S_{m,n}\rangle=|m,XX,n,XX,j\rangle$
as in Section~\ref{sec:finite-energy}. The seed $\omega_{\Delta_V,j}$ is nonnormalizable,
so we again apply the supercharges at fixed chord number.

To see why the continuation solves the BPS equations, recall
that $\bar Q_L$ and $\bar Q_R$ annihilate each $|S_{m,n}\rangle$.
For any superposition $|\omega\rangle$ of these seeds,
\begin{equation}
 \bar Q_L Q_LQ_R|\omega\rangle=Q_R H_L|\omega\rangle,\qquad
 \bar Q_R Q_LQ_R|\omega\rangle=-Q_L H_R|\omega\rangle .
\end{equation}
The polynomial recurrences \eqref{eq:Q-recursion} imply that
$H_L$ and $H_R$ both annihilate the formal seed state 
\eqref{eq:omega-full-bps}. Hence both right-hand sides vanish.
The remaining conditions follow from $Q_L^2=Q_R^2=\{Q_L,Q_R\}=0$.

To see why the fully BPS state is unique in the neutral one-particle
sector at fixed $V$ and $j$, let $P_A$ project onto $\ker H_A$
and write $|V\rangle=V|\Omega,j\rangle$ for the bare matter state.
To generate a given chord state at charge $j$, we act with a
suitable sequence of boundary supercharges
on a bare matter state $V|\Omega,k\rangle$ of the appropriate
charge. By \eqref{eq:supercharge-2}, this gives the desired state
up to an overall sign and terms with fewer open chords. It follows
by induction on the chord number that these descendants span all
states with finitely many open chords.\footnote{This procedure is
analogous to constructing an orthogonal basis for a Krylov subspace.
At each step we subtract the components along previously generated
states with fewer open chords. States with the same chord number
need not be mutually orthogonal.}

Since $P_AQ_A=P_A\bar Q_A=0$, the joint projection $P_LP_R$
annihilates every nonempty product of supercharges. Its image
is therefore spanned by $P_LP_R|V\rangle$ alone. The finite,
nonzero norm \eqref{eq:overlap-full-bps} of our solution shows
that this space is one-dimensional. This counts chord states
for a given insertion $V$, irrespective of the microscopic BPS
degeneracy.

If we continue only the left argument to $x_{j,-}$, the same
recurrence gives $H_L|\omega\rangle=0$, so the descendant is BPS
on the left. On the right, $\theta$ remains real and the energy
is $E_-(\theta)$.
This gives the negative branch $|\Phi_-^{(L)}(\theta)\rangle$.

Charge conjugation exchanges $X$ and $O$ and sends $j\to-j$,
giving the positive branch. We therefore use the two seed states
\[
 |S^-_{m,n}\rangle=|S_{m,n}\rangle,\qquad
 |S^+_{m,n}\rangle=|m,OO,n,OO,j\rangle .
\]
The left half-BPS states are
\begin{equation}\label{eq:half-BPS-states}
 \begin{aligned}
 |\Phi_-^{(L)}(\theta)\rangle
 &=Q_LQ_R|\omega_-^{(L)}(\theta)\rangle_{\Delta_V,j},\\
 |\Phi_+^{(L)}(\theta)\rangle
 &=\bar Q_L\bar Q_R|\omega_+^{(L)}(\theta)\rangle_{\Delta_V,j},
 \end{aligned}
\end{equation}
with formal seeds
\begin{equation}\label{eq:omega-half-bps}
 |\omega_s^{(L)}(\theta)\rangle_{\Delta_V,j}
 =\sum_{m,n\geq0}\frac{q^{(m+n)/4}
 Q_{m,n}(x_{j,s},\cos\theta;q^2,\rho)}
 {(q^2;q^2)_m(q^2;q^2)_n}\,|S^s_{m,n}\rangle .
\end{equation}
Each branch forms a supersymmetry doublet at positive right
energy. Acting with $\bar Q_R$ on the $-$ branch or $Q_R$ on
the $+$ branch gives the fermionic partner at charge $j+1$ or
$j-1$, respectively, with the same right energy.

To obtain the right half-BPS states, we reflect the chord diagram.
Reflection exchanges $m$ and $n$ and sends $j\to-j$. Since
$x_{-j,-s}=x_{j,s}$, the right branch $s$ at charge $j$ comes
from the left branch $-s$ at charge $-j$. Keeping the supercharges
in the same order as in \eqref{eq:half-BPS-states} fixes the
relative phases,
\begin{equation}\label{eq:half-BPS-states-right}
 \begin{aligned}
 |\Phi_+^{(R)}(\varphi)\rangle
 &=Q_LQ_R|\omega_+^{(R)}(\varphi)\rangle_{\Delta_V,j},\\
 |\Phi_-^{(R)}(\varphi)\rangle
 &=\bar Q_L\bar Q_R|\omega_-^{(R)}(\varphi)\rangle_{\Delta_V,j},
 \end{aligned}
\end{equation}
where
\begin{equation}\label{eq:omega-half-bps-right}
 |\omega_s^{(R)}(\varphi)\rangle_{\Delta_V,j}
 =\sum_{m,n\geq0}\frac{q^{(m+n)/4}
 Q_{m,n}(\cos\varphi,x_{j,s};q^2,\rho)}
 {(q^2;q^2)_m(q^2;q^2)_n}\,|S^{-s}_{m,n}\rangle .
\end{equation}
Thus $s$ always selects the argument $x_{j,s}$ on the BPS
boundary. In particular, $|\omega_-^{(L)}(\theta)\rangle$ and
$|\omega_+^{(R)}(\varphi)\rangle$ are both expanded in
$|S^-_{m,n}\rangle=|m,XX,n,XX,j\rangle$, while
$|\omega_+^{(L)}(\theta)\rangle$ and $|\omega_-^{(R)}(\varphi)\rangle$
are both expanded in $|S^+_{m,n}\rangle=|m,OO,n,OO,j\rangle$.

Appendix~\ref{app:Solve-half-bps} derives the wavefunctions
directly from the BPS equations. At fixed spectral angle the
half-BPS states are delta-normalized, and their wave packets are
normalizable. To determine the spectral weights we again evaluate
the overlaps at finite chord number before removing the cutoff.

\subsection{Overlaps of BPS and half-BPS states with matter}\label{eq:bps-spec-matter}

Without matter, the entire BPS norm came from a boundary term
at the chord number cutoff. With matter, a chord opened on one
side of $V$ can close on the other. To isolate the contribution
of each BPS boundary, we need to separate the two sides while
keeping track of the total number of open chords.

We first construct an isometry $U$ from a tensor product of two
bosonic Hilbert spaces onto the subspace spanned by the seeds
$|S_{m,n}\rangle$.\footnote{Isometric
factorization of the one-particle Hilbert space in bosonic DSSYK
was developed in Refs.~\cite{xu2024chord,Aguilar-Gutierrez:2025mxf}.}
The BPS and half-BPS wavefunctions are obtained by acting with
supercharges on formal sums of seeds. Since each supercharge
changes the chord number, the isometry alone does not tell us
which terms survive the cutoff on the descendants. We construct
an auxiliary $\mathcal N=2$ quantum mechanics that reproduces
the descendant overlaps at each fixed chord number. As shown
in \eqref{eq:factorized-innerproduct},
each partition of the chords between the two auxiliary factors
contributes a product of two one-sided overlaps.

For a half-BPS state, the finite-energy boundary supplies the
energy factor familiar from \eqref{eq:overlap}, while the BPS
boundary contributes the term that survives at the chord number
cutoff in Section~\ref{ssec:bps-no-matter}. For the fully BPS
state, both factors reduce to boundary terms.

For a neutral matter chord of dimension $\Delta_V>0$ and $|j|<1$,
we write $B_j=q^{1/4-j/2}Z_j$, where $Z_j$ is the squared norm
without matter in \eqref{eq:zero-BPS-norm}. We use the seed norm
$C_{\Delta_V}$ of \eqref{eq:continuum-vertex} and set
$D=\Delta_V+\tfrac12$, $\rho=q^{2D}$ as before.
For the fully BPS state \eqref{eq:full-bps-Phi-1} we find
\begin{equation}\label{eq:overlap-full-bps}
 \langle\Phi_{\Delta_V,j_1}|\Phi_{\Delta_V,j_2}\rangle
 =\delta_{j_1j_2}\,C_{\Delta_V} B_{j_1} B_{-j_1}
   \frac{(q^{2\Delta_V},q^{2\Delta_V+2},q^{2\Delta_V+1\pm j_1};q^2)_\infty}
        {(q^{4\Delta_V+2};q^2)_\infty}.
\end{equation}
For the half-BPS states \eqref{eq:half-BPS-states} and
\eqref{eq:half-BPS-states-right}, let $A,B\in\{L,R\}$ label the BPS
boundary and $s,t=\pm1$ the branch on the finite-energy boundary.
At fixed $\Delta_V,j$ the four families have overlaps
\begin{equation}\label{eq:overlap-half-bps}
 \langle\Phi^{(A)}_s(\theta)|\Phi^{(B)}_t(\varphi)\rangle
 =\delta_{AB}\delta_{st}\,C_{\Delta_V} B_{-sj}E_s(\theta)
  \frac{\delta(\theta-\varphi)}{\mu_{\Delta_V}^{(s)}(\theta)},
\end{equation}
where $E_s(\theta)$ is given in \eqref{eq:Er-def} and
\begin{equation}\label{eq:half-bps-measure}
 \mu_{\Delta_V}^{(s)}(\theta)=\mu_{\Delta_V,-sj}(\theta),\qquad
 \mu_{\Delta_V,j}(\theta)=
 \frac{(e^{\pm2i\theta},\rho^2,q^2;q^2)_\infty}
 {2\pi\bigl(-\rho q^{\pm(j-1)/2}e^{\pm i\theta};q^2\bigr)_\infty}.
\end{equation}
The two signs in the denominator are independent.

Both results involve precisely the matter vertex of
\eqref{eq:continuum-vertex}. Writing
$\chi_s=\pi+\tfrac{i\lambda}{2}(j+s)$ so that
$\cos\chi_s=x_{j,s}$, we have
\begin{equation}
  \mu_{\Delta_V}^{(s)}(\theta)=\mu_0(\theta)\gamma_D(\chi_s,\theta)^2.
\end{equation}
With both boundaries being BPS, the ratio of products in
\eqref{eq:overlap-full-bps} at $j_1=j_2=j$ is
$1/\gamma_D(\chi_-,\chi_+)^2$. Thus the vertex function continues smoothly to the BPS values of its arguments, while each BPS boundary replaces
a continuum normalization by a discrete factor. In
Section~\ref{ssec:two-point-bps} we use the inverse norms to
resolve the spectrum of one boundary Hamiltonian with the other
boundary held in a BPS state.

The two Kronecker deltas in \eqref{eq:overlap-half-bps} have
different origins. The left and right half-BPS states have joint
energies $(0,E_s(\theta))$ and $(E_t(\varphi),0)$, respectively.
Since both bands are gapped for $|j|<1$, these states are orthogonal
to one another and to the fully BPS state. 

For a fixed BPS boundary the two bands can overlap, and at $j=0$
they coincide. Supersymmetry still distinguishes the two branches.
For example, $Q_R$ annihilates $|\Phi^{(L)}_-\rangle$ and
$\bar Q_R$ annihilates $|\Phi^{(L)}_+\rangle$. Hence
\[
 E_+(\varphi)\langle\Phi^{(L)}_-(\theta)|\Phi^{(L)}_+(\varphi)\rangle
 =\langle\Phi^{(L)}_-(\theta)|\{Q_R,\bar Q_R\}|
   \Phi^{(L)}_+(\varphi)\rangle=0 .
\]
Since $E_+(\varphi)>0$, the overlap vanishes. For a right BPS
boundary the same argument uses $H_L$ with the branches interchanged.

The four norm densities are related by two symmetry transformations. Charge conjugation
exchanges the branches, while chord reflection exchanges both the branches
and the boundaries. Each operation sends $(j,s)$ to $(-j,-s)$, preserving the norm and the combination $-sj$ in \eqref{eq:overlap-half-bps}. We therefore need only compute the
overlap for $|\Phi^{(L)}_-(\theta)\rangle$ in the subsequent discussion.

\subsubsection{An isometric factorization}

In the seed state \eqref{eq:omega-half-bps}, the matter chord couples
the two chord numbers through the bivariate polynomial $Q_{m,n}$.
We choose a basis in which $H_L$ acts only on the first index
and the coupling in $H_R$ is proportional to $H_L$. The left BPS
condition then removes this coupling.

For each boundary let $\mathcal H_A^B$ be a bosonic Hilbert space
with orthonormal basis $\{|n)_A\}_{n\geq0}$. We use round brackets
for these auxiliary states. We map the product
basis $|m,n)=|m)_L\otimes|n)_R$ with $(m|n)=\delta_{mn}$ to the span of 
$|S_{m,n}\rangle$ by
\begin{equation}\label{eq:mn-state-def}
 U|m,n)=|m,n\rangle
 =\frac{q^{(m+n)/4}}{\sqrt{C_{\Delta_V}(q^2;q^2)_m(q^2,\rho^2;q^2)_n}}
 \sum_{\ell=0}^n\binom{n}{\ell}_{q^2}
 (-\rho)^{n-\ell}q^{(n-\ell)(n-\ell-1)}
 |S_{m+n-\ell,\ell}\rangle ,
\end{equation}
where $\binom{n}{\ell}_{q^2}=(q^2;q^2)_n/[(q^2;q^2)_\ell
(q^2;q^2)_{n-\ell}]$. Appendix~\ref{app:qfunc} shows that $U$
is an isometry. It mixes only the finitely many seeds with the same total number $2(m+n+1)$ of open chords.

The action of $H_L$ on $\ket{S_{m,n}}$ is given in
\eqref{eq:continuum-seed-action}, and reflection gives the action of $H_R$. In the new basis $|m,n\rangle$ these relations take the triangular form
\begin{gather}
 H_L U=U\widetilde H_L,\qquad H_R U=U\widetilde H_R ,
 \label{eq:intertwine}\\
 \widetilde H_L=h_L,\qquad
 \widetilde H_R=\mathfrak h_R+\rho q^{2\hat n_R}h_L,\qquad
 \hat n_R|n)_R=n|n)_R .
 \label{eq:Htilde-def}
\end{gather}
We use the notation $\mathfrak h_R$ to distinguish this operator
from a copy of $h_L$ acting on the right factor. In the basis
defined by $U$, $h_L$ is independent of the matter dimension
$\Delta_V$, whereas both the diagonal and off-diagonal matrix
elements of $\mathfrak h_R$ depend on $\Delta_V$. Explicitly,
\begin{equation}
 \begin{aligned}
 q^{1/4}h_L|m)_L
 &=s_{m+1}|m+1)_L+c_-|m)_L+s_m|m-1)_L,\\
 q^{1/4}\mathfrak h_R|n)_R
 &=r_{n+1}|n+1)_R+(c_+-c_-\rho q^{2n})|n)_R+r_n|n-1)_R ,
 \end{aligned}
\end{equation}
where $s_m=\sqrt{1-q^{2m}}$,
$r_n=\sqrt{(1-q^{2n})(1-q^{4\Delta_V+2n})}$ and
$c_\pm=-2x_{j,\pm}$.

The left BPS condition $h_L|\alpha^-)_L=0$ is the same $q$-Hermite recurrence as in Section~\ref{ssec:bps-no-matter}. In the
orthonormal basis its formal solution is simply
$|\alpha^-)_L=\sum_{m\geq0}\alpha_m^-|m)_L$ with $\alpha_m^-$
given by \eqref{eq:alpha-def}. On this solution $\widetilde H_R$
reduces to $\mathfrak h_R$, so the remaining equation is
\begin{equation}\label{eq:Pn-def}
 \mathfrak h_R|\theta)_R=E_-(\theta)|\theta)_R,\qquad
 |\theta)_R=\sum_{n\geq0}p_n(\theta)|n)_R,\qquad p_0(\theta)=1 .
\end{equation}
The right recurrence gives the normalized Al-Salam--Chihara polynomials
\begin{equation}\label{eq:pn-def}
 p_n(\theta)=\frac{P_n(\cos\theta\mid a,b;q^2)}
 {\sqrt{(\rho^2,q^2;q^2)_n}},\qquad
 a=-\rho q^{(j-1)/2},\qquad b=-\rho q^{-(j-1)/2}.
\end{equation}
Since $|a|,|b|<1$, their orthogonality measure is purely continuous,
with density $\mu_{\Delta_V,j}(\theta)$ in \eqref{eq:half-bps-measure}.

In this basis the half-BPS seed factorizes as
\begin{equation}\label{eq:factorization}
 |\omega^{(L)}_-(\theta)\rangle_{\Delta_V,j}
 =\sqrt{C_{\Delta_V}}\,U|\alpha^-,\theta)
 =\sqrt{C_{\Delta_V}}\sum_{m,n\geq0}\alpha_m^-p_n(\theta)|m,n\rangle ,
\end{equation}
where $|\alpha^-,\theta)=|\alpha^-)_L\otimes|\theta)_R$.
Appendix~\ref{app:qfunc} proves this identity at each fixed $m+n$,
where the sum is finite.

\subsubsection{The auxiliary $\mathcal{N}=2$ quantum mechanics}

The intertwining relations \eqref{eq:intertwine} determine the
action of both Hamiltonians on the seeds. To see how much this
tells us about the norm of a $Q_LQ_R$ descendant, let $\Pi_{2k}$
project onto states with $2k$ open supercharge chords.
On finite linear combinations of the states $|m,n)$, the supercharge
algebra gives
\[
 \sum_{k\geq0} U^\dagger(Q_LQ_R)^\dagger\Pi_{2k}Q_LQ_R U
 = U^\dagger H_LH_R U
 = \widetilde H_L\widetilde H_R .
\]
For continuum wave packets, this identity gives the two energy
factors in \eqref{eq:QbQ}. For the half-BPS seed
\eqref{eq:factorization}, the left factor $|\alpha^-)_L$ is
nonnormalizable, so we cannot move the supercharges across the
unrestricted inner product. Doing so would give zero by
$h_L|\alpha^-)_L=0$ and discard the boundary term at the cutoff.

We must therefore evaluate each term on the left before summing
over $k$. Each supercharge opens or closes one chord, so the
same $2k$-chord component of the descendant can receive contributions
from seeds with $2k-2$, $2k$ or $2k+2$ chords. The projector
$\Pi_{2k}$ thus prevents us from combining the supercharges into
Hamiltonians at fixed $k$. To keep the amplitudes for opening and
closing a chord separate on each side, we extend the two bosonic
spaces to an auxiliary $\mathcal N=2$ quantum mechanics,
\begin{equation}\label{eq:graded}
 \mathcal H_{\rm aux}=\mathcal H_L\widehat\otimes\mathcal H_R,\qquad
 \mathcal H_A=\mathcal H_A^B\oplus\mathcal H_A^F .
\end{equation}
On each side we introduce fermionic states $|n,\pm)_A$ and set
\begin{equation}
 q_A|n)_A=|n+1,+)_A+|n,-)_A,\qquad q_A|n,\pm)_A=0, \qquad A=L,R .
\end{equation}
The two terms represent opening and closing a chord, respectively.
We denote the extensions of the one-sided supercharges $q_L$ and
$q_R$ to the full auxiliary Hilbert space $\mathcal H_{\rm aux}$ by
\begin{equation}\label{eq:aux-supercharges}
 \mathcal Q_L=q_L\otimes 1,\qquad
 \mathcal Q_R=(-1)^{F_L}\otimes q_R .
\end{equation}
The left fermion parity $(-1)^{F_L}$ implements the grading in
\eqref{eq:graded} and ensures that $\{\mathcal Q_L,\mathcal Q_R\}=0$.

To determine the fermionic inner product, we require that
$\bar q_A$ be the Hermitian adjoint of $q_A$ and that their
anticommutators reproduce the one-sided Hamiltonians on the
bosonic subspaces,
\begin{equation}\label{eq:qlr-anticommutator}
 \{q_L,\bar q_L\}=h_L,\qquad \{q_R,\bar q_R\}=\mathfrak h_R .
\end{equation}
States at different $n$ are orthogonal. At fixed $n$ the two
fermionic states have Gram matrix
\begin{equation}\label{eq:Gram-def}
 [G_A(n)]_{\sigma\tau}={}_A(n,\sigma|n,\tau)_A,
 \qquad \sigma,\tau\in\{+,-\}.
\end{equation}
Since $\bar q_A$ annihilates bosonic states, the matrix elements
of $\{q_A,\bar q_A\}$ are the overlaps of their $q_A$ descendants.
Using the action of $q_A$ above, we find
\[
 \begin{aligned}
 {}_A(n|\{q_A,\bar q_A\}|n+1)_A
 &=[G_A(n+1)]_{+-},\\
 {}_A(n|\{q_A,\bar q_A\}|n)_A
 &=[G_A(n+1)]_{++}+[G_A(n)]_{--}.
 \end{aligned}
\]
The first line fixes the off-diagonal entries. At fixed $j$ the
second fixes only the sum of the squared norms for opening and
closing a chord. To separate them, we require the two processes
to carry the same charge dependence as in \eqref{eq:supercharge-2}.
With $\sigma_L=1$ and $\sigma_R=-1$, opening a chord contributes
the term proportional to $q^{\sigma_A j/2}$ and closing one the
term proportional to $q^{-\sigma_A j/2}$. Matching these coefficients
in $h_L$ and $\mathfrak h_R$ gives
\begin{equation}\label{eq:G-expression}
 \begin{aligned}
 G_L(n)&=q^{-1/4}
 \begin{pmatrix}
  q^{(j-1)/2}&s_n\\
  s_n&q^{-(j-1)/2}
 \end{pmatrix},\\
 G_R(n)&=q^{-1/4}
 \begin{pmatrix}
  q^{-(j+1)/2}(1-q^{2\Delta_V+2n})&r_n\\
  r_n&q^{(j+1)/2}(1-q^{2\Delta_V+2n})
 \end{pmatrix},
 \end{aligned}
\end{equation}
where rows and columns are in order $(+,-)$. At $n=0$ we use the same formulas by convention for the entries
involving $|0,+)_A$, which never appears in the image of $q_A$.

It will turn out to be convenient to assign $2k+1$ chords to the auxiliary state $|k)_A$ and $2k$ to $|k,\sigma)_A$. Only the sum of the two
counts is preserved by $U$. The projector onto $2n$ chords,
with $n\in\tfrac12\mathbb Z_{\geq0}$, is
\begin{equation}\label{eq:pi-def}
 \pi_n^{(A)}|k)_A=\delta_{n,k+1/2}|k)_A,\qquad
 \pi_n^{(A)}|k,\sigma)_A=\delta_{n,k}|k,\sigma)_A .
\end{equation}
For two bosonic sequences $|f)_A=\sum_{k\geq0}f_k|k)_A$ and
$|g)_A=\sum_{k\geq0}g_k|k)_A$, the contribution of the $n$th
fermionic block to the overlap between descendants $q_A |f)_A$ and $ q_A|g)_A$  is therefore
\begin{equation}\label{eq:w-def}
 w_n^{(A)}(f,g)
 ={}_A(f|\bar q_A\pi_n^{(A)}q_A|g)_A
 =\begin{pmatrix}f_{n-1}^*&f_n^*\end{pmatrix}
 G_A(n)\binom{g_{n-1}}{g_n},\qquad n=0,1,\ldots ,
\end{equation}
where $f_{-1}=g_{-1}=0$.

\subsubsection{Evaluating the Norms of BPS states}\label{sec:one-matter-overlaps}

We first compute the half-BPS overlap \eqref{eq:overlap-half-bps},
keeping at most $2N$ open supercharge chords in the descendant
before taking $N\to\infty$,
\begin{equation}\label{eq:to-evaluate-half-bps}
 \langle\Phi^{(L)}_-(\theta)|\Phi^{(L)}_-(\varphi)\rangle
 =\lim_{N\to\infty}\sum_{k=0}^N
 \langle\Pi_{2k}\Phi^{(L)}_-(\theta)|\Pi_{2k}\Phi^{(L)}_-(\varphi)\rangle .
\end{equation}
For continuum states we take the limit after smearing in both
$\theta$ and $\varphi$. Let $\widetilde\Pi_{2k}$ project onto
$2k$ open chords in the auxiliary Hilbert space and define
\[
 \widetilde A=\mathcal Q_L\mathcal Q_R
 +q^{\Delta_V+1/2+\hat n_R}h_L .
\]
At fixed $k$ we obtain
\begin{equation}\label{eq:factorized-innerproduct}
 \begin{aligned}
 &\langle\Pi_{2k}\Phi^{(L)}_-(\theta)|\Pi_{2k}\Phi^{(L)}_-(\varphi)\rangle\\
 &\quad=C_{\Delta_V}(\alpha^-,\theta|U^\dagger(Q_LQ_R)^\dagger
        \Pi_{2k}Q_LQ_R U|\alpha^-,\varphi)\\
 &\quad=C_{\Delta_V}(\alpha^-,\theta|\widetilde A^\dagger
        \widetilde\Pi_{2k}\widetilde A|\alpha^-,\varphi)\\
 &\quad=C_{\Delta_V}(\alpha^-,\theta|(\mathcal Q_L\mathcal Q_R)^\dagger
        \widetilde\Pi_{2k}\mathcal Q_L\mathcal Q_R|\alpha^-,\varphi)\\
 &\quad=C_{\Delta_V}\sum_{m+n=k}w_m^{(L)}(\alpha^-,\alpha^-)
                             w_n^{(R)}(\theta,\varphi).
 \end{aligned}
\end{equation}
In the first equality we write each half-BPS state as a $Q_LQ_R$
descendant using \eqref{eq:half-BPS-states} and insert the
factorized seed \eqref{eq:factorization}. Each seed supplies a
factor of $\sqrt{C_{\Delta_V}}$, and $\Pi_{2k}^2=\Pi_{2k}$ leaves a
single projector. The second equality uses the identity
\eqref{eq:to-prove-AA} proved in Appendix~\ref{app:half-bps-right-sum},
which equates the physical and auxiliary descendant overlaps at
each fixed chord number. In the third equality the left BPS condition $h_L|\alpha^-)_L=0$
removes the second term in $\widetilde A$ on the ket and its
adjoint on the bra. By \eqref{eq:aux-supercharges},
$\mathcal Q_L\mathcal Q_R$ maps the seed into
$\mathcal H_L^F\otimes\mathcal H_R^F$.
On this subspace $\widetilde\Pi_{2k}=\sum_{m+n=k}
\pi_m^{(L)}\otimes\pi_n^{(R)}$ with $m,n$ nonnegative integers.
The last equality follows by evaluating each one-sided overlap
using \eqref{eq:w-def}, with $p_n(\theta)$ and $p_n(\varphi)$
as the two sequences on the right.

Using the shift identity \eqref{eq:qHermite-shift-identity},
we recognize the same boundary term as in
\eqref{eq:zero-BPS-finite-cutoff-norm},
\begin{equation}
 S_M\equiv\sum_{m=0}^M w_m^{(L)}(\alpha^-,\alpha^-)
 =q^{1/4-j/2}\|\Psi_j^{(M)}\|^2
 \xrightarrow[M\to\infty]{} B_j .
\end{equation}
At fixed $n$ the left sum extends to $M=N-n$. Thus
\begin{equation}
 \langle\Phi^{(L)}_-(\theta)|\Phi^{(L)}_-(\varphi)\rangle
 =C_{\Delta_V}\lim_{N\to\infty}\sum_{n=0}^N S_{N-n}w_n^{(R)}(\theta,\varphi)
 =C_{\Delta_V} B_j\sum_{n\geq0}w_n^{(R)}(\theta,\varphi).
\end{equation}
We used $0\leq S_M\leq B_j$ and the absolute convergence of the
right sum for normalizable wave packets.

On the finite-energy boundary we can now move the supercharge
across the inner product. The projectors with integer $n$ resolve
the identity on the image of $q_R$, and $\bar q_R$ annihilates
bosonic states. It follows that
\begin{equation}
 \sum_{n\geq0}w_n^{(R)}(\theta,\varphi)
 ={}_R(\theta|\bar q_R q_R|\varphi)_R
 ={}_R(\theta|\mathfrak h_R|\varphi)_R
 =E_-(\theta)\frac{\delta(\theta-\varphi)}{\mu_{\Delta_V,j}(\theta)} .
\end{equation}
This gives \eqref{eq:overlap-half-bps} for the left $-$ branch.

For the fully BPS state \eqref{eq:full-bps-Phi-1}, the right
sequence becomes $\alpha_n^+(j)=p_n(\chi_+)$. This formal
zero-energy solution of $\mathfrak h_R$ is not square summable.
We therefore keep the cutoff on both sides. Since the norm
contributions are nonnegative, we obtain
\begin{align}
 \|\Phi_{\Delta_V,j}\|^2
 &=C_{\Delta_V}\lim_{N\to\infty}\sum_{n=0}^N
 S_{N-n}\,w_n^{(R)}(\alpha^+,\alpha^+)
 \label{eq:to-evaluate-bps}\\
 &=C_{\Delta_V} B_j\sum_{n\geq0}w_n^{(R)}(\alpha^+,\alpha^+).
 \label{eq:Norm-result-1}
\end{align}
The right sum again reduces to a boundary term. Evaluating it
as in Appendix~\ref{app:full-bps-right-sum} gives
\begin{equation}\label{eq:full-bps-limit-1}
 \sum_{n\geq0}w_n^{(R)}(\alpha^+,\alpha^+)
 =\frac{B_{-j}}{\gamma_D(\chi_-,\chi_+)^2}.
\end{equation}
Together with the left factor $B_j$ this reproduces
\eqref{eq:overlap-full-bps}. In Section~\ref{ssec:two-point-bps}
we relate this norm to the neutral matter two-point function of~\cite{Boruch:2023bte}.

\section{BPS Correlators}\label{sec:correlators}

We use the BPS and half-BPS states of Section~\ref{sec:bps-spectrum}
to compute exact two-point and crossed four-point functions of
neutral matter operators at finite $q$. The two-point function measures the
spectral weights of transitions from a BPS state to other BPS
states or to the continuum at the same charge. The crossed
four-point function encodes how the length of a (BPS-)wormhole responds to a neutral matter perturbation. 

Consider two neutral matter operators $V$ and $W$ of arbitrary
fixed weights $\Delta_V,\Delta_W>0$, inserted in the order $VWVW$.
A cut \emph{along} the
$W$ chord passes \emph{across} the $V$ chord exactly once, so
each half of the disk prepares a one-particle state with one
open $V$ chord. Cutting along $V$ exchanges the roles of $V$ and $W$.
\[
 \begin{tikzpicture}[baseline=-0.55ex,scale=0.9]
  \draw (0,0) circle (1);
  \draw[red,thick] (0,1)--(0,-1);
  \draw[blue,thick] (-1,0)--(1,0);
  \node[red,above] at (0,1) {$V$};
  \node[red,below] at (0,-1) {$V$};
  \node[blue,left] at (-1,0) {$W$};
  \node[blue,right] at (1,0) {$W$};
 \end{tikzpicture}
 \quad\xrightarrow{\ \text{cut along } W\ }\quad
 \begin{tikzpicture}[baseline=-0.55ex,scale=0.9]
  \foreach \s in {1,-1}{
   \begin{scope}[yshift=\s*0.38cm,yscale=\s]
    \draw (1,0) arc (0:180:1);
    \draw[densely dashed,gray] (-1,0)--(1,0);
    \draw[red,thick] (0,1)--(0,0);
    \fill[red] (0,0) circle (1.4pt);
   \end{scope}
  }
  \draw[blue,thick] (-1,0)--(1,0);
  \node[right] at (1.15,0.88) {$\langle\Phi_{\rm out}|$};
  \node[blue,right] at (1.15,0) {$q^{\Delta_W\widehat N}$};
  \node[right] at (1.15,-0.88) {$|\Phi_{\rm in}\rangle$};
 \end{tikzpicture}
\]
When we glue the two halves back together, the $W$ chord crosses
each open supercharge chord once and the $V$ chord once. Since
$V$ contributes $\Delta_V$ to each of $\hat n_X$ and $\hat n_O$,
the full insertion on the one-particle sector is
\[
 q^{\Delta_W(\hat n_X+\hat n_O)}
 =q^{2\Delta_V\Delta_W}\,q^{\Delta_W\widehat N}.
\]
Throughout this section we factor out the mutual crossing weight
$q^{2\Delta_V\Delta_W}$ and use the crossed diagrams to denote
the remaining matrix element
$\mathcal F=\langle\Phi_{\rm out}|q^{\Delta_W\widehat N}|\Phi_{\rm in}\rangle$.
Here $\widehat N$ counts only open supercharge chords, so the
insertion is $e^{-\Delta_W\hat\ell}$ with $\hat\ell=\lambda\widehat N$.

In particular, when BPS and finite-energy
segments alternate, the cut pairs a left half-BPS bra with a
right half-BPS ket. Their two independent excitation energies
enter the Berry curvature in Section~\ref{sec:bps-berry}.

\subsection{Two-point functions}\label{ssec:two-point-bps}

The two insertions of a neutral matter operator $V$ divide the boundary
of the disk into two segments. We take $\Delta_V>0$ and $|j|<1$ and
project either one or both segments onto zero energy. We label a
finite-energy segment by $\theta\in[0,\pi]$ and a BPS segment by
$\chi_\pm=\pi+\tfrac{i\lambda}{2}(j\pm1)$, so that
$\cos\chi_\pm=x_{j,\pm}$ in \eqref{eq:xj-def}.\footnote{Both
$\chi_-$ and $\chi_+$ refer to the same charge sector $j$. The
signs reflect our conventions for the left and right supercharges
in \eqref{eq:supercharge-2}. In the $Q_LQ_R$ channel,
\eqref{eq:one-particle-energies} gives $E_L(\chi_-,j)=0$ and
$E_R(\chi_+,j)=0$.}
A cut across the matter chord leaves one open matter insertion. The boundary
conditions on the two ends of the cut select the states shown below.
\[
 \begin{tikzpicture}[scale=0.85]
  \foreach \x/\leftarc/\rightarc in {0/\chi_-/\chi_+,4.2/\chi_s/\theta,8.4/\theta/\chi_s}{
   \begin{scope}[shift={(\x,0)}]
    \draw (0,0) circle (1);
    \draw[red,thick] (0,1)--(0,-1);
    \node[red,left] at (0,0) {\small $\Delta_V$};
    \node[left] at (-1,0) {\small $\leftarc$};
    \node[right] at (1,0) {\small $\rightarc$};
   \end{scope}
  }
  \node at (0,-1.5) {$|\Phi_{\Delta_V,j}\rangle$};
  \node at (4.2,-1.5) {$|\Phi^{(L)}_{\Delta_V,s}(\theta)\rangle$};
  \node at (8.4,-1.5) {$|\Phi^{(R)}_{\Delta_V,s}(\theta)\rangle$};
 \end{tikzpicture}
\]
Here $s=\pm1$ labels the two branches of \eqref{eq:overlap-half-bps}.

\subsubsection{Two BPS boundaries}\label{sssec:two-bps-boundaries}

When both segments are BPS, we can cut the same two-point disk
either along or across the matter chord. The two cuts prepare
different BPS states, shown here up to normalization.
\[
 \begin{tikzpicture}[scale=0.94, every node/.style={font=\small}]
  \draw (0,0) circle (1);
  \draw[red,thick] (0,1)--(0,-1);
  \node[red,above] at (0,1) {$V$};
  \node[red,below] at (0,-1) {$V$};
  \node[left] at (-1,0) {$\chi_-$};
  \node[right] at (1,0) {$\chi_+$};
  \draw[-{Stealth}] (-1.9,0)--node[above]{along $V$} (-3.65,0);
  \draw[-{Stealth}] (1.9,0)--node[above]{across $V$} (3.65,0);
  \begin{scope}[xshift=-6.05cm]
   \draw (-0.38,1) arc (90:270:1);
   \draw (0.38,1) arc (90:-90:1);
   \draw[red,thick] (0,1)--(0,-1);
   \foreach \x in {-0.38,0.38}
    \draw[gray,densely dashed] (\x,1)--(\x,-1);
   \node[left] at (-1.38,0) {$\chi_-$};
   \node[right] at (1.38,0) {$\chi_+$};
   \node[above] at (-0.93,1) {$\langle\Psi_j|$};
   \node[above] at (0.93,1) {$|\Psi_j\rangle$};
   \node[red,below] at (0,-1) {$q^{\Delta_V\widehat N}$};
  \end{scope}
  \begin{scope}[xshift=5.95cm]
   \foreach \s in {1,-1}{
    \draw (1,0.25*\s) arc (0:180*\s:1);
    \draw[gray,densely dashed] (-1,0.25*\s)--(1,0.25*\s);
    \draw[red,thick] (0,1.25*\s)--(0,0.25*\s);
    \fill[red] (0,0.25*\s) circle (1.4pt);
    \node[left] at (-0.92,0.84*\s) {$\chi_-$};
    \node[right] at (0.92,0.84*\s) {$\chi_+$};
   }
   \node[above] at (0,1.25) {$\langle\Phi_{\Delta_V,j}|$};
   \node[below] at (0,-1.25) {$|\Phi_{\Delta_V,j}\rangle$};
  \end{scope}
 \end{tikzpicture}
\]
A cut \emph{along} the matter chord leaves the zero-particle BPS state
$|\Psi_j\rangle$ on either side. Each open supercharge chord
crossing the cut contributes $q^{\Delta_V}$, so the matter chord acts
by $q^{\Delta_V\widehat N}$. With the normalization of
\eqref{eq:psi-def}, we write
\begin{equation}\label{eq:bps-2pt-def}
 G_{\Delta_V,j}=\langle\Psi_j|q^{\Delta_V\widehat N}|\Psi_j\rangle,
 \qquad Z_j=\langle\Psi_j|\Psi_j\rangle .
\end{equation}
The normalized two-point function is $G_{\Delta_V,j}/Z_j$.
In our charge convention $j=-2j_R$, the result of~\cite{Boruch:2023bte} takes a simple form in terms of the
vertex defined in \eqref{eq:continuum-vertex},
\begin{equation}\label{eq:bps-2pt-final}
 G_{\Delta_V,j}=(1-q^{2\Delta_V})\,
 \gamma_{\Delta_V+\frac12}(\chi_-,\chi_+)^2 .
\end{equation}

A cut \emph{across} the matter chord prepares the unit state
$|V\rangle$ on each half of the disk. The boundary conditions
$\chi_-$ and $\chi_+$ project it onto the common kernel of $H_L$
and $H_R$. By the uniqueness argument in
Section~\ref{ssec:bps-matter}, this projection is
\[
 P_LP_R|V\rangle
 =\frac{\langle\Phi_{\Delta_V,j}|V\rangle}
       {\|\Phi_{\Delta_V,j}\|^2}\,|\Phi_{\Delta_V,j}\rangle
 =-\frac{C_{\Delta_V}}{\|\Phi_{\Delta_V,j}\|^2}\,|\Phi_{\Delta_V,j}\rangle .
\]
The coefficient follows from the normalization in
\eqref{eq:full-bps-Phi-1} and \eqref{eq:omega-full-bps}.
Only the $m=n=0$ term, $|X V X\rangle$, can leave
$|V\rangle$ after $Q_LQ_R$ closes both supercharge chords.
In one contraction both supercharge chords cross $V$, while
in the other neither does. The chord rules \eqref{eq:OXL-2} and
\eqref{eq:OXR-2} therefore give $\langle V|\Phi_{\Delta_V,j}\rangle
=q^{1/2}(q^{2\Delta_V}-1)=-C_{\Delta_V}$.
Gluing the two halves gives
\[
 \frac{G_{\Delta_V,j}}{Z_j}
 =Z_j\langle V|P_LP_R|V\rangle
 =Z_j\,\frac{C_{\Delta_V}^2}{\|\Phi_{\Delta_V,j}\|^2}.
\]
The factor $Z_j$ comes from dividing by the disk amplitude without
matter, $1/Z_j$. Substituting $e^{i\chi_\pm}=-q^{(j\pm1)/2}$ into
\eqref{eq:continuum-vertex} gives the four arguments $q^{2\Delta_V}$,
$q^{2\Delta_V+2}$ and $q^{2\Delta_V+1\pm j}$ that enter the norm
\eqref{eq:overlap-full-bps}. The two cuts are related by
\begin{equation}\label{eq:bps-2pt-norm-comparison}
 \frac{\langle\Phi_{\Delta_V,j}|\Phi_{\Delta_V,j}\rangle}{C_{\Delta_V} B_jB_{-j}}
 =\frac{1}{\gamma_{\Delta_V+\frac12}(\chi_-,\chi_+)^2}
 =\frac{1-q^{2\Delta_V}}{G_{\Delta_V,j}} .
\end{equation}
Thus, up to the normalization factors, the two-point
function is inversely proportional to the squared norm of the fully BPS one-particle state. This inverse dependence comes from the projector onto $|\Phi_{\Delta_V,j}\rangle$. When we release one of
the two BPS projections, the same argument applies to each half-BPS
branch. Its spectral weight is inversely proportional to the
coefficient of $\delta(\theta-\varphi)$ in \eqref{eq:overlap-half-bps}.

\subsubsection{One BPS boundary}

Projecting only one boundary segment onto zero energy lets us
measure how strongly $V$ couples BPS states to the states in the continuum.
The state created by the first insertion propagates for Euclidean
time $\tau\geq0$ before the second insertion returns it to the BPS
sector. For Hermitian $V$, the normalized two-point function is
\begin{equation}\label{eq:half-bps-2pt-def}
 \mathcal C_{\Delta_V,j}^{(A)}(\tau)
 =\frac{\overline{\operatorname{Tr}_j(P V e^{-\tau H}V)}}
       {\overline{\operatorname{Tr}_j P}}
 =Z_j\langle V|P_A e^{-\tau H_{\bar A}}|V\rangle .
\end{equation}
Here $P$ is the microscopic BPS projector and the overline denotes
the disorder average. In the chord description, $P_A$ fixes the
energy on boundary $A=L,R$ to zero, while $H_{\bar A}$ generates
Euclidean evolution on the opposite boundary.

For $A=L$, we first cut \emph{along} the matter chord. The left
segment prepares $\langle\Psi_j|$ after normalization by the disk
without matter. On the right we use the zero-particle spectral
resolution applied to the empty word,
\[
 |\Omega,j\rangle=\frac{|\Psi_j\rangle}{Z_j}
 +\sum_{s=\pm1}\int_0^\pi
 \frac{\mu_0(\theta)\,\dd\theta}{E_s(\theta)}\,|T_s(\theta)\rangle .
\]
The empty-word coefficient $q^{1/4-sj/2}$ in \eqref{eq:wavefunc-0}
cancels the same factor in the norm density \eqref{eq:continuum-zero-norm}.
Evolving the right segment for time $\tau$ then gives
\begin{equation}\label{eq:half-bps-2pt}
 \newcommand{\BPSprobeDisk}[2]{%
  \begin{tikzpicture}[baseline=-0.55ex,scale=0.8,every node/.style={font=\small}]
   \draw (0,0) circle (1);
   \draw[red,thick] (0,1)--(0,-1);
   \node[red,left] at (0,0) {$\Delta_V$};
   \node[left] at (-1,0) {$#1$};
   \node[right] at (1,0) {$#2$};
  \end{tikzpicture}}
 \underbrace{\BPSprobeDisk{P_L}{e^{-\tau H_R}}}_{\displaystyle
   \mathcal C_{\Delta_V,j}^{(L)}(\tau)}
 =\underbrace{\BPSprobeDisk{\chi_-}{\chi_+}}_{\displaystyle
   G_{\Delta_V,j}/Z_j}
 +\sum_{s=\pm1}\int_0^\pi\dd\theta\,e^{-\tau E_s(\theta)}
 \underbrace{\BPSprobeDisk{\chi_s}{\theta}}_{\displaystyle
   \mathcal W_{\Delta_V,j}^{(s)}(\theta)} .
\end{equation}
The first term on the right-hand side of \eqref{eq:half-bps-2pt},
$G_{\Delta_V,j}/Z_j$, is the fully BPS two-point function computed
in Section~\ref{sssec:two-bps-boundaries}. It remains to evaluate
the second term. For each half-BPS branch $s$, we find the spectral
weight per unit angle
\begin{equation}\label{eq:half-bps-2pt-weight}
 \begin{aligned}
 \mathcal W_{\Delta_V,j}^{(s)}(\theta)
 &=\frac{Z_j C_{\Delta_V}}{B_{-sj}}\,
   \frac{\mu_{\Delta_V}^{(s)}(\theta)}{E_s(\theta)}\\
 &=q^{1/4-sj/2}(1-q^{2\Delta_V})\,
   \frac{\mu_0(\theta)}{E_s(\theta)}
   \gamma_{\Delta_V+\frac12}(\chi_s,\theta)^2 .
 \end{aligned}
\end{equation}
Here $E_s$ and $\mu_0$ are given in \eqref{eq:Er-def} and
\eqref{eq:continuum-zero-norm}. In the second line we used
\eqref{eq:half-bps-measure} to isolate the same matter vertex
as in \eqref{eq:bps-2pt-final}. One BPS angle is now replaced
by the real spectral angle $\theta$ of the excited state.

Cutting \emph{across} the matter chord gives the same overlap
$-C_{\Delta_V}$ for the left $s=-1$ branch as for the fully BPS state.
Charge conjugation and reflection then give $sC_{\Delta_V}$ for a
left BPS boundary and $-sC_{\Delta_V}$ for a right BPS boundary.
Their squared magnitudes are identical, so
$\mathcal C_{\Delta_V,j}^{(R)}(\tau)=\mathcal C_{\Delta_V,j}^{(L)}(\tau)$.
Dividing $C_{\Delta_V}^2$ by the norm density \eqref{eq:overlap-half-bps}
and multiplying by $Z_j$ gives the first line of
\eqref{eq:half-bps-2pt-weight}.

We can check this weight independently using the cut along $V$,
which gives
\begin{equation}\label{eq:half-bps-2pt-vertex}
 \mathcal W_{\Delta_V,j}^{(s)}(\theta)
 =\frac{\mu_0(\theta)}{E_s(\theta)}
  \langle\Psi_j|q^{\Delta_V\widehat N}|T_s(\theta)\rangle .
\end{equation}
Indeed, the two components of $|n;s\rangle$ in \eqref{eq:npm-def}
have $2n$ and $2n+2$ open chords. Their overlaps with $|\Psi_j\rangle$
cancel by the BPS equations. The matter chord weights the second
component by an extra $q^{2\Delta_V}$, so \eqref{eq:psi-def} gives
\[
 \langle\Psi_j|q^{\Delta_V\widehat N}|n;s\rangle
 =q^{1/4-sj/2}(1-q^{2\Delta_V})\,
 q^{(2\Delta_V+3/4)n}H_n(x_{j,s};q^2).
\]
Summing \eqref{eq:wavefunc-0} with the $q$-Hermite Poisson kernel
reproduces the second line of \eqref{eq:half-bps-2pt-weight}.

Since both branches are gapped for $|j|<1$, the large-$\tau$ limit
isolates the fully BPS contribution $G_{\Delta_V,j}/Z_j$. At
$\tau=0$ the matter chord crosses no open chords. The zero-particle
resolution therefore gives the sum rule
\begin{equation}\label{eq:half-bps-2pt-sum-rule}
 1=\langle\Psi_j|q^{\Delta_V\widehat N}|\Omega,j\rangle
 =\frac{G_{\Delta_V,j}}{Z_j}
 +\sum_{s=\pm1}\int_0^\pi\dd\theta\,\mathcal W_{\Delta_V,j}^{(s)}(\theta).
\end{equation}
In the cut across $V$, the left-hand side is
$Z_j\|P_A|V\rangle\|^2$ by \eqref{eq:half-bps-2pt-def}. The
terms on the right are $Z_j$ times the squared norms of the
projections of $P_A|V\rangle$ onto the fully BPS state and the
two half-BPS branches. Any additional orthogonal component would
contribute positive weight, contradicting \eqref{eq:half-bps-2pt-sum-rule}.

To extend this conclusion to all of $\ker H_A$ in the neutral sector,
recall the construction of finite words in Section~\ref{ssec:bps-matter}.
Supercharges on opposite boundaries anticommute, so $P_A$
annihilates any product containing $Q_A$ or $\bar Q_A$. For
$J_L+J_R=0$, the remaining products contain equal numbers of
$Q_{\bar A}$ and $\bar Q_{\bar A}$ and hence preserve $j$.
By nilpotency, only alternating products survive. Thus powers
of $Q_{\bar A}\bar Q_{\bar A}$ and $\bar Q_{\bar A}Q_{\bar A}$
acting on $P_A|V\rangle$ span the projected words. Each of these
two operators acts by $E_s(\theta)$ on one branch and vanishes
on the other and on the fully BPS state. The closed span of the
fully BPS state and the half-BPS wave packets therefore contains
every projected word, even at $j=0$ where the two bands coincide.

We have therefore resolved the spectrum of $H_{\bar A}$ with
$H_A=0$. On the neutral one-particle sector at fixed $j$,
\begin{equation}\label{eq:one-bps-resolution}
 P_A=
 \frac{|\Phi_{\Delta_V,j}\rangle\langle\Phi_{\Delta_V,j}|}
      {\|\Phi_{\Delta_V,j}\|^2}
 +\sum_{s=\pm1}\int_0^\pi
 \frac{\mu_{\Delta_V}^{(s)}(\theta)\,\dd\theta}
      {C_{\Delta_V}B_{-sj}E_s(\theta)}
 |\Phi_s^{(A)}(\theta)\rangle\langle\Phi_s^{(A)}(\theta)| .
\end{equation}
This is the identity on $\ker H_A$. The first term is $P_LP_R$,
while the continuum resolves $P_A(1-P_{\bar A})$, the projector
onto half-BPS states with $E_A=0$ and $E_{\bar A}>0$.

The fully BPS term in \eqref{eq:half-bps-2pt-sum-rule} has a
simple relation to the BPS degeneracy $D_{\rm BPS}=\operatorname{Tr}_j P$.
At fixed $0<q<1$, taking $\Delta_V\to\infty$ in \eqref{eq:bps-2pt-def}
projects onto the empty chord state. We thus recover the fraction
of BPS states in the charge sector $j$ \cite{Boruch:2023bte},
\[
 \lim_{\Delta_V\to\infty}\frac{G_{\Delta_V,j}}{Z_j}
 =\frac{1}{Z_j}
 =\frac{\overline{D_{\rm BPS}}}{\operatorname{Tr}_j\mathbf 1}.
\]
At finite $\Delta_V$, the normalized two-point function \cite{Boruch:2023bte} measures the mean square of the
eigenvalues of $PVP$ within the BPS subspace.

If we perturb the Hamiltonian by $H\to H+gV$, these
eigenvalues give the first-order energy shifts per unit $g$.
Thus a neutral perturbation can split the BPS degeneracy at
fixed $R$-charge whenever $PVP$ is not proportional to
$P$. The half-BPS weights measure the squared transition amplitudes
from BPS states to the continuum. We use these matrix elements of
$(1-P)VP$ to compute the Berry curvature in
Section~\ref{sec:bps-berry}.

\subsection{Crossed four-point functions}

We first evaluate the crossed four-point function with all four
boundary segments BPS. We then consider two BPS segments, either
adjacent or opposite. In these configurations the $W$ chord can
connect different half-BPS states, so the relative signs that
dropped out of the two-point function now matter.

\subsubsection{Four BPS boundary segments}

If all four segments are BPS, the state on either side of the $W$ chord
is $|\Phi_{\Delta_V,j}\rangle$. The crossed correlator is then the
diagonal matrix element
\begin{equation} \label{eq:full-BPS-cr4pt}
   \mathcal F_j(\Delta_V,\Delta_W) \equiv \langle\Phi_{\Delta_V,j}|q^{\Delta_W\widehat N}|\Phi_{\Delta_V,j}\rangle = \,
\begin{tikzpicture}[baseline=-0.55ex, scale=0.9]
  \draw (0,0)  circle (1);
  \draw[blue,thick] (-1,0) -- (1,0);
  \draw[red,thick] (0,1) -- (0,-1);
  \node[blue] at (.42,-.30) {\small $\Delta_W$};
  \node[red] at (-.37,.40) {\small $\Delta_V$};
  \node at (45:1.3) {\small $\chi_+$};
  \node at (135:1.3) {\small $\chi_-$}; 
  \node at (225:1.3) {\small $\chi_-$}; 
  \node at (315:1.3) {\small $\chi_+$}; 
\end{tikzpicture}\, .
\end{equation}
Since $q=e^{-\lambda}$, the definition of the bare length operator
$\hat\ell=\lambda\widehat N$ gives
$q^{\Delta_W\widehat N}=e^{-\Delta_W\hat\ell}$. Thus
\begin{equation}
  \frac{\mathcal F_j(\Delta_V,\Delta_W)}{\langle\Phi_{\Delta_V,j}|\Phi_{\Delta_V,j}\rangle}
    =\langle e^{-\Delta_W\hat\ell}\rangle_{\Phi_{\Delta_V,j}} .
\end{equation}
To evaluate the unnormalized matrix element, we use the
factorization of the overlap at fixed chord number from
Section~\ref{sec:one-matter-overlaps}. As shown in
Appendix~\ref{app:full-bps-cr4pt}, the two sums combine into a
$U_q(\mathfrak{su}(1,1))$ $6j$-symbol and a ratio of the vertices
that entered the two-point function,
\begin{equation}
 \mathcal F_j(\Delta_V,\Delta_W)
 = q(1-q^{2\Delta_V})^2(1-q^{2\Delta_W})^2
    \frac{\gamma_{\Delta_W+\frac12}(\chi_-,\chi_+)^2}
         {\gamma_{\Delta_V+\frac12}(\chi_-,\chi_+)^2}
    \left\{\begin{matrix}
         \Delta_V+\tfrac12 & \chi_- & \chi_+\\
         \Delta_W+\tfrac12 & \chi_- & \chi_+
    \end{matrix}\right\}_{q^2}.
 \label{eq:full-bps-crossed-six-j}
\end{equation}
The two limits of the weight $\Delta_W$ have a simple interpretation.
At $\Delta_W=0$ the insertion acts as the identity, and we recover
the full norm \eqref{eq:overlap-full-bps},
\begin{equation}
  \mathcal{F}_j(\Delta_V, 0)=C_{\Delta_V} B_j B_{-j} \gamma_{\Delta_V+\frac{1}{2}}\left(\chi_{-}, \chi_{+}\right)^{-2}.
\end{equation}
As $\Delta_W\to\infty$, the insertion suppresses every sector with
$\widehat N>0$. Only the bare matter chord survives, so the
correlator reduces to the squared overlap $C_{\Delta_V}^2$ found
in Section~\ref{ssec:two-point-bps},
\begin{equation}
  \lim _{\Delta_W \rightarrow \infty} \mathcal{F}_j\left(\Delta_V, \Delta_W\right)=q\left(1-q^{2 \Delta_V}\right)^2 .
\end{equation}

\subsubsection{Two BPS boundary segments}

With one BPS segment on each side of the $W$ chord, each half of the
disk prepares a half-BPS state. We take the bra to be left
half-BPS and label the finite-energy segments above and below
the chord by $\theta$ and $\varphi$, respectively.
For a left half-BPS ket the two BPS segments are adjacent,
\begin{equation}\label{eq:cr4pt-half-def}
 \mathcal F^{(LL)}_{j,s_1s_2}(\Delta_V,\Delta_W|\theta,\varphi)
 =\langle\Phi^{(L)}_{\Delta_V,s_1}(\theta)|
 q^{\Delta_W\widehat N}|\Phi^{(L)}_{\Delta_V,s_2}(\varphi)\rangle
 =\,\begin{tikzpicture}[baseline=-0.55ex,scale=0.9]
  \draw (0,0) circle (1);
  \draw[blue,thick] (-1,0) -- (1,0);
  \draw[red,thick] (0,1) -- (0,-1);
  \node[blue] at (.42,-.30) {\small $\Delta_W$};
  \node[red] at (-.37,.40) {\small $\Delta_V$};
  \node at (135:1.35) {\small $\chi_{s_1}$};
  \node at (45:1.35) {\small $\theta$};
  \node at (315:1.35) {\small $\varphi$};
  \node at (225:1.35) {\small $\chi_{s_2}$};
 \end{tikzpicture}\, .
\end{equation}
For a right half-BPS ket the BPS and finite-energy segments
alternate around the disk,
\begin{equation}\label{eq:cr4pt-lr-def}
 \mathcal F^{(LR)}_{j,s_1s_2}(\Delta_V,\Delta_W|\theta,\varphi)
 =\langle\Phi^{(L)}_{\Delta_V,s_1}(\theta)|
 q^{\Delta_W\widehat N}|\Phi^{(R)}_{\Delta_V,s_2}(\varphi)\rangle
 =\,\begin{tikzpicture}[baseline=-0.55ex,scale=0.9]
  \draw (0,0) circle (1);
  \draw[blue,thick] (-1,0) -- (1,0);
  \draw[red,thick] (0,1) -- (0,-1);
  \node[blue] at (.42,-.30) {\small $\Delta_W$};
  \node[red] at (-.37,.40) {\small $\Delta_V$};
  \node at (135:1.35) {\small $\chi_{s_1}$};
  \node at (45:1.35) {\small $\theta$};
  \node at (315:1.35) {\small $\chi_{s_2}$};
  \node at (225:1.35) {\small $\varphi$};
 \end{tikzpicture}\, .
\end{equation}
In the $LL$ configuration the left boundary remains BPS while the
right boundary can change energy. In the $LR$ configuration the
insertion takes the left boundary from energy $E_{s_2}(\varphi)$ to
zero and excites the right boundary to energy $E_{s_1}(\theta)$.
These two energies enter independently in the Berry curvature
calculation of Section~\ref{sec:bps-berry}.

The two diagrams illustrate the origin of the $6j$-symbol. Label the
boundary segments clockwise from the upper left by $\xi_1,\ldots,\xi_4$.
Going clockwise from $\xi_1$ to $\xi_3$, we encounter $V$ and then
$W$, with intermediate label $\xi_2$. Going counterclockwise, we
encounter $W$ and then $V$, with intermediate label $\xi_4$.
In bosonic DSSYK the $U_q(\mathfrak{su}(1,1))$ $6j$-symbol relates
these two choices of intermediate state~\cite{Berkooz:2018jqr,xu2024chord}.
Here the supercharges determine the effective weights $D=\Delta_V+\tfrac12$
and $u$ of the two chords. For each pair of weights we recover the
same bosonic crossing kernel, which in our vertex normalization reads
\begin{equation}\label{eq:cr4pt-half-kernel}
 \mathcal K(D,u\mid\xi_1,\xi_2,\xi_3,\xi_4)
 =\frac{\gamma_u(\xi_1,\xi_4)\gamma_u(\xi_2,\xi_3)}
 {\gamma_D(\xi_1,\xi_2)\gamma_D(\xi_4,\xi_3)}
 \left\{\begin{matrix}
 D & \xi_1 & \xi_2\\
 u & \xi_3 & \xi_4
 \end{matrix}\right\}_{q^2}.
\end{equation}
The two diagrams differ only in the order of the lower two angles,
\begin{equation}\label{eq:cr4pt-lr-kernel}
 \begin{aligned}
 \mathcal K^{(LL)}_{s_1s_2}(D,u)
 &=\mathcal K(D,u\mid\chi_{s_1},\theta,\varphi,\chi_{s_2}),\\
 \mathcal K^{(LR)}_{s_1s_2}(D,u)
 &=\mathcal K(D,u\mid\chi_{s_1},\theta,\chi_{s_2},\varphi).
 \end{aligned}
\end{equation}

The seed states in \eqref{eq:omega-half-bps} and
\eqref{eq:omega-half-bps-right} determine which values of $u$
contribute. Since reflection interchanges the branch labels,
pairing two $XX$ states or two $OO$ states corresponds to $s_1=s_2$
in $LL$ and $s_1=-s_2$ in $LR$. In each case the correlator
contains one term with the kernel evaluated at $u=\Delta_W$ and
another at $u=\Delta_W+1$. The remaining branch combinations pair
an $XX$ state with an $OO$ state and give a single kernel at
$u=\Delta_W+\tfrac12$.

For $s=\pm1$ we write $\bar s=-s$. With $\psi$ standing for
either $\theta$ or $\varphi$, we define
\begin{equation}\label{eq:cr4pt-half-coefficients}
 \begin{aligned}
 a_s(\theta,\varphi)
 &=q^{(1-sj)/2}+q^{2\Delta_W-(1-sj)/2}
   +\frac{2q^{2\Delta_W}}{1+q^{2\Delta_W}}(\cos\theta+\cos\varphi),\\
 b_s(\psi)
 &=\prod_{\eta=\pm1}\left(1+q^{2\Delta_W-(1+sj)/2}e^{i\eta\psi}\right).
 \end{aligned}
\end{equation}
Using $C_{\Delta_V}$ from \eqref{eq:continuum-vertex} and suppressing
the arguments $(\Delta_V,\Delta_W|\theta,\varphi)$, we find for
adjacent BPS segments
\begin{align}
 \mathcal F^{(LL)}_{j,ss}
 &=C_{\Delta_V}\frac{1-q^{2\Delta_W}}{1+q^{2\Delta_W}}
 \Big[q^{sj/2}(1-q^{2\Delta_W-1-sj})
 a_s(\theta,\varphi)\,\mathcal K^{(LL)}_{ss}(D,\Delta_W)
 \notag\\[-2pt]
 &\phantom{=C_{\Delta_V}\frac{1-q^{2\Delta_W}}{1+q^{2\Delta_W}}\Big[}
 {}-q^{2\Delta_V+1/2}(1-q^{4\Delta_W+2})
 \mathcal K^{(LL)}_{ss}(D,\Delta_W+1)\Big],
 \label{eq:cr4pt-half-bps-result}\\
 \mathcal F^{(LL)}_{j,s\bar s}
 &=-C_{\Delta_V}^2(1-q^{2\Delta_W})^2\,\mathcal K^{(LL)}_{s\bar s}(D,\Delta_W+\tfrac12).
 \label{eq:cr4pt-mixed}
\end{align}
For alternating BPS and finite-energy segments we obtain
\begin{equation}\label{eq:cr4pt-lr-result}
 \begin{aligned}
 \mathcal F^{(LR)}_{j,ss}
 &=-C_{\Delta_V}^2(1-q^{2\Delta_W})^2\,\mathcal K^{(LR)}_{ss}(D,\Delta_W+\tfrac12),\\[2pt]
 \mathcal F^{(LR)}_{j,s\bar s}
 &=\frac{q^{1/2}C_{\Delta_V}}{(1+q^{2\Delta_W})^2}
 \Big[b_s(\varphi)b_{\bar s}(\theta)\,\mathcal K^{(LR)}_{s\bar s}(D,\Delta_W)\\
 &\phantom{=\frac{q^{1/2}C_{\Delta_V}}{(1+q^{2\Delta_W})^2}\Big[}
 {}-q^{2\Delta_V}(1-q^{4\Delta_W})(1-q^{4\Delta_W+2})
 \mathcal K^{(LR)}_{s\bar s}(D,\Delta_W+1)\Big].
 \end{aligned}
\end{equation}
The correlators above are finite for every $\Delta_W>0$, even
when individual kernels are singular. For example, in
\eqref{eq:cr4pt-half-bps-result}
the factor $1-q^{2\Delta_W-1-sj}$ cancels the pole of
$\gamma_{\Delta_W}(\chi_s,\chi_s)^2$ at $2\Delta_W=1+sj$.
In \eqref{eq:cr4pt-lr-result}, the polynomial series
\eqref{eq:cr4pt-lr-bilinear} for $\mathcal K^{(LR)}_{s\bar s}(D,\Delta_W)$
converges only for $\Delta_W>(1-sj)/4$. Throughout, we understand
all such expressions by analytic continuation from sufficiently
large $\Delta_W$, keeping each kernel together with its prefactor.

Consider, for example, $\mathcal F^{(LR)}_{j,--}$. The supercharge
algebra reduces the matrix element to an overlap of $XX$ seeds
with weight $q^{2u(m+n)}$, where $u=\Delta_W+\tfrac12$.
The intertwiner $U$ in \eqref{eq:mn-state-def} preserves the total
level $m+n$. In the auxiliary product basis, both the seed
wavefunctions and the weight factorize, so we can sum over $m$
and $n$ independently. The $q$-Hermite sum over $m$ gives
$\gamma_u(\chi_-,\varphi)^2$, while the Al-Salam--Chihara sum
over $n$ gives the $6j$-symbol and the remaining vertex factors
in \eqref{eq:cr4pt-half-kernel}. Here $\theta$ and $\varphi$
label the intermediate states for the two orders of insertion.
We derive the two lines of \eqref{eq:cr4pt-lr-result} in
Appendices~\ref{app:cr4pt-lr-equal} and \ref{app:cr4pt-lr-opposite},
respectively.

The fully BPS correlator encodes the distribution of wormhole lengths
in the BPS state. The half-BPS correlators resolve transitions between
BPS states and the finite-energy continuum. To interpret these observables
in super-JT gravity, we next identify the gravitational counterparts of
the length operator and the two
boundary Hamiltonians.

\section{The Schwarzian limit and $\mathcal{N}=2$ super-JT gravity}\label{sec:schwarzian}

We show that the Schwarzian limit of $\mathcal N=2$ DSSYK reproduces
the boundary Hamiltonians of super-JT gravity coupled to matter.
We consider a single neutral matter insertion of weight $\Delta>0$
at fixed charge $j$. On the subspace of $\mathcal H_{\Delta,j}$
spanned by $\ket{S_{m,n}}$, the rescaled DSSYK Hamiltonians reduce
to the differential operators $H_L^{\rm sch}$ and $H_R^{\rm sch}$
defined in \eqref{eq:Hsch-def-1}.

In the Penington--Witten gauge~\cite{PeningtonWitten:2024superJT}, let
$H_{L/R}^{\rm PW}$ denote the super-JT Hamiltonians restricted to
states with $p_a=j/2$ and all four fermion modes occupied. We construct
a single unitary transformation $\mathcal U$ that identifies the two
pairs of Hamiltonians with the boundary labels exchanged,\footnote{The
exchange of $L$ and $R$ is purely conventional. The left boundary
in our DSSYK notation is the right boundary in the Penington--Witten
convention, and vice versa.}
\begin{equation}
 H_L^{\rm sch}=\mathcal U H_R^{\rm PW}\mathcal U^\dagger,\qquad
 H_R^{\rm sch}=\mathcal U H_L^{\rm PW}\mathcal U^\dagger .
 \label{eq:sch-summary}
\end{equation}

In Section~\ref{sec:sch-limit} we derive the Schwarzian Hamiltonians
from the recursion relations for the DSSYK wavefunctions.
Sections~\ref{sec:jt-review} and~\ref{sec:pw-H} review the
super-JT construction of~\cite{PeningtonWitten:2024superJT}.
We first recall how the constraints on the two boundary particles
and the matter determine the physical Hilbert space, then review
how the boundary Hamiltonians act on the component with all four
fermion modes occupied. In Section~\ref{sec:sch-match} we construct
$\mathcal U$, establish \eqref{eq:sch-summary}, and identify the
renormalized chord length $l_L+l_R$ with the wormhole length $2\rho$.

\subsection{Taking the Schwarzian limit}\label{sec:sch-limit}

We take the Schwarzian limit of $H_L$ and $H_R$ on the subspace
spanned by the seeds $|S_{m_L,m_R}\rangle$. The left and right
chord levels $m_L$ and $m_R$ label words with $2m_L+1$ and
$2m_R+1$ open supercharge chords, respectively. In the Schwarzian
limit the levels become large and the wavefunctions depend on
continuous length variables.

The isometry $U|m,n)=|m,n\rangle$ in \eqref{eq:mn-state-def}
gives an orthonormal basis in which the two Hamiltonians take
the triangular form \eqref{eq:Htilde-def}. The auxiliary chord
levels $m,n$ satisfy $m+n=m_L+m_R$ for every seed in the expansion of
$|m,n\rangle$, so the total number of open chords is $2(m+n+1)$.
Let $\psi_{m,n}=\langle\theta_L,\theta_R|U|m,n)$ be the
wavefunction of a joint energy eigenstate in this basis.
Acting with $H_s$ on the bra or on the ket gives
\begin{equation}
  E_s \psi_{m,n}=\langle\theta_L,\theta_R|H_sU|m,n)
  =\langle\theta_L,\theta_R|U\widetilde H_s|m,n),\quad s = L ,R 
\end{equation}
The action of $\widetilde H_s$ on the auxiliary levels gives
the recursions
\begin{equation}
 \begin{aligned}
 q^{1/4}E_L\psi_{m,n}
 &=s_{m+1}\psi_{m+1,n}+s_m\psi_{m-1,n}+c_-\psi_{m,n},\\
 q^{1/4}(E_R-d_n E_L)\psi_{m,n}
 &=r_{n+1}\psi_{m,n+1}+r_n\psi_{m,n-1}
   +(c_+-c_-d_n)\psi_{m,n}.
 \end{aligned}
 \label{eq:sch-overlap-recursion}
\end{equation}
where $d_n=q^{2\Delta+1+2n}$, $\epsilon=-\log q^2=2\lambda$, and
\begin{equation}
  s_m=\sqrt{1-q^{2 m}}, \quad r_n=\sqrt{\left(1-q^{2 n}\right)\left(1-q^{2 n+4 \Delta}\right)}, \quad c_{ \pm}=2 \cosh \left(\epsilon \nu_{ \pm}\right), \quad \nu_{ \pm}=\frac{j \pm 1}{4} .
\end{equation}
Since $s_0=r_0=0$, the recursions terminate at $m=0$ and $n=0$,
respectively. We approach the lower edge of the spectrum
\eqref{eq:one-particle-energies} by taking $\epsilon\to0^+$ at
fixed $k_L,k_R$ and fixed renormalized lengths $l_L,l_R$, where
\begin{equation}
 \theta_s=\pi-\epsilon k_s,\qquad
 l_L=\epsilon m+2\log\epsilon,\qquad l_R=\epsilon n .
 \label{eq:sch-scaling}
\end{equation}
The different shifts in $l_L$ and $l_R$ reflect the asymmetry
of the auxiliary basis. In the seed basis we treat the two
chord levels symmetrically, holding $L_s=\epsilon m_s+\log\epsilon$
fixed for $s=L,R$. One can recover \eqref{eq:sch-scaling} by
inverting \eqref{eq:mn-state-def} and examining the distribution
of $m,n$ in the expansion of $|S_{m_L,m_R}\rangle$ at fixed
$L_L,L_R$. The change of basis preserves the total level and
hence the total renormalized length $l_L+l_R=L_L+L_R$.
We use the auxiliary levels because they
simplify the recursions \eqref{eq:sch-overlap-recursion}.
The unitary transformation in \eqref{eq:sch-summary} will relate
the resulting Hamiltonians to the symmetric super-JT description.

We now rescale the energies and the wavefunction,
\begin{equation}
  \mathcal{E}_{s} = \frac{q^{\frac{1}{4}}E_s}{\epsilon^2}, \quad \psi_{m,n} = \epsilon (-1)^{m+n} \Psi (l_L,l_R),
\end{equation}
and expand \eqref{eq:sch-overlap-recursion} in $\epsilon$.
After the leading terms cancel, we obtain
\begin{equation} 
  \begin{split}
      \mathcal{E}_{L} \Psi &= (-\partial_{l_L}^2+e^{-l_L}+\nu_{-}^2)\Psi , \\ 
      \mathcal{E}_R \Psi & = \left[-\partial_{l_R} (1-e^{-l_R})\partial_{l_R}
       + \Delta^2 \frac{e^{-l_R}}{1-e^{-l_R}}+\nu_+^2
       + e^{-l_R}\left(\mathcal{E}_L-\nu_-^2+\tfrac14\right)\right]\Psi .
  \end{split} \label{eq:Hsch-def-1}
\end{equation}
The first line defines $H_L^{\rm sch}$. Replacing $\mathcal E_L$ by
$H_L^{\rm sch}$ in the second gives $H_R^{\rm sch}$. We can check
the coefficient of $e^{-l_R}$ using the auxiliary supercharges in
\eqref{eq:qlr-anticommutator}. In the same limit their action on
a bosonic wavefunction gives the two-component operators
\begin{equation}
  \label{eq:sch-columns}
  \mathcal{D}_L=\binom{\partial_{l_L}+\nu_{-}}{e^{-l_L / 2}}, \quad \mathcal{D}_R=\binom{\sqrt{1-e^{-l_R}}\left(\partial_{l_R}-\nu_{+}\right)}{\Delta \sqrt{\frac{e^{-l_R}}{1-e^{-l_R}}}} .
\end{equation} 
Taking adjoints in the flat measure $\dd l_L\,\dd l_R$ and using
$\nu_+-\nu_+^2=\tfrac14-\nu_-^2$, we recover the decomposition
\eqref{eq:Htilde-def} in the continuum,
\begin{equation} 
  H_L^{\text {sch }}=\mathcal{D}_L^{\dagger} \mathcal{D}_L, \quad H_R^{\text {sch }}=\mathcal{D}_R^{\dagger} \mathcal{D}_R+e^{-l_R} \mathcal{D}_L^{\dagger} \mathcal{D}_L . \label{eq:Hsch-def-2}
\end{equation}

\subsection{The boundary particles and the physical Hilbert space}
\label{sec:jt-review}

There are two reductions in the boundary-particle construction of
$\mathcal N=2$ super-JT gravity~\cite{PeningtonWitten:2024superJT}.
The first gives a super-Schwarzian particle at each boundary. The
second identifies the common AdS$_2$ frame of the two particles and
the matter~\cite{LinMaldacenaZhao:2019}. It is this second reduction
that introduces the matter generators into the boundary Hamiltonians.
We review the derivation in some detail because matching these
Hamiltonians to their DSSYK counterparts requires us to fix the
normalization of the wormhole length and our conventions for the
boundary $R$-charges and the matter quantum numbers.

\subsubsection{A single super-Schwarzian particle}
Let $G=\su$. Its even generators are $\mathcal J_3$,
$\mathcal J_\pm=\mathcal J_1\pm\mathcal J_2$ and the $R$-symmetry
generator $\mathcal J$. Its odd generators are $\mathcal G_\pm$ and
their adjoints. For the right boundary we use the parametrization
\begin{equation}
 \begin{aligned}
 g={}&e^{i\tau\mathcal J_+}
 e^{\theta_+\mathcal G_++\bar\theta_+\mathcal G_+^\dagger}
 e^{i\rho\mathcal J_3}
 e^{\theta_-\mathcal G_-+\bar\theta_-\mathcal G_-^\dagger}
 e^{i\kappa\mathcal J_-}e^{ia\mathcal J}.
 \end{aligned}
 \label{eq:g-element}
\end{equation}
The right regular action is $[\mathcal R(h)\Psi](g)=\Psi(gh)$.
To impose the right boundary condition we gauge the subgroup $G_-$
generated by $\mathcal J_-,\mathcal G_-,\mathcal G_-^\dagger$.
With $p_v=-i\partial_v$ for a bosonic coordinate $v$, we have
\begin{equation}
 \mathcal R(\mathcal J_-)=p_\kappa,\qquad
 \mathcal R(\mathcal G_-)=e^{ia/2}
       \left(\partial_{\theta_-}+\tfrac12\bar\theta_-p_\kappa\right).
\end{equation}

The bosonic constraint fixes $p_\kappa=-1$. Setting both odd
generators to zero would contradict
$\{\mathcal G_-,\mathcal G_-^\dagger\}=\mathcal J_-$.
We therefore tensor the supergroup wavefunctions with a two-state
space $\mathcal H_\psi=\operatorname{span}\{|0\rangle,\psi^\dagger|0\rangle\}$,
where $\{\psi,\psi^\dagger\}=1$, $\psi|0\rangle=0$ and $\psi^2=0$.
The action of $\mathcal J_-,\mathcal G_-,\mathcal G_-^\dagger$ on
this factor is $1,\psi,\psi^\dagger$. On the graded tensor product
the diagonal generators obey
\begin{equation}
 \mathcal K(\mathcal G_-)=\mathcal R(\mathcal G_-)+\psi,\qquad
 \{\mathcal K(\mathcal G_-),\mathcal K(\mathcal G_-^\dagger)\}
       =p_\kappa+1=\mathcal K(\mathcal J_-).
 \label{eq:jt-K}
\end{equation}
Thus all three constraints can be imposed together. This is the
origin of the boundary fermion $\psi$.

We impose the constraints by taking coinvariants. For the general
construction, see Appendix~B of~\cite{Chandrasekaran:2022cip} and
Refs.~\cite{HeldMaxfield:2024dSJT,HeldMaxfield:2025Hilbert}.
Denote the space of test wavefunctions on $G$ with values in $\mathcal H_\psi$ by
$\mathcal H_{\rm kin}$. The right boundary state space is
\begin{equation}
 \scR=\mathcal H_{\rm kin}\big/
 \operatorname{span}\{\mpsi-\mathcal K(h)\mpsi:
         h\in G_-,\ \mpsi\in\mathcal H_{\rm kin}\}.
 \label{eq:jt-coinvariants}
\end{equation}
Group averaging defines the pairing on this quotient~\cite{MarolfMorrison:2008}.
To evaluate it one may use the distributional representative
\begin{equation}
 \mpsi\sim\delta(\kappa)\theta_-\bar\theta_-\,
      \mpsi_R(\tau,\rho,a,\theta_+,\bar\theta_+).
 \label{eq:psi-equivalence}
\end{equation}
The product $\theta_-\bar\theta_-$ is the Grassmann delta function.
The invariant Berezin measure in \eqref{eq:g-element} is the product
of the coordinate differentials. Integrating out the three gauge
directions leaves the pairing
\begin{equation}
 \langle[\mphi],[\mpsi]\rangle_R
 =\int\dd\tau\,\dd\theta_+\,\dd\bar\theta_+\,\dd\rho\,\dd a\,
       \mphi_R^\dagger\mpsi_R ,
\end{equation}
with the components in $\mathcal H_\psi$ contracted. This pairing on
$\scR$ is indefinite because two Grassmann integrations remain.

The left regular action commutes with $\mathcal K$ and descends to
$\scR$. We denote its generators by $J^R_3,J^R_\pm,J^R,G^R_\pm$
and $G^{R\dagger}_\pm$. At the left boundary the roles of $+$ and
$-$ are reversed. We gauge $G_+$ with a second complex fermion
$\psi'$ and set $\kappa'=\theta'_+=\bar\theta'_+=0$, leaving
$(\tau',\rho',a',\theta'_-,\bar\theta'_-)$ on $\scL$.
For either boundary $s=L,R$ the quadratic Casimir is the
super-Schwarzian Hamiltonian,
\begin{equation}
 \begin{aligned}
 \mathbf H_s
 &=(J^s)^2+(J_3^s)^2-\tfrac12\{J_+^s,J_-^s\}
 -\tfrac i2[G_+^s,G_-^{s\dagger}]+\tfrac i2[G_-^s,G_+^{s\dagger}]\\
 &=\{\mathbf Q_s,\mathbf Q_s^\dagger\}.
 \end{aligned}
 \label{eq:jt-casimir}
\end{equation}
In these representatives the worldline supercharges are
\begin{equation}
 \begin{aligned}
 \mathbf Q_R&=\psi(p_\rho-i p_a)
       -e^{(-\rho+ia)/2}\left(\partial_{\theta_+}
                                 +\tfrac12\bar\theta_+p_\tau\right),\\
 \mathbf Q_L&=\psi'(p_{\rho'}-i p_{a'})
       +e^{(-\rho'+ia')/2}\left(\partial_{\theta'_-}
                                 +\tfrac12\bar\theta'_-p_{\tau'}\right).
 \end{aligned}
 \label{eq:jt-worldline}
\end{equation}
Their adjoints replace each fermion by its adjoint, interchange
$\theta$ and $\bar\theta$ and reverse the explicit factors of $i$.
For instance, the anticommutator of the second term of $\mathbf Q_R$
with its adjoint gives $e^{-\rho}p_\tau$, by
$\{\partial_{\theta_+},\theta_+\}=1$ and its conjugate.

\subsubsection{Coupling the two boundaries to matter}
The matter Hilbert space $\mathcal H_m$ carries a representation of
$G$ with even generators $j^M_3,j^M_\pm,j^M$ and odd generators
$g^M_\pm,g^{M\dagger}_\pm$. In particular $j^M$ is the matter
$R$-charge, whereas $j$ labels the chord sector. A change of AdS$_2$
frame acts on all three systems. For example, the diagonal generator
of a translation is
$\mathcal D(\mathcal J_+)=J^L_++j^M_++J^R_+$.
For spacelike-separated particles we take coinvariants under this
common action,
\begin{equation}
 \mathcal H_{\rm JT}
 =\big(\scL\widehat\otimes\mathcal H_m\widehat\otimes\scR
                  \big)_{\mathcal D(G)} .
 \label{eq:HJT-def}
\end{equation}
The diagonal transformations set $\tau=\tau'=0$, $\rho'=\rho$,
$a'=-a$ and the four remaining Grassmann coordinates to zero.
We use the following representative~\cite{PeningtonWitten:2024superJT}
\begin{equation}
 \mpsi_{\rm JT}\sim
 \delta(\tau)\delta(\tau')\delta(\rho-\rho')\delta(a+a')
 \theta_+\bar\theta_+\theta'_-\bar\theta'_-\,
 \mpsi(\rho,a).
 \label{eq:psiJT-def}
\end{equation}
To see the geometric meaning of $\rho$, first set $\tau=\tau'=0$
but keep $\rho$ and $\rho'$ independent. The two boundary particles
then lie on the same spacelike geodesic at zero global time in
AdS$_2$. In embedding coordinates this geodesic is the hyperbola
$(X_{-1},X_1)=(\cosh x,\sinh x)$, with $\dd s^2=\dd x^2$ in AdS
units. The boost $e^{i\alpha\mathcal J_3}$ acts on this hyperbola
by $x\mapsto x+\alpha$, so its rapidity measures proper distance
along the geodesic. The right and left group
elements contain $e^{i\rho\mathcal J_3}$ and
$e^{-i\rho'\mathcal J_3}$, respectively. Starting from reference
cutoffs at $\pm x_c$, these factors place the endpoints at
$x_R=x_c+\rho$ and $x_L=-x_c-\rho'$. Subtracting the divergent
length $2x_c$ leaves $x_R-x_L-2x_c=\rho+\rho'$. A common boost
shifts both endpoints equally and preserves this sum. The gauge
choice $\rho'=\rho$ in \eqref{eq:psiJT-def} thus identifies
$2\rho$ with the renormalized wormhole length.

The other surviving coordinate is the relative $R$-symmetry angle
$a$. Its residual identification fixes the period $a_{\max}$ and
the angular boundary condition. Group averaging removes all the
Berezin integrals. The physical pairing is positive and takes the form
\begin{equation}
 \begin{aligned}
 \|\mpsi_{\rm JT}\|^2&=\int_{\mathbb R}\dd\rho
      \int_0^{a_{\max}}\dd a\,\|\mpsi(\rho,a)\|^2,\\
 \mathcal H_{\rm JT}&\simeq L^2(\mathbb R\times[0,a_{\max}],
             \dd\rho\,\dd a)\otimes\mathcal H_m
                   \otimes\mathcal H_\psi\otimes\mathcal H_{\psi'} .
 \end{aligned}
 \label{eq:jt-inner}
\end{equation}
The two fermions that implemented the individual boundary constraints
remain dynamical in the physical Hilbert space.

\subsection{The super-JT Hamiltonians in the Penington--Witten gauge}
\label{sec:pw-H}



We act with the supercharges \eqref{eq:jt-worldline} on
the representative \eqref{eq:psiJT-def}. Derivatives along the
gauge orbits act on the delta functions that impose the gauge choice.
In the quotient, a diagonal gauge transformation acts trivially.
Infinitesimally, this means that $\mathcal D(X)\mpsi_{\rm JT}\sim 0$
for every generator $X$.
We write $A\sim B$ when $A\mpsi_{\rm JT}$ and $B\mpsi_{\rm JT}$
represent the same state in the quotient. We use the bosonic
constraints $\mathcal D(\mathcal J_\pm)\sim 0$ to eliminate the
momenta conjugate to $\tau,\tau'$ and the fermionic constraints
$\mathcal D(\mathcal G_\pm)\sim 0$ to eliminate the Grassmann
derivatives. On the representative \eqref{eq:psiJT-def} we find~\cite{PeningtonWitten:2024superJT}
\begin{equation}
 \begin{aligned}
 p_\tau&\sim e^{-\rho}+j^M_+,&
 p_{\tau'}&\sim e^{-\rho}+j^M_-,\\
 \partial_{\theta_+}&\sim e^{(-\rho+ia)/2}\psi'+g^M_+,&
 \partial_{\theta'_-}&\sim e^{(-\rho-ia)/2}\psi+g^M_- .
 \end{aligned}
 \label{eq:jt-constraints}
\end{equation}
For the radial and angular momenta, we first identify the combinations
that differentiate the reduced wavefunction $\mpsi(\rho,a)$. We use
subscripts $R$ and $L$ for the unprimed and primed coordinates. Varying
$\rho$ along the gauge slice $\rho_R=\rho_L=\rho$ shifts both radial
coordinates equally, while varying $a$ along $a_R=-a_L=a$ shifts
the two angles oppositely. Hence $p_{\rho_R}+p_{\rho_L}=p_\rho$ and
$p_{a_R}-p_{a_L}=p_a$ on the representative. The constraints for
$\mathcal J_3$ and $\mathcal J$ fix their complementary combinations,
$p_{\rho_R}-p_{\rho_L}\sim j^M_3$ and $p_{a_R}+p_{a_L}\sim j^M$.
Solving for the individual boundary momenta yields
\begin{equation}
 \begin{aligned}
 p_{\rho_R}&\sim\tfrac12(p_\rho+j^M_3),&
 p_{\rho_L}&\sim\tfrac12(p_\rho-j^M_3),\\
 p_{a_R}&\sim\tfrac12(p_a+j^M),&
 p_{a_L}&\sim\tfrac12(-p_a+j^M).
 \end{aligned}
 \label{eq:jt-momenta}
\end{equation}

The Grassmann delta functions in \eqref{eq:psiJT-def} already contain
$\bar\theta_+$ and $\bar\theta'_-$. Multiplication by either variable
therefore annihilates the representative, so the terms containing $p_\tau$
and $p_{\tau'}$ drop out of \eqref{eq:jt-worldline}. The Grassmann
derivatives, however, act nontrivially. For example, the coefficient
of $\psi'$ in the constraint for $\partial_{\theta_+}$ combines with
the prefactor $-e^{(-\rho+ia)/2}$ in $\mathbf Q_R$ to give the
coupling $-e^{-\rho+ia}\psi'$ to the left boundary. Substituting
\eqref{eq:jt-constraints} and \eqref{eq:jt-momenta} yields the
physical supercharges acting on $\mpsi(\rho,a)$,
\begin{equation}
 \begin{aligned}
 Q_R^{\rm JT}
 &=\tfrac12\psi\big[p_\rho+j_3^M-i(p_a+j^M)\big]
       -e^{(-\rho+ia)/2}g_+^M-e^{-\rho+ia}\psi',\\
 Q_L^{\rm JT}
 &=\tfrac12\psi'\big[p_\rho-j_3^M+i(p_a-j^M)\big]
       +e^{(-\rho-ia)/2}g_-^M+e^{-\rho-ia}\psi .
 \end{aligned}
 \label{eq:jt-Q}
\end{equation}
The physical boundary $R$-charges $J_s^{\rm JT}$ generate
independent phase rotations of the two supercharges,
$[J_s^{\rm JT},Q_t^{\rm JT}]=\delta_{st}Q_t^{\rm JT}$.
Each charge is the sum of twice the angular momentum $p_{a_s}$
and the $R$-charge of the corresponding boundary fermion.
Using \eqref{eq:jt-momenta}, we obtain~\cite{PeningtonWitten:2024superJT}
\begin{equation}
 J_R^{\rm JT}=p_a+j^M+\tfrac12-\psi^\dagger\psi,\qquad
 J_L^{\rm JT}=-p_a+j^M+\tfrac12-\psi'^\dagger\psi'.
 \label{eq:jt-boundary-charges}
\end{equation}

We now take the anticommutators on the reduced space
\eqref{eq:jt-inner}. The squares of the last two terms give
$e^{-\rho}j^M_\pm+e^{-2\rho}$, since
$\{g_\pm^M,g_\pm^{M\dagger}\}=j_\pm^M$.
The mixed terms follow by commuting the momenta through the
exponentials and using
$[j^M_3,g^M_\pm]=\pm i g^M_\pm/2$ and
$[j^M,g^M_\pm]=g^M_\pm/2$. For example, with
$D=p_\rho+j_3^M-i(p_a+j^M)$ one has
$[D,e^{(-\rho-ia)/2}g_+^{M\dagger}]=2i e^{(-\rho-ia)/2}g_+^{M\dagger}$.
It follows that
\begin{align}
 H_R^{\rm JT}
 &=\tfrac14(p_\rho+j_3^M)^2+\tfrac14(p_a+j^M)^2
                +e^{-\rho}j_+^M+e^{-2\rho}\notag\\
 &\quad+\left[-i e^{-\rho-ia}\psi\psi'^\dagger
       -i e^{(-\rho-ia)/2}\psi g_+^{M\dagger}
       +\mathrm{h.c.}\right],\label{eq:JTR-def}\\
 H_L^{\rm JT}
 &=\tfrac14(p_\rho-j_3^M)^2+\tfrac14(p_a-j^M)^2
                +e^{-\rho}j_-^M+e^{-2\rho}\notag\\
 &\quad+\left[i e^{-\rho+ia}\psi'\psi^\dagger
       +i e^{(-\rho+ia)/2}\psi' g_-^{M\dagger}
       +\mathrm{h.c.}\right].
 \label{eq:JTL-def}
\end{align}

\subsubsection{The invariant scalar component}\label{sec:PW-scalar-sector}

To match the $\ket{S_{m,n}}$ subspace in the neutral one-particle sector, take a long matter multiplet whose superprimary has energy $\Delta>0$ and
charge $u_M=0$. In the
Penington--Witten (PW) realization~\cite[Eqs.~(4.108)--(4.112)]{PeningtonWitten:2024superJT},
the matter degrees of freedom are a coordinate $\sigma\in\mathbb R$
and two complex fermions $\chi_i$ with $n_i=\chi_i^\dagger\chi_i$,
$i=1,2$. Starting from the fermion vacuum $|0_F\rangle$, consider
\begin{equation}
 \mpsi_F=F(\rho,a,\sigma)|{\rm occ}\rangle,\qquad
 |{\rm occ}\rangle=\psi^\dagger\psi'^\dagger
                  \chi_1^\dagger\chi_2^\dagger|0_F\rangle .
 \label{eq:PW-occupied-states}
\end{equation}
The generators $g_\pm^{M\dagger}$ raise the matter fermion number.
Since all four modes are occupied, $g_\pm^{M\dagger}$, $\psi^\dagger$
and $\psi'^\dagger$ annihilate $\mpsi_F$. It follows that
$(Q_s^{\rm JT})^\dagger\mpsi_F=0$ and every fermion exchange term in
\eqref{eq:JTR-def} and \eqref{eq:JTL-def} vanishes. The bosonic matter
generators preserve this component and act on $F$ as
\begin{equation}
 j^M=-\tfrac12,\quad j_3^M=p_\sigma,\quad j_+^M=e^{-\sigma},\quad
 j_-^M=p_\sigma e^\sigma p_\sigma+
                \left(\Delta^2-\tfrac14\right)e^\sigma .
 \label{eq:sch-matter}
\end{equation}
The Casimir $\Delta^2-\tfrac14=b(b-1)$ corresponds to the
lowest weight $b=\Delta+\tfrac12$.

On the super-JT state $\mpsi_F$ in \eqref{eq:PW-occupied-states},
both boundary fermion modes are occupied and $j^M=-\tfrac12$.
The boundary charges \eqref{eq:jt-boundary-charges} therefore
reduce to $(J_R^{\rm JT},J_L^{\rm JT})=(p_a-1,-p_a-1)$.
Acting with $Q_L^{\rm JT}Q_R^{\rm JT}$ raises both charges by one.
Matching the charges of this descendant to those of the DSSYK
state $Q_LQ_R|\omega_{\Delta,j}\rangle$, with the boundary labels
exchanged as in \eqref{eq:sch-summary}, fixes the Fourier mode of
$F$ in the angle $a$,
\begin{equation}
 (J_R^{\rm JT},J_L^{\rm JT})_{\rm desc}=(j/2,-j/2),\qquad
 F=\frac{e^{ija/2}}{\sqrt{a_{\max}}}\,F_j(\rho,\sigma).
 \label{eq:jt-charge}
\end{equation}
At $p_a=j/2$ the two angular terms are
$\tfrac14(p_a\pm j^M)^2=\nu_\mp^2$. The restrictions of
$H_s^{\rm JT}$ to this sector act on $F_j$ as
\begin{equation}
 \begin{aligned}
 H_R^{\rm PW}
 &=\tfrac14(p_\rho+p_\sigma)^2+e^{-\rho-\sigma}+e^{-2\rho}+\nu_-^2,\\
 H_L^{\rm PW}
 &=\tfrac14(p_\rho-p_\sigma)^2+e^{-\rho}j_-^M+e^{-2\rho}+\nu_+^2 .
 \end{aligned}
 \label{eq:PWH-def}
\end{equation}

\subsection{Matching the Hamiltonians and the length}\label{sec:sch-match}

We now construct the unitary transformation $\mathcal U$ that
realizes \eqref{eq:sch-summary}. It maps the super-JT wavefunction
$F_j(\rho,\sigma)$ in \eqref{eq:jt-charge} to the Schwarzian
wavefunction $\Psi(l_L,l_R)$ of Section~\ref{sec:sch-limit}.

We can read off the two length variables by comparing the
Hamiltonians in \eqref{eq:PWH-def} and \eqref{eq:Hsch-def-1}.
Matching the potential in $H_R^{\rm PW}$ to that in $H_L^{\rm sch}$
fixes $e^{-l_L}=e^{-2\rho}(1+e^{\rho-\sigma})$. With this choice
of $l_L$, the coefficient of $-\partial_{l_L}^2$ in $H_L^{\rm PW}$
is $(1+e^{\rho-\sigma})^{-1}$. In $H_R^{\rm sch}$ the same
derivative comes from $e^{-l_R}H_L^{\rm sch}$, so its coefficient
fixes $l_R$. We thus obtain
\begin{equation}
 l_R=\log(1+e^{\rho-\sigma}),\qquad l_L=2\rho-l_R .
 \label{eq:sch-direct}
\end{equation}
This change of variables maps $\mathbb R^2$ bijectively onto
$\mathbb R\times\mathbb R_+$. Writing $f=1-e^{-l_R}$, we have
$\dd\rho\,\dd\sigma=(2f)^{-1}\dd l_L\,\dd l_R$. To preserve the
inner product we therefore multiply the transformed wavefunction
by the square root of the Jacobian,
\begin{equation}
 \displaystyle
 (\mathcal U F_j)(l_L,l_R)=\frac{1}{\sqrt{2f}}\,
 F_j\!\left(\frac{l_L+l_R}{2},
            \frac{l_L+l_R}{2}-\log(e^{l_R}-1)\right).
 \label{eq:sch-map}
\end{equation}

We first check the action of $\mathcal U$ on $H_R^{\rm PW}$.
A common translation of $\rho$ and $\sigma$ leaves $l_R$ unchanged,
so $\tfrac12(\partial_\rho+\partial_\sigma)$ acts as
$\partial_{l_L}$ and commutes with the Jacobian factor. It follows
that
\begin{equation}
 \mathcal U H_R^{\rm PW}\mathcal U^\dagger
 =-\partial_{l_L}^2+e^{-l_L}+\nu_-^2=H_L^{\rm sch}.
 \label{eq:sch-pwright}
\end{equation}
The same transformation must also map $H_L^{\rm PW}$ to
$H_R^{\rm sch}$. By the chain rule,
$\tfrac12(\partial_\rho-\partial_\sigma)
=e^{-l_R}\partial_{l_L}+f\partial_{l_R}$ and
$\partial_\sigma=f(\partial_{l_L}-\partial_{l_R})$.
Since $e^{\sigma-\rho}=e^{-l_R}/f$, the mixed derivatives from
the two kinetic terms cancel. Including the Jacobian factor in
\eqref{eq:sch-map} gives
\begin{equation}
 \mathcal U\left[\tfrac14(p_\rho-p_\sigma)^2
       +e^{-\rho}p_\sigma e^\sigma p_\sigma\right]\mathcal U^\dagger
 =-e^{-l_R}\partial_{l_L}^2-\sqrt f\,\partial_{l_R}^2\sqrt f .
 \label{eq:sch-kinetic}
\end{equation}
Combining the above with the
matter Casimir in \eqref{eq:sch-matter} and using
$e^{-2\rho}=e^{-l_R}e^{-l_L}$, we find
\begin{equation}
 \begin{aligned}
 \mathcal U H_L^{\rm PW}\mathcal U^\dagger
 &=-\partial_{l_R}(f\partial_{l_R})
   +\Delta^2\frac{e^{-l_R}}{f}+\nu_+^2
   +e^{-l_R}\left(H_L^{\rm sch}-\nu_-^2+\tfrac14\right)\\
 &=H_R^{\rm sch}.
 \end{aligned}
 \label{eq:sch-pwleft}
\end{equation}

Equations \eqref{eq:sch-pwright} and \eqref{eq:sch-pwleft}
establish \eqref{eq:sch-summary} for smooth wave packets supported
away from $l_R=0$. At this endpoint the two local solutions behave
as $l_R^{\pm\Delta}$. Starting at level $n=0$, the second recursion
in \eqref{eq:sch-overlap-recursion} gives
$\psi_{m,n}=(-1)^n\sqrt{(2\Delta+1)_n/n!}\,\psi_{m,0}$
to leading order in $\epsilon$ at fixed $n$. In the overlap region
$1\ll n\ll\epsilon^{-1}$, the amplitude grows as $n^{\Delta}$
after removing the alternating sign. Since $l_R=\epsilon n$, this
selects $\Psi(l_L,l_R)\propto l_R^{\Delta}$ near the endpoint.
Under $\mathcal U^{-1}$ this gives the super-JT
falloff $e^{-b\sigma}$ at fixed $\rho$, with $b=\Delta+\tfrac12$.

The same unitary identifies the wormhole length $2\rho$ with the
total renormalized chord length $l_L+l_R$ by \eqref{eq:sch-direct}.
At fixed auxiliary levels $m,n$, the DSSYK seed block carries
$2(m+n+1)$ open chords and the descendant block in
\eqref{eq:factorized-innerproduct} carries $2(m+n)$. Their
renormalized lengths therefore differ by $\epsilon=2\lambda$,
which vanishes in the Schwarzian limit. In both cases
\eqref{eq:sch-scaling} gives
\begin{equation}
 \epsilon^{-2}q^{\widehat N}
 \longrightarrow e^{-(l_L+l_R)}=e^{-2\rho} .
 \label{eq:sch-length}
\end{equation}
Raising both sides to the power given by the weight of the closed
chord identifies the length factor in the crossed four-point
functions of Section~\ref{sec:correlators}.

The matching established here is limited to the two boundary
Hamiltonians and the renormalized wormhole length in the invariant
scalar sector. We expect the Schwarzian limit of the DSSYK
correlators to agree with the corresponding disk correlators in
$\mathcal N=2$ super-JT gravity. To establish this correspondence,
we must identify which components of the matter supermultiplets
the DSSYK insertions represent and which supermultiplets propagate
between them. For example, the bilocal associated with a
superconformal descendant can contain fermionic terms in addition
to the length factor~\cite{Lin:2026constrained}. We leave the
precise dictionary for these correlators to future work.

\section{From BPS correlators to the Berry curvature}\label{sec:bps-berry}

We use the non-Abelian Berry curvature to quantify the adiabatic
transport of BPS black hole microstates under supersymmetry-preserving
deformations. In AdS/CFT, varying an exactly marginal coupling of
the boundary theory changes the boundary value of the dual bulk
scalar~\cite{Witten:1998qj}. Varying these couplings adiabatically
can rotate BPS microstates into one another without lifting their
degeneracy~\cite{deBoer:2008berry}.

This geometric response also offers a possible diagnostic of
chaos~\cite{Chen:2026berry}. Even when all BPS energies coincide,
the Berry curvature $F_{IJ}$ in two deformation directions $I,J$
can have distinct eigenvalues. The proposal is to look for the
level repulsion characteristic of random matrices in the spectrum
of the Hermitian matrix $iF_{IJ}$.

The super-JT calculation in~\cite{Chen:2026berry}
considers unitary conjugations of the Hamiltonian generated by
heavy operators. It leaves open the gravitational calculation
of the Berry curvature for marginal deformations of infrared
dimension one. Such deformations arise naturally for $1/16$-BPS
black holes in $\mathrm{AdS}_5\times S^5$. Varying the real and
imaginary parts of the complex coupling of $\mathcal N=4$ super
Yang--Mills theory (SYM) sources the axion and dilaton respectively.

We quantify the size of the adiabatic response through the second
moment of the curvature. It depends on how the two perturbations
couple BPS states to the near-BPS continuum.
In DSSYK our half-BPS four-point functions give precisely the
products of transition amplitudes that enter this moment.
We take their Schwarzian limit to predict the curvature moment
on the super-JT disk for two independently contracted neutral
matter operators. The axion and dilaton motivate the choice of
infrared weight one. We explain below what additional information
about the two operators is needed to infer the SYM response.
By comparing different $R$-charge sectors, we determine how the
scale of the adiabatic response depends on the energy gap to the
continuum. However, since we work at strictly infinite $N$ even
at finite $q$, we cannot resolve level repulsion in the spectrum
of $iF_{IJ}$.

\subsection{Marginal deformations and Berry curvature in $\mathcal N=4$ SYM}
\label{sec:berry-black-holes}

Consider four-dimensional $\mathcal N=4$ SYM with gauge group
$SU(N_c)$ on $\mathbb R\times S^3$, with the sphere of unit radius.
At large $N_c$ and strong 't Hooft coupling, the bulk description is
type IIB supergravity on asymptotically $\mathrm{AdS}_5\times S^5$
spacetimes \cite{Maldacena:1997re,Witten:1998qj}. The states of
interest carry two angular momenta on $S^3$ and three $R$-charges
associated with rotations of $S^5$. For suitable charges of order
$N_c^2$, the bulk admits rotating supersymmetric black holes with a
macroscopic horizon. We focus on the family with three equal
$R$-charges studied in \cite{Boruch:2022ads5}.

At fixed charges, varying the SYM coupling leaves the BPS energy
$E_{\rm BPS}$ unchanged. The BPS wavefunctions can nevertheless
acquire components along excited states of the original Hamiltonian.
To understand this response, we first review how the low-energy
spectrum of the black hole emerges from quantum fluctuations of
its $\mathrm{AdS}_2$ throat.

The near-horizon symmetry group contains $SU(1,1|1)$, the
superconformal group of quantum mechanics with two real
supercharges ($\mathcal N=2$) \cite{Boruch:2022ads5}. The
low-energy modes of super-JT gravity discussed in
Section~\ref{sec:jt-review} depend only on the boundary time $u$.
They consist of a reparametrization of time, a compact $U(1)_R$
phase $\alpha(u)$ and their fermionic partners. The $\mathcal N=2$
super-Schwarzian governs their dynamics
\cite{Fu:2016syk,Stanford:2017localization,Boruch:2022ads5}.

The super-Schwarzian describes fluctuations about a black hole
that already carries a macroscopic $R$-charge. Let $R_{\rm UV}$
denote the common value of the three Cartan charges of $SO(6)_R$
in SYM, $R_1=R_2=R_3=R_{\rm UV}$. The supersymmetry algebra fixes
the BPS energy in terms of these charges and the angular momenta
$J_1,J_2$. Requiring a regular extremal black hole imposes a
further constraint. For this family, specifying $J_1,J_2$ fixes
the common charge of the BPS solution, which we denote by
$R_\star$~\cite{Boruch:2022ads5}.

To see which charge the fluctuations carry, consider the mixed
ensemble in which we hold $J_i+R_{\rm UV}/2$ fixed for $i=1,2$
and sum over $R_{\rm UV}$ with fugacity $y$. In the near-BPS
limit, up to a $y$-independent vacuum energy factor, the partition
function takes the form~\cite{Boruch:2022ads5}
\[
 Z_{\rm SYM}(\beta,y)
 \simeq y^{R_\star} Z_{\rm Sch}(\beta,y)
 =\sum_{r\in\mathbb Z} y^{R_\star+r} Z_{{\rm Sch},r}(\beta) .
\]
The factor $y^{R_\star}$ accounts for the charge of the BPS
background. In $Z_{{\rm Sch},r}$ we fix the charge $r$ conjugate
to the compact phase $\alpha(u)$, in units where the supercharges
have charge $\pm1$. Comparing the power $y^{R_\star+r}$ with the
weight $y^{R_{\rm UV}}$ in the SYM trace gives
\[
 R_{\rm IR}\equiv r=R_{\rm UV}-R_\star .
\]
The BPS microstates thus have $R_{\rm UV}=R_\star\sim N_c^2$
and $R_{\rm IR}=0$, corresponding to $j=0$ in our conventions.
Since varying the SYM coupling preserves all these charges, the
excited states that enter the Berry curvature lie in the same
sector. The super-Schwarzian predicts a discrete BPS
contribution and a gapped continuum~\cite{Boruch:2022ads5},
\begin{equation}\label{eq:berry-bh-spectrum}
 \rho_{\rm BH}(E)=D_{\rm BPS}\,\delta(E)
   +\Theta(E-E_{\rm gap})\,\rho_{\rm cont}(E),\qquad
 E_{\rm gap}=\frac{1}{32C_{\rm Sch}}\sim N_c^{-2} .
\end{equation}
Here $E=E_{\rm cyl}-E_{\rm BPS}$. Matching to the low-temperature
thermodynamics of the black hole fixes the super-Schwarzian
coupling $C_{\rm Sch}$, which scales as $N_c^2$ at fixed charge
ratios. The coefficient $D_{\rm BPS}$ counts the BPS microstates.
The spectrum alone does not tell us how strongly a deformation
couples these microstates to the continuum.

To identify the operators that govern this response, recall that
the complex gauge coupling
$\tau_{\rm YM}=\theta_{\rm YM}/(2\pi)+4\pi i/g_{\rm YM}^2$
is a local coordinate on the conformal manifold of $\mathcal N=4$
SYM. Write $\tau_{\rm YM}=\tau_{\rm YM}^{(0)}+x^V+i x^W$ near a
reference point. The two real moduli $x^V,x^W$ parametrize a
family of Hamiltonians on the cylinder. Working in a common
Hilbert space at fixed charges and measuring energies relative to
the BPS bound, we have
\begin{equation}\label{eq:berry-family}
 H(x)=H+x^V V+x^W W+O(|x|^2),\qquad
 V,W=\left.\frac{\partial H}{\partial x^{V,W}}\right|_{x=0}.
\end{equation}
In conformal perturbation theory on the cylinder, we represent
these variations by the spatial zero modes of the corresponding
exactly marginal operators~\cite{Chen:2026berry},
\begin{equation}\label{eq:berry-marginal}
 \left.\partial_I H\right|_0=\int_{S^3}\dd^3y\,\sqrt{g_{S^3}}\,
 \mathcal O_I^{\rm marg}(0,y),\qquad I=V,W ,
\end{equation}
up to a shift of the energy origin. In the bulk, varying
$\tau_{\rm YM}$ changes the boundary value of the type IIB
axion--dilaton~\cite{DHoker:1999axion}. The spatial integral in
\eqref{eq:berry-marginal} selects the mode that is constant on
$S^3$ but can still vary in time.

To see how this deformation reaches the throat, we specialize to
black holes with equal angular momenta and use the linearized
scalar equations derived in~\cite{Ezroura:2024spectrum}.
Upon reduction on $S^5$, the two real components of the
axion--dilaton fluctuation $\delta\tau$ are neutral, minimally
coupled massless scalars in five dimensions. At zero frequency
the spatially homogeneous mode obeys
\[
 \partial_r\!\left(\sqrt{-g_5}\,g_5^{rr}\partial_r\delta\tau\right)=0 .
\]
Since $\sqrt{-g_5}\,g_5^{rr}$ vanishes quadratically at the
extremal horizon $r=r_+$, a nonzero integration constant would
make $\delta\tau$ singular there. The regular solution is therefore
constant from the asymptotic boundary to the horizon,
$\delta\tau(r_+)=\delta\tau_\infty$.

At small but nonzero frequency, the gravitational redshift becomes
essential. In corotating coordinates we take the near-horizon
limit~\cite{Boruch:2022ads5} keeping $\hat r$, $\hat t$ and
$\hat\omega$ fixed as $\varepsilon\to0$,
\[
 r-r_+=\varepsilon\hat r,\qquad t=\hat t/\varepsilon,\qquad
 \omega=\varepsilon\hat\omega,\qquad
 e^{-i\omega t}=e^{-i\hat\omega\hat t}.
\]
Thus a source that varies arbitrarily slowly in boundary time $t$
can drive a mode of finite frequency in the throat. At fixed
$\hat r$, the redshift factor $|g_5^{tt}|$ grows as
$\varepsilon^{-2}$, compensating for the small factor $\omega^2$
in the wave equation. The time and radial derivatives therefore
both contribute at leading order.

Upon reduction on the squashed $S^3$, the constant harmonic has
zero Laplacian eigenvalue and carries no angular momentum. It
therefore acquires neither a Kaluza--Klein mass nor a charge
under the gauge field associated with rotation. For this mode the
near-horizon wave equation reduces to
$\Box_{\mathrm{AdS}_2}\delta\tau=0$~\cite{Ezroura:2024spectrum}.
With standard boundary
conditions the dual operator has infrared weight $h$ given by
\begin{equation}\label{eq:berry-throat-weight}
 h(h-1)=m_{\rm eff}^2 L_2^2=0,\qquad h=1 ,
\end{equation}
where $L_2$ is the $\mathrm{AdS}_2$ radius.

We use this reduction only to motivate the choice
$\Delta_V=\Delta_W=1$ for the two independent neutral matter
insertions in DSSYK. We do not assume that these insertions
represent the two exactly marginal deformations of $\mathcal N=4$
SYM. Such an identification would require matching the transition
amplitudes between BPS states and the continuum. Their normalization
and the relations among them imposed by supersymmetry cannot be
inferred from the infrared weights alone.

The near-horizon limit above keeps the frequency in the throat
finite. To study Berry transport we take a separate adiabatic
limit, sending the driving frequency to zero at fixed gap.
Let $P(x)$ project onto $\mathcal H_{\rm BPS}(x)=\ker H(x)$ for
the family \eqref{eq:berry-family}. Adiabatic transport requires
that this subspace remain isolated and of constant dimension as
we vary $\tau_{\rm YM}$.
The marginal deformations of SYM preserve supersymmetry and
$R$-symmetry. In the near-horizon theory, positive-energy states
come in supersymmetric pairs whose infrared $R$-charges differ by
one. A BPS state of charge zero could therefore move above the
bound only by pairing with a state of charge $+1$ or $-1$.
In the super-Schwarzian spectrum of these black holes, the BPS
states all have zero infrared $R$-charge~\cite[Eq.~(3.81)]{Boruch:2022ads5},
so no such partner is available at zero energy.
As long as the gap remains open, the BPS degeneracy $D_{\rm BPS}$
in the sector of zero infrared $R$-charge is therefore invariant
under continuous deformations of the Hamiltonian that preserve
supersymmetry and $U(1)_R$.

The size of the gap can nevertheless change. For a pair of
mean charge $\bar R$, the super-Schwarzian continuum starts at
$\bar R^2/(8C_{\rm Sch})$ \cite{Lin:2022zxd}. A neutral excitation
belongs to a pair with charges $(-1,0)$ or $(0,1)$, so both
branches have the threshold $1/(32C_{\rm Sch})$ in
\eqref{eq:berry-bh-spectrum}. Varying $\tau_{\rm YM}$ can shift
$C_{\rm Sch}$. For black holes with equal angular momenta,
the leading string correction lowers the gap by a relative amount
of order $(g_{\rm YM}^2N_c)^{-3/2}$ \cite{Boruch:2022ads5}.
Thus at fixed large $N_c$ and strong coupling, sufficiently small
variations of $\tau_{\rm YM}$ leave a positive gap of order
$N_c^{-2}$ in the near-horizon spectrum. Even though its dimension
is fixed, the BPS subspace can rotate within the full Hilbert space.%
\footnote{If $H(x)=\widehat H/[2C_{\rm Sch}(x)]$ with $\widehat H$
independent of the couplings, varying $C_{\rm Sch}$ would rescale
the gap while leaving the BPS projector $P$ unchanged. In this case
$(1-P)(\partial_I H)P=0$ for $I=V,W$, so \eqref{eq:berry-resolvent}
gives $F_{VW}=0$.}

To detect mixing among the BPS states, we vary $\tau_{\rm YM}$
adiabatically around a closed loop. In a smooth orthonormal basis
$|a(x)\rangle$ of BPS states, the coefficients of a transported
state $\sum_a c_a(x)|a(x)\rangle$ obey $\dd c=-A_I c\,\dd x^I$.
We use the anti-Hermitian convention for the Berry connection and
its curvature \cite{Wilczek:1984zee},
\begin{equation}\label{eq:berry-connection}
 (A_I)_{ab}=\langle a(x)|\partial_I b(x)\rangle,\qquad
 F_{IJ}=\partial_I A_J-\partial_J A_I+[A_I,A_J] .
\end{equation}
For a small rectangular loop of oriented area $\delta S$ in the
$\tau_{\rm YM}$ plane, the holonomy $U_\square=1-F_{VW}\delta S+o(\delta S)$
measures the difference between varying $x^V$ first and varying
$x^W$ first. In the bulk, the axion and dilaton return to their
original boundary values, yet the black hole can end up in a
different superposition of BPS microstates.

To derive a spectral representation of the Berry curvature
$F_{VW}$, we first express it in terms of the BPS projector. At $x=0$,
write $P=P(0)$ and introduce the reduced inverse $R$ of $H$. Then
\begin{equation}\label{eq:berry-projector}
 F_{VW}=P[\partial_V P,\partial_W P]P,\qquad
 RP=PR=0,\qquad HR=RH=1-P .
\end{equation}
Differentiating $H(x)P(x)=0$ gives
\begin{equation}
  P V P =0, \quad (1-P)\partial_V (P) = - R V P,
\end{equation}
and similarly for $W$. The second identity fixes the first-order
admixture of excited states. Using $P(\partial_I P)P=0$, which
follows from $P^2=P$, we obtain
\begin{equation}\label{eq:berry-resolvent}
 F_{VW}=PVR^2WP-PWR^2VP .
\end{equation}
Resolving $R$ in energy eigenstates gives
\begin{equation}\label{eq:berry-spectral}
\displaystyle
 (F_{VW})_{ab}=\sum_{n:\,E_n>0}
 \frac{\langle a|V|n\rangle\langle n|W|b\rangle
      -\langle a|W|n\rangle\langle n|V|b\rangle}{E_n^2} .
\end{equation}
This expression makes the role of the near-BPS spectrum in
\eqref{eq:berry-bh-spectrum} explicit. The states $|a\rangle$ and
$|b\rangle$ belong to the discrete BPS sector. Each derivative of
the projector supplies one inverse power of the excitation energy
of the intermediate state $|n\rangle$. The resulting
weight $E_n^{-2}$ enhances the contribution of the low-energy
continuum in the throat.

Individual matrix elements in \eqref{eq:berry-spectral} depend on
the choice of BPS basis. Under a smooth unitary change of basis
$|a'(x)\rangle=\sum_b |b(x)\rangle\,\mathcal R_{ba}(x)$, the
curvature matrix transforms as
\[
 F'_{VW}(x)=\mathcal R(x)^\dagger F_{VW}(x)\mathcal R(x).
\]
By cyclicity of the trace, the second moment therefore gives
a basis-independent measure of the response to the loop,
\begin{equation}\label{eq:berry-holonomy}
 \mathcal M(V,W)
 \equiv \frac{1}{D_{\rm BPS}}\operatorname{Tr}_{\rm BPS}
 (F_{VW}F_{VW}^\dagger)
 =\frac{1}{D_{\rm BPS}}\sum_{a,b\in{\rm BPS}} |(F_{VW})_{ab}|^2 .
\end{equation}
To interpret \eqref{eq:berry-holonomy}, we parallel transport
each basis state around the same infinitesimal loop. Expanding
the holonomy gives
\[
 \frac{1}{D_{\rm BPS}}\sum_{a\in{\rm BPS}}
 \big\|(U_\square-\mathbf 1)|a\rangle\big\|^2
 =(\delta S)^2\,\mathcal M(V,W)+o\big((\delta S)^2\big).
\]
Thus $\sqrt{\mathcal M(V,W)}$ is the root-mean-square change in
a BPS state vector per unit area in the $(x^V,x^W)$ plane.
This measure includes both geometric phases and mixing among
distinct BPS states.

The antisymmetrization in \eqref{eq:berry-spectral} makes the
relative phases of the two transition amplitudes important.
In four-dimensional SYM the holomorphic marginal operator is a
superconformal descendant. In the conventions of~\cite{Chen:2026berry},
it can be written as $\mathcal O_\tau=\{\mathcal Q,\Lambda_{\rm loc}\}$,
where $\Lambda_{\rm loc}$ is fermionic and $\mathcal Q=Q_{1,1}$ is
the Poincar\'e supercharge preserved by the $1/16$-BPS states
under consideration. Suppose this relation holds for the spatial
integral in \eqref{eq:berry-marginal}, so that
$V_\tau\equiv(V-iW)/2=\{\mathcal Q,\Lambda\}$ on the cylinder,
with $V_{\bar\tau}=V_\tau^\dagger=(V+iW)/2$.
Since $\mathcal Q P=\mathcal Q^\dagger P=0$, we would then have
\[
 V_\tau P=\mathcal Q\Lambda P,\qquad
 V_{\bar\tau}P=\mathcal Q^\dagger\Lambda^\dagger P .
\]
Here $\mathcal Q^\dagger$ is the adjoint on the cylinder.
Since $\mathcal Q^2=0$, the images of $\mathcal Q$ and
$\mathcal Q^\dagger$ are orthogonal. For a BPS state $|a\rangle$,
the real deformations would therefore obey
\[
 \langle n|W|a\rangle =
 \begin{cases}
  \phantom{-}i\langle n|V|a\rangle,
       & |n\rangle\in\operatorname{Im}\mathcal Q,\\
  -i\langle n|V|a\rangle,
       & |n\rangle\in\operatorname{Im}\mathcal Q^\dagger .
 \end{cases}
\]
The relative phases $\pm i$ would give the two sectors opposite
signs in the spectral sum \eqref{eq:berry-spectral}. To determine
whether this constraint survives in the throat, one must follow
the superconformal descendant relation through the dimensional
reduction and account for possible contact terms between the
integrated insertions.

The problem of computing the Berry curvature for marginal
deformations of infrared weight one~\cite{Chen:2026berry}
motivates our calculation of $\mathcal M(V,W)$ in DSSYK.
We study two independent neutral matter insertions and leave
the precise identification of the SYM marginal operators in
the $\mathcal N=2$ super-Schwarzian theory to future work.

\subsection{From the Berry curvature to two BPS four-point functions}

To compute the curvature in DSSYK, we distinguish the matter
insertions from the variations of the Hamiltonian. We denote the
matter operators of Section~\ref{sec:correlators} by $O_V,O_W$
and reserve $V,W$ for the corresponding Hamiltonian variations.
We take $O_V,O_W$ to be independent neutral Hermitian operators
with unit bare two-point functions. We vary the couplings
infinitesimally while keeping the weights $\Delta_V,\Delta_W$
fixed at arbitrary positive values.
Neutrality alone does not ensure that adding either operator to
$H$ preserves supersymmetry. In fact, the fully BPS two-point
function \eqref{eq:bps-2pt-final} shows that $P O_I P$ is
generically nonzero. Unless this projection is proportional to
$P$, adding $O_I$ directly to $H$ splits the BPS degeneracy
at first order.

The crucial observation is that \eqref{eq:berry-spectral} only
involves transitions between BPS and excited states. We can
reproduce these matrix elements of $O_V,O_W$ while preserving
supersymmetry. Let $P$ and $R$ denote the BPS projector and
reduced inverse of the DSSYK Hamiltonian, and define
\begin{equation}\label{eq:berry-probe-generators}
 K_I=P O_I R-R O_I P,\qquad I=V,W,\qquad
 U(t)=\exp(t^V K_V+t^W K_W).
\end{equation}
The generators are anti-Hermitian and neutral. We use the same
unitary transformation for the Hamiltonian and the supercharge,
\begin{equation}\label{eq:berry-probe-family}
 H(t)=U(t)H U(t)^\dagger,\qquad Q(t)=U(t)Q U(t)^\dagger .
\end{equation}
This preserves $H(t)=\{Q(t),Q(t)^\dagger\}$ and the entire spectrum
while rotating the BPS subspace. Denote the two derivatives of
$H(t)$ at the origin by $V$ and $W$. Using $HR=RH=1-P$, we find
\begin{equation}\label{eq:berry-probe-variation}
 \left.\frac{\partial H(t)}{\partial t^I}\right|_{t=0}
 =[K_I,H]=P O_I(1-P)+(1-P)O_I P .
\end{equation}
Thus $PVP=PWP=0$, while the transition amplitudes from BPS
states to the continuum agree exactly with those of $O_V,O_W$.
At finite $q$, supersymmetry of the family \eqref{eq:berry-probe-family}
is thus compatible with two independent choices of transition amplitudes.

The half-BPS states allow us to test the additional constraint
suggested by the SYM descendant relation. With the left boundary
BPS, \eqref{eq:half-BPS-states} gives
$Q_R|\Phi_-^{(L)}\rangle=\bar Q_R|\Phi_+^{(L)}\rangle=0$.
Since $H_R=\{Q_R,\bar Q_R\}$ is positive on these branches, they
lie in the images of $Q_R$ and $\bar Q_R$, respectively.
If the SYM descendant relation survives the reduction and
$\mathcal Q$ is identified with $Q_R$, the holomorphic deformation
would excite only the $s=-$ branch and its conjugate only the
$s=+$ branch.

For the independent DSSYK insertions, the mixed two-point
function of $O_V$ and $O_W$ vanishes on each branch after
disorder averaging. By \eqref{eq:half-bps-2pt-weight}, the
transition weight of $\alpha O_V+\beta O_W$ paired with its adjoint
is therefore
\[
 |\alpha|^2\,\mathcal W_{\Delta_V,j}^{(s)}(\theta)
 +|\beta|^2\,\mathcal W_{\Delta_W,j}^{(s)}(\theta) .
\]
For any nonzero pair of complex coefficients this weight is positive
in the interior of both bands. Thus no fixed linear combination of
our independent insertions can cancel the transitions to one branch.

We now compute the second moment for the DSSYK family
\eqref{eq:berry-probe-family}. It reduces to a difference of two
BPS four-point functions~\cite{Lin:2026constrained}. At fixed
charge $|j|<1$, substituting
\eqref{eq:berry-resolvent} into \eqref{eq:berry-holonomy} gives
\begin{equation}\label{eq:berry-moment}
 \mathcal M_{q,j}=\langle F_{VW}F_{VW}^\dagger\rangle_{P,j}
 =2\big(\mathcal T_{q,j}-\operatorname{Re}\mathcal X_{q,j}\big),
\end{equation}
where the time-ordered and out-of-time-ordered correlators are
\begin{equation}\label{eq:berry-orderings}
 \mathcal T_{q,j}=\langle V R^2 W P W R^2 V\rangle_{P,j},\qquad
 \mathcal X_{q,j}=\langle V R^2 W P V R^2 W\rangle_{P,j}.
\end{equation}
Here a bar denotes the disorder average and
$D_{\rm BPS}=\operatorname{Tr}_j P$. To give each BPS state equal
weight, we normalize both traces by the mean BPS degeneracy,
\begin{equation}\label{eq:berry-average}
 \mathcal M_{q,j}
 =\frac{\overline{D_{\rm BPS}\,\mathcal M(V,W)}}{\overline{D_{\rm BPS}}},
 \qquad
 \langle A\rangle_{P,j}
 =\frac{\overline{\operatorname{Tr}_j(PA)}}{\overline{D_{\rm BPS}}} .
\end{equation}

The two amplitudes $PVR^2WP$ and $PWR^2VP$ are Hermitian conjugates.
By cyclicity of the trace their squared norms contribute equally,
giving $2\mathcal T_{q,j}$. Pairing each ordering with the conjugate
of the other gives $-2\operatorname{Re}\mathcal X_{q,j}$, since the
two orderings enter the curvature with opposite signs.

Since $P$ and $R^2$ alternate in both traces,
\eqref{eq:berry-probe-variation} allows us to replace $V,W$
by $O_V,O_W$ in \eqref{eq:berry-orderings}. The disorder average
contracts the two $O_V$ insertions with each other and likewise
the two $O_W$ insertions. The ordering $VWWV$ gives the uncrossed
configuration for $\mathcal T_{q,j}$, while $VWVW$ gives the
crossed configuration for $\mathcal X_{q,j}$.
Clockwise from the upper left, the four boundary segments carry
the states $a,n,b,m$, with $a,b$ BPS and $n,m$ excited. We suppress
the state sums and their common weight $1/(E_n^2 E_m^2)$.
\begin{equation}\label{eq:berry-disks}
 \begin{aligned}
 \overline{\langle a|V|n\rangle\langle n|W|b\rangle
           \langle b|W|m\rangle\langle m|V|a\rangle}
 &\quad\longleftrightarrow\quad
 \begin{tikzpicture}[baseline=-0.55ex,scale=1.12]
  \draw (0,0) circle (1);
  \draw[red,thick] (-1,0) arc (-90:0:1);
  \draw[blue,thick] (1,0) arc (90:180:1);
  \node[red] at (-.51,.52) {\footnotesize $\Delta_V$};
  \node[blue] at (.51,-.52) {\footnotesize $\Delta_W$};
  \node at (0,1.24) {$V$};
  \node at (1.26,0) {$W$};
  \node at (0,-1.24) {$W$};
  \node at (-1.26,0) {$V$};
  \node at (135:1.40) {\small $\chi_{s_1}$};
  \node at (45:1.40) {\small $\theta$};
  \node at (315:1.40) {\small $\chi_{s_2}$};
  \node at (225:1.40) {\small $\varphi$};
 \end{tikzpicture}
 \\[8pt]
 \overline{\langle a|V|n\rangle\langle n|W|b\rangle
           \langle b|V|m\rangle\langle m|W|a\rangle}
 &\quad\longleftrightarrow\quad
 \begin{tikzpicture}[baseline=-0.55ex,scale=1.12]
  \draw (0,0) circle (1);
  \draw[blue,thick] (-1,0) -- (1,0);
  \draw[red,thick] (0,1) -- (0,-1);
  \node[red] at (-.37,.40) {\small $\Delta_V$};
  \node[blue] at (.42,-.30) {\small $\Delta_W$};
  \node at (0,1.24) {$V$};
  \node at (1.26,0) {$W$};
  \node at (0,-1.24) {$V$};
  \node at (-1.26,0) {$W$};
  \node at (135:1.40) {\small $\chi_{s_1}$};
  \node at (45:1.40) {\small $\theta$};
  \node at (315:1.40) {\small $\chi_{s_2}$};
  \node at (225:1.40) {\small $\varphi$};
 \end{tikzpicture}
 \end{aligned}
\end{equation}
In the uncrossed disk the two finite-energy segments border the
same region and carry a single energy. In the crossed disk their
energies are independent. The alternating boundary labels
$(\chi_{s_1},\theta,\chi_{s_2},\varphi)$ select precisely the
left--right half-BPS correlator $\mathcal F^{(LR)}_{j,s_1s_2}$
of \eqref{eq:cr4pt-lr-def}.

\subsection{Exact second moment in $\mathcal N=2$ double-scaled SYK}

Both contributions to the second moment \eqref{eq:berry-moment}
follow directly from the correlators in Section~\ref{sec:correlators}.
Cutting the uncrossed disk in \eqref{eq:berry-disks} between the
two matter chords leaves a zero-particle state. Since $H_L=H_R$
in this sector, the two factors of $R^2$ act on the same state,
\begin{equation}
 \mathcal T_{q,j}
 =\frac{1}{Z_j}\langle\Psi_j|q^{\Delta_V\hat{N}}\,R^4\,
 q^{\Delta_W\hat{N}}|\Psi_j\rangle .
 \label{eq:berry-vacuum-cut}
\end{equation}
Since $R|\Psi_j\rangle=0$, only the continuum contributes.
With the normalization \eqref{eq:continuum-zero-norm}, the
spectral decomposition of $R^4$ in the zero-particle sector is
\[
 R^4=\sum_{s=\pm1}\int_0^\pi
 \frac{\mu_0(\theta)\,\dd\theta}{q^{1/4-sj/2}E_s(\theta)}
 \,\frac{|T_s(\theta)\rangle\langle T_s(\theta)|}{E_s(\theta)^4}.
\]
The continuum measure supplies one inverse power of $E_s$ in
addition to the four from $R^4$. This extra factor enters the
transition weight near the gap in the Schwarzian limit.
Using \eqref{eq:half-bps-2pt-weight} and
\eqref{eq:half-bps-2pt-vertex} for the matrix elements on the
two sides of the cut, we obtain
\begin{equation}\label{eq:berry-toc}
 \mathcal T_{q,j}
 =\frac{(1-q^{2\Delta_V})(1-q^{2\Delta_W})}{Z_j}
 \sum_{s=\pm1}q^{1/4-sj/2}\int_0^\pi
 \frac{\mu_{\Delta_V}^{(s)}(\theta)\mu_{\Delta_W}^{(s)}(\theta)}
 {\mu_0(\theta)E_s(\theta)^5}\,\dd\theta .
\end{equation}

Cutting the crossed disk along $W$ leaves one open $V$ chord.
As in Section~\ref{ssec:two-point-bps}, $|V\rangle$ denotes the
bare chord state created by inserting $O_V$.
The upper half has a BPS left boundary and the lower half a BPS
right boundary. With $P_A$ and $R_A$ the BPS projector and
reduced inverse of $H_A$ for $A=L,R$, we find
\begin{equation}\label{eq:berry-crossed-cut}
 \mathcal X_{q,j}=Z_j q^{2\Delta_V\Delta_W}
 \langle V|P_L R_R^2\,q^{\Delta_W\hat{N}}\,
 R_L^2 P_R|V\rangle .
\end{equation}
Here we restore the mutual crossing weight $q^{2\Delta_V\Delta_W}$
factored out in Section~\ref{sec:correlators}. The two halves
now carry independent energies.
The left and right half-BPS overlaps $sC_{\Delta_V}$ and $-tC_{\Delta_V}$
from Section~\ref{ssec:two-point-bps} give the relative sign $-st$
after the factors of $C_{\Delta_V}$ cancel against the norms
\eqref{eq:overlap-half-bps}. Only the continuum in
\eqref{eq:one-bps-resolution} contributes on each half, since
the reduced inverses annihilate the fully BPS state. Inserting the alternating four-point
function \eqref{eq:cr4pt-lr-result} gives
\begin{equation}\label{eq:berry-otoc}
 \begin{aligned}
 \mathcal X_{q,j}
 &=-Z_j q^{2\Delta_V\Delta_W}
 \sum_{s,t=\pm1}st\int_0^\pi\!\dd\theta\int_0^\pi\!\dd\varphi\,
 \frac{\mu_{\Delta_V}^{(s)}(\theta)\mu_{\Delta_V}^{(t)}(\varphi)}
 {B_{-sj}B_{-tj}E_s(\theta)^3 E_t(\varphi)^3}\\
 &\hspace{38mm}\times
 \mathcal F^{(LR)}_{j,st}(\Delta_V,\Delta_W|\theta,\varphi).
 \end{aligned}
\end{equation}

Equations \eqref{eq:berry-toc} and \eqref{eq:berry-otoc} determine
the exact second moment $\mathcal M_{q,j}=2(\mathcal T_{q,j}
-\operatorname{Re}\mathcal X_{q,j})$ at finite $q$. We take
the Schwarzian limit to determine how $\mathcal M^{\rm JT}_j$
depends on the gap to the continuum in each $R$-charge sector $j$ in the following section.

\subsection{Gap dependence of the Berry curvature in super-JT gravity}

Near the edge of the BPS window, we predict that the second
moment $\mathcal M(V,W)$ grows as the inverse cube of the gap
to the continuum. Following~\cite{Lin:2022zxd}, we use Schwarzian
units in which $2C_{\rm Sch}=1$. In our charge convention
$j_R=-j/2$, the lower of the two continuum thresholds is
$\mathcal E_{\rm gap}=2C_{\rm Sch}E_{\rm gap}=(1-|j|)^2/16$.
For the deformations $V,W$ in
\eqref{eq:berry-probe-variation} generated by independent neutral
matter operators of arbitrary fixed weights $\Delta_V,\Delta_W>0$, the normalized
contribution on the $\mathcal N=2$ super-JT disk is
\begin{equation}\label{eq:berry-edge}
 \mathcal M^{\rm JT}_j(\Delta_V,\Delta_W)
 \sim \frac{5\,\mathcal V(\Delta_V)\mathcal V(\Delta_W)}
 {128\,\mathcal E_{\rm gap}^{\,3}},
 \qquad
 \mathcal V(a)=\frac{\Gamma(a)^2\Gamma(a+1)^2}{\Gamma(2a)},
 \qquad |j|\to1^- .
\end{equation}
With this normalization, the root-mean-square response per
unit area therefore grows as $\sqrt{\mathcal M^{\rm JT}_j}
\propto\mathcal E_{\rm gap}^{-3/2}$. We take the adiabatic and
infinitesimal-loop limits at fixed $|j|<1$, where the BPS subspace
is isolated. The enhancement describes how this local response
varies across charge sectors as the gap decreases.

To derive \eqref{eq:berry-edge}, we first take the Schwarzian
limit of \eqref{eq:berry-toc} and \eqref{eq:berry-otoc} at
fixed $|j|<1$ and then approach the edge $|j|\to1^-$.
For a matter insertion of weight $a$, $\mathcal V(a)$ fixes the
leading coefficient of the half-BPS spectral weight
\eqref{eq:half-bps-2pt-weight} near the lower threshold in the
Schwarzian limit. The power of the gap is independent of $\Delta_V$
and $\Delta_W$, although both weights affect the $j$ dependence away from
the edge.

Motivated by the infrared dimensions of the axion and dilaton
in \eqref{eq:berry-throat-weight}, we set $\Delta_V=\Delta_W=1$
for our two independent insertions. Since $\mathcal V(1)=1$, we obtain
\begin{equation}\label{eq:berry-edge-marginal}
 \mathcal M^{\rm JT}_j(1,1)
 \sim \frac{5}{128\,\mathcal E_{\rm gap}^{\,3}}
 =\frac{160}{(1-|j|)^6},\qquad |j|\to1^- .
\end{equation}
The black holes of Section~\ref{sec:berry-black-holes} remain at
$j=0$ as we vary the Yang--Mills coupling. A comparison with these
black holes therefore calls for the full moment
$\mathcal M^{\rm JT}_0(1,1)$ at the finite gap \eqref{eq:berry-bh-spectrum}.

To make the assumptions behind such a comparison explicit, let
$(x^1,x^2)=(x^V,x^W)$ and express all energies in Schwarzian units.
Suppose the matrix elements of $\partial_i H_{\rm SYM}$ between
BPS states and excited states in the throat agree with those of
$c_i^{\,V}V_{\rm sch}+c_i^{\,W}W_{\rm sch}$ for a single real
matrix $c$ independent of the states. Antisymmetry of
\eqref{eq:berry-spectral} would then give the throat contribution
\begin{equation}\label{eq:berry-source-map}
 F_{12}=(\det c)F_{VW}^{\rm sch},\qquad
 \mathcal M^{\rm JT}_{j,12}=|\det c|^2\,\mathcal M^{\rm JT}_j(1,1) .
\end{equation}
Matching the Hamiltonians and the length in Section~\ref{sec:sch-match}
does not guarantee that such a matrix $c$ exists.%
\footnote{See the discussion following \eqref{eq:berry-probe-variation},
where we use the half-BPS spectral weights \eqref{eq:half-bps-2pt-weight}
to test the selection rule suggested by the SYM descendant relation.}
We leave the precise dictionary between the exactly marginal
deformations of $\mathcal N=4$ SYM and operator insertions in the
$\mathcal N=2$ super-Schwarzian theory to future work.

We can nevertheless use the exact DSSYK four-point functions to
predict the second moment of the Berry curvature on the $\mathcal N=2$
super-JT disk for our two independent insertions. By comparing
different $R$-charge sectors, we determine how this moment depends
on the gap to the continuum.

We first take the Schwarzian limit at fixed charge $j$.
With $\epsilon=-\log q^2$, the Hamiltonian and length
relations in Section~\ref{sec:sch-match} give the following
normalization for our family of deformations,
\[
 H_{\rm sch}=\frac{q^{1/4}}{\epsilon^2}H,\qquad
 V_{\rm sch}=\epsilon^{-\Delta_V}V,\qquad
 W_{\rm sch}=\epsilon^{-\Delta_W}W .
\]
Setting $\theta=\pi-\epsilon k$ and $\varphi=\pi-\epsilon k'$ for
the continuum states and $\chi_s=\pi+i\epsilon s\eta_s$ for the
BPS states, we find for the two branches of \eqref{eq:Er-def}
\begin{equation}\label{eq:berry-kinematics}
 \frac{q^{1/4}}{\epsilon^2}E_s(\theta)\longrightarrow
 \mathcal E_s(k)=k^2+\eta_{-s}^2,\qquad
 \eta_s\equiv\frac{1+sj}{4}.
\end{equation}
Each term in \eqref{eq:berry-spectral} contains one insertion of
$V$, one of $W$, and two inverse powers of the energy. Thus
\begin{equation}\label{eq:berry-JT}
 \mathcal M^{\rm JT}_j(\Delta_V,\Delta_W)
 =\lim_{\epsilon\to0^+}\frac{\epsilon^{8-2\Delta_V-2\Delta_W}}{q}\,
       \mathcal M_{q,j}
 =2\big(\mathcal T^{\rm JT}_j-\operatorname{Re}\mathcal X^{\rm JT}_j\big).
\end{equation}
We absorb the BPS norm $Z_j$ into the zero-particle spectral
density $\rho_0(k)$. For an insertion of weight $a\in\{\Delta_V,\Delta_W\}$,
we denote the half-BPS spectral density on branch $s$ by
$\rho_a^{(s)}(k)$. The Schwarzian limits derived in
Appendix~\ref{app:berry-limit} give
\[
 \begin{aligned}
 \rho_0(k)
 &=\lim_{\epsilon\to0^+}\frac{Z_j}{\epsilon}\,
   \mu_0(\pi-\epsilon k)
 =\frac{k\sinh(2\pi k)}{\pi\cos(\pi j/2)},\\
 \rho_a^{(s)}(k)
 &=\lim_{\epsilon\to0^+}\epsilon^{-2a}\,
   \mu_a^{(s)}(\pi-\epsilon k)
 =\frac{k\sinh(2\pi k)}{\pi^2}\,
   \frac{\Gamma(a+\tfrac12\pm\eta_s\pm ik)}{\Gamma(2a+1)} .
 \end{aligned}
\]
Here the two $\pm$ signs denote a product over all four
independent sign choices. The factor $1/Z_j$ in the uncrossed
disk \eqref{eq:berry-vacuum-cut} is thus included in $1/\rho_0(k)$.
For either branch, the half-BPS spectral weight
\eqref{eq:half-bps-2pt-weight} of a rescaled insertion of weight
$a>0$ becomes $a\,\rho_a^{(s)}(k)\,\dd k/\mathcal E_s(k)$,
which is positive for $k>0$.%
\footnote{The finite energy spectrum \eqref{eq:Er-def} of DSSYK at
$0<q<1$ provide a natural UV regulator for perturbations of BPS
states. The squared norm of 
$K_I|b\rangle=-R O_I|b\rangle$ in \eqref{eq:berry-probe-generators}
gives $g_{II}=\langle O_I R^2 O_I\rangle_{P,j}$.
For $a=\Delta_I$ the corresponding Schwarzian limit yields an integral 
$\sum_s\int_0^\infty a\,\rho_a^{(s)}(k)\,\dd k/\mathcal E_s(k)^3$.
The integrand scales as $k^{4a-5}$ at large $k$, giving a logarithmic UV divergence for $a=1$. In the uncrossed
four-point function \eqref{eq:berry-JT-T}, the factor $1/\rho_0(k)$
exponentially suppresses the contribution from high energy states. We define the curvature moment
\eqref{eq:berry-JT} as the Schwarzian limit of the regulated observable.
Its interpretation as adiabatic transport of BPS states in the
continuum theory may require renormalization. See~\cite{Chen:2026berry}
for a related discussion in quantum field theory.}

For the crossed disk we also need the Schwarzian limit
\eqref{eq:berry-six-j-limit} of the $6j$-symbol. Combining it with
the vertices in \eqref{eq:cr4pt-half-kernel} and the relative sign
$-st$ gives the kernel $\mathcal B_{st}$ in \eqref{eq:berry-JT-B}.
The two contributions to the curvature moment are then
\begin{align}
 \mathcal T^{\rm JT}_j
 &=\Delta_V\Delta_W\sum_s\int_0^\infty
 \frac{\rho_{\Delta_V}^{(s)}(k)\rho_{\Delta_W}^{(s)}(k)}
 {\rho_0(k)\mathcal E_s(k)^5}\,\dd k ,
 \label{eq:berry-JT-T}\\
 \mathcal X^{\rm JT}_j
 &=\sum_{s,t=\pm 1}\int_0^\infty\!\dd k\int_0^\infty\!\dd k'\,
 \frac{\rho_{\Delta_V}^{(s)}(k)\rho_{\Delta_V}^{(t)}(k')}
 {\mathcal E_s(k)^3\mathcal E_t(k')^3}\,
 \mathcal B_{st}(k,k') .
 \label{eq:berry-JT-X}
\end{align}

Consider first two weight-one insertions in the neutral sector
$j=0$. The two continuum branches have the same gap
$\mathcal E_{\rm gap}=1/16$ and contribute
equally to \eqref{eq:berry-JT-T}. Using the Gamma duplication
formula and integrating by parts, we obtain
\begin{equation}\label{eq:berry-JT-T-neutral}
 \mathcal T^{\rm JT}_0
 =\frac{\pi^2}{6}+24\zeta(3)+\frac{7\pi^4}{30}.
\end{equation}
At this finite gap, the normalized moment $\mathcal M^{\rm JT}_0(1,1)$
also receives a contribution from the crossed configuration
of $V$ and $W$ in \eqref{eq:berry-JT-X}.

As $j\to1^-$, only the $s=+$ continuum approaches the BPS bound.
To see how the spectral measure and the transition amplitudes
of the two insertions compete with the four inverse powers of energy in
\eqref{eq:berry-vacuum-cut}, we write the $s=+$ contribution to
\eqref{eq:berry-JT-T} as
\begin{equation}\label{eq:berry-JT-T-factors}
 \mathcal T^{\rm JT}_{j,+}
 =\int_0^\infty
 \underbrace{\frac{\rho_0(k)}{\mathcal E_+(k)}\,\dd k}
            _{\text{spectral measure}}\,
 \frac{1}{\mathcal E_+(k)^4}\,
 \underbrace{\frac{\Delta_V\,\rho_{\Delta_V}^{(+)}(k)}{\rho_0(k)}}
            _{\text{transition weight of }V}\quad
 \underbrace{\frac{\Delta_W\,\rho_{\Delta_W}^{(+)}(k)}{\rho_0(k)}}
            _{\text{transition weight of }W}.
\end{equation}
For $a=\Delta_V$ or $\Delta_W$, the product of the spectral measure
and the corresponding transition weight recovers the half-BPS
spectral weight above.

To resolve the continuum near threshold, set
$k=\sqrt{\mathcal E_{\rm gap}}\,x$, so that
$\mathcal E_+(k)=\mathcal E_{\rm gap}(1+x^2)$.
At fixed $x$ the densities in \eqref{eq:berry-densities} give
\[
 \frac{\rho_0(k)}{\mathcal E_+(k)}\,\dd k
 \sim \frac{x^2}{\pi(1+x^2)}\,\dd x,\qquad
 \frac{a\,\rho_a^{(+)}(k)}{\rho_0(k)}
 \sim \mathcal V(a)\sqrt{\mathcal E_{\rm gap}} .
\]
The spectral density vanishes quadratically at $x=0$, but its
integral over $0\leq x\leq\sqrt{c-1}$ has a finite, nonzero limit
for any fixed $c>1$. For either insertion, the sum of squared transition
amplitudes into the corresponding energy window
$[\mathcal E_{\rm gap},c\,\mathcal E_{\rm gap}]$, averaged over
initial BPS states, therefore scales as $\sqrt{\mathcal E_{\rm gap}}$.
The root-mean-square amplitude to reach this window vanishes as
$\mathcal E_{\rm gap}^{1/4}$.

To identify the energies that dominate the curvature moment, we
combine all four factors in \eqref{eq:berry-JT-T-factors}. The two
transition weights cancel one of the four inverse powers of the gap,
giving
\[
 \mathcal T^{\rm JT}_{j,+}
 \sim \frac{\mathcal V(\Delta_V)\mathcal V(\Delta_W)}
            {\pi\,\mathcal E_{\rm gap}^{3}}
 \int_0^\infty \frac{x^2\,\dd x}{(1+x^2)^5}.
\]
The contribution per unit $x$ vanishes at threshold, peaks at
$x=1/2$, and falls as $x^{-8}$ for large $x$. Thus the leading
contribution comes from $k$ of order $\sqrt{\mathcal E_{\rm gap}}$,
where the energy above threshold is comparable to the gap itself.

To compare the two disks, set $\delta=\sqrt{\mathcal E_{\rm gap}}
=(1-j)/4$. In the crossed disk only the $(++)$ term allows both
energies to approach the BPS bound. The other three terms are
subleading because at least one intermediate energy remains gapped.
Both disks carry the same BPS normalization $\cos(\pi j/2)$.
It appears in $1/\rho_0(k)$ in \eqref{eq:berry-JT-T} and in
$\mathcal B_{++}(k,k')$ in \eqref{eq:berry-JT-X}, so it cancels
in their ratio.

For $k,k'$ of order $\delta$, the kernel
$\mathcal B_{++}(k,k')/\cos(\pi j/2)$ tends to a finite, nonzero
constant, as shown in Appendix~\ref{app:berry-limit}. The two
continuum energies can therefore vary independently throughout
the threshold region. Using $\rho_a^{(+)}(k)\propto k^2$ there,
we find, up to factors independent of the gap,
\[
 \frac{\mathcal T^{\rm JT}_j}{\cos(\pi j/2)}
 \propto \int_0^\infty\frac{k^2\,\dd k}{(k^2+\delta^2)^5}
 \propto \delta^{-7},\qquad
 \frac{\mathcal X^{\rm JT}_j}{\cos(\pi j/2)}
 \propto \left(\int_0^\infty\frac{k^2\,\dd k}{(k^2+\delta^2)^3}\right)^2
 \propto \delta^{-6}.
\]
Both disks contain four inverse powers of energy from the curvature
moment. Each independent continuum sum contributes a factor
$k^2\,\dd k/\mathcal E_+(k)$ of order $\delta$ near threshold.
The uncrossed disk has one such sum and the crossed disk has two.
Comparing \eqref{eq:berry-edge-T} and \eqref{eq:berry-edge-X}, we find
\[
 \frac{\mathcal X^{\rm JT}_j}{\mathcal T^{\rm JT}_j}
 \sim \frac{2}{5}\,\mathcal C_{\rm X}(\Delta_V,\Delta_W)
 \sqrt{\mathcal E_{\rm gap}},\qquad
 \mathcal C_{\rm X}(1,1)=2\big[\zeta(3)-1\big],
\]
where the positive coefficient $\mathcal C_{\rm X}$ is given in
\eqref{eq:berry-crossed-coefficient}. The crossed configuration
thus reduces the moment at subleading order, leaving the inverse
cube in \eqref{eq:berry-edge} unchanged. Charge reflection gives the
same result as $j\to-1^+$.

\section{Summary and outlook}\label{sec:outlook}

We have shown that in $\mathcal N=2$ DSSYK, the Hilbert space
for any fixed sequence of matter insertions decomposes into an
orthogonal sum of irreducible one-particle representations of
the superchord algebra. Both boundary Hamiltonians $H_{L/R}$ preserve
each summand, so we can determine their joint spectrum one
representation at a time. We carried this out for a single
neutral matter insertion.

Without matter, $H_L=H_R$, and for $|j|<1$ a gap separates the
BPS state from a bounded continuum. With one neutral matter
chord, $H_L$ and $H_R$ are distinct commuting operators, and
the two boundaries can carry different energies. The matter
weight $\Delta_V$ leaves the energy bands on each side unchanged
but controls how the two energies are correlated in the joint
spectral measure. Using a family of seed states and their charge
conjugates, we constructed the joint eigenstates and computed
their norms. In addition to the fully BPS state and the continuum
with both energies positive, we found families of half-BPS states.
Their energy vanishes on one boundary and varies continuously
above a gap on the other.

At finite $q$, these wavefunctions and spectral measures give
exact two-point and crossed four-point functions with BPS and
finite-energy boundary conditions. The half-BPS states encode
the transitions between BPS states and the continuum that
govern the adiabatic response to a change in the Hamiltonian.
We combined the uncrossed and crossed four-point functions to
compute the second moment of the non-Abelian Berry curvature
per BPS state. The uncrossed configuration samples a single
excitation energy, while the crossed configuration samples two
independent energies through the left and right half-BPS states.

In the Schwarzian limit, we related the one-particle seed
subspace of DSSYK to the scalar sector of $\mathcal N=2$ JT
supergravity coupled to a long $\su$ matter multiplet with a
neutral superprimary. A single unitary map identifies both
boundary Hamiltonians and the wormhole length operator in the
two descriptions.

This matching leads to a prediction for the curvature moment on
the super-JT disk for two independent, normalized neutral operators.
The $\mathrm{AdS}_5$ black holes considered here motivate the
choice $j=0$ and $\Delta_V=\Delta_W=1$. Extracting the response
to marginal deformations of $\mathcal N=4$ SYM requires determining
how supersymmetry relates the two sets of transition amplitudes
in the throat.

Near the edge of the BPS window, $|j|\to1^-$, the moment grows as
$\mathcal E_{\rm gap}^{-3}$ for any fixed $\Delta_V,\Delta_W>0$.
Transitions just above the gap dominate the response.
The crossed configuration is suppressed relative to the uncrossed
one by a factor of order $\sqrt{\mathcal E_{\rm gap}}$.
Our calculation at strictly infinite
$N$ thus determines the scale of the response. Testing for level
repulsion in the curvature spectrum requires finite-$N$ information.

These results suggest several directions for further work.

\paragraph{Quantum group origins.}
The crossed four-point functions in $\mathcal N=2$ DSSYK are built
from the same $U_q(\mathfrak{su}(1,1))$ $6j$-symbol that appears in
bosonic DSSYK~\cite{Berkooz:2018jqr}. In \eqref{eq:cr4pt-lr-result},
for example, equal branch labels select a single kernel with
$u=\Delta_W+\tfrac12$,
whereas opposite labels give a linear combination of kernels with
$u=\Delta_W$ and $u=\Delta_W+1$. Could these combinations, including
their relative coefficients, arise from decomposing a single
supersymmetric $6j$-symbol into its bosonic components?

In bosonic DSSYK, one can construct the quantum group generators
from the chord algebra and use their coproduct to build the
multi-particle Hilbert space~\cite{Lin_2023,vanderHeijden:2025quantum}.
A natural next step is to identify a supersymmetric extension of
this quantum group within the superchord algebra. One could then
try to derive the decomposition \eqref{eq:mpchord-many-fusion}
from its tensor product rules and the crossed correlators from the
change of basis between different fusion channels. This would help
explain which continuum states a given perturbation can excite from
a BPS state and how these states contribute to the crossed
configuration in the curvature moment.

A complementary approach starts from the description of bosonic
DSSYK in terms of a constrained particle on the quantum
group~\cite{Blommaert:2023opb,Belaey:2025edge} or on a
$q$-deformation of AdS$_2$~\cite{Berkooz:2022mfk,Schouten:2025DSSYK}.
This suggests a finite-$q$ analogue of the super-JT construction
\eqref{eq:HJT-def}. One would assign representations to the two
boundaries and the matter, use the coproduct to define the diagonal
action of the quantum supergroup on their ordered tensor product,
and take coinvariants. The test is whether this procedure recovers
the chord Hilbert space with its inner product and the action of
both boundary supercharges.

\paragraph{Entropy of BPS black holes.}
Counting open chords gives a microscopic measure of the wormhole
length. The dilaton has no equally direct description in the chord
basis. A clue to its origin comes from the entropy of partially
entangled thermal states (PETS) in bosonic DSSYK~\cite{Dong:2026wedge}.
Taking the semiclassical limit first and then the limit of large
insertion weight, one finds that the entropy of one boundary obeys the
Faulkner--Lewkowycz--Maldacena formula~\cite{Faulkner:2013flm}.
It is the sum of an area term independent of the matter flavor
state and the entropy of the matter in the entanglement wedge.
For a single insertion, the thermal two-point function determines
the change in the area term. In the Schwarzian regime, this change
agrees to first order in the backreaction with the shift in
$\Phi_{\min}/(4G_N)$, where $\Phi_{\min}$ is the minimum value of
the JT dilaton~\cite{Dong:2026wedge,Goel:2018pets}.\footnote{Let
$\beta_L/2$ and $\beta_R/2$ be the Euclidean preparation times and
set $x=\pi\min(\beta_L,\beta_R)/(\beta_L+\beta_R)$. For an insertion
of dimension $\Delta$, both calculations give $2\Delta(1-x\cot x)$.}

In $\mathcal N=2$ DSSYK, the BPS wormhole without matter is
maximally entangled between the two copies of the BPS subspace at
fixed $R$-charge $j$. Its one-sided entropy is therefore
$\log D_{\rm BPS}$. The wavefunction \eqref{eq:psi-def} already
encodes the fraction of states that are BPS,
$1/Z_j=\overline{D_{\rm BPS}}/\operatorname{Tr}_j\mathbf 1$~\cite{Boruch:2023bte}.
It would be interesting to understand how
the extremal area term in super-JT gravity accounts for the leading
entropy in each charge sector and which part of the charge dependence
comes from quantum corrections.

The fully BPS state $|\Phi_{\Delta_V,j}\rangle$ lets us ask how much
entanglement is lost when we insert matter into the wormhole.
For a neutral Hermitian operator $V$, the reduced density matrix is
proportional to $(PVP)^2$. Its purity therefore involves
the crossed four-point function \eqref{eq:full-bps-crossed-six-j}
with $\Delta_W=\Delta_V$.
At $j=0$ and $\Delta_V\gg1$, the super-JT calculation gives a
von Neumann entropy of $\log D_{\rm BPS}-\tfrac12$, with the
classical area unchanged~\cite{Lin:2022zxd}. A natural goal is to
derive this entropy deficit from the chord description and determine
its dependence on $j$ and $\Delta_V$.

\paragraph{$\mathcal N=2$ super-Liouville theory.}
In bosonic DSSYK, the triple-scaling limit of the chord Hamiltonian
without matter gives Liouville quantum mechanics for the renormalized
wormhole length~\cite{Berkooz:2018qkz,Lin:2022rbf}. Super-Liouville
quantum mechanics similarly describes the empty wormhole in
$\mathcal N=2$ super-JT gravity~\cite{Berkooz:2020xne,Lin:2022zxd}.
In the bosonic case, one can also derive Schwarzian correlators from
two-dimensional Liouville theory~\cite{Mertens:2017bootstrap}. Each
bulk vertex operator between two ZZ branes becomes a Schwarzian
bilocal, so two bulk insertions give a boundary four-point function.
Exchanging the two middle endpoints crosses the bilocals. Under
this exchange, the monodromy of the Liouville conformal blocks
reduces in the Schwarzian limit to the $SU(1,1)$ $6j$-symbol.

Mirror symmetry has recently yielded explicit expressions for the
bulk three-point structure constants of $\mathcal N=2$ Liouville
theory~\cite{Muhlmann:2026liouville}. As proposed there, one could
combine these with the supersymmetric ZZ boundary
wavefunctions~\cite{Eguchi:2003boundary,Ahn:2004zz} and take the
Liouville coupling $b\to0$ to recover super-Schwarzian correlators.
To compute the crossed four-point functions, one would also need
the monodromy of the $\mathcal N=2$ superconformal blocks.
For two neutral matter operators with alternating BPS and finite-energy
boundary segments, we can test this proposal by asking whether
the limit reproduces the kernel $\mathcal B_{st}(k,k')$ in
\eqref{eq:berry-JT-B} for each pair of continuum branches.
This would give an independent derivation of the crossed term in the BPS Berry curvature moment.

\paragraph{Emergent time in the bulk.}
Both boundary Hamiltonians annihilate the BPS wormhole states
$|\Psi_j\rangle$ and $|\Phi_{\Delta_V,j}\rangle$. Yet inserting
neutral matter and projecting back onto the BPS subspace changes
the distribution of wormhole lengths, as measured by the crossed
four-point function \eqref{eq:full-BPS-cr4pt}. Can an observer
inside the wormhole describe the response to such a perturbation
as a function of time?

A clue comes from the quadratic Casimir of the matter
$\su$ representation in super-JT gravity~\cite{Lin:2022notime,Lin:2022zxd}.
It commutes with the diagonal gauge constraints, and its eigenvalue
depends on $\Delta_V$ even when both boundary energies vanish. In DSSYK, the
matter weight $\Delta_V=p_V/p$ can vary continuously in the
double-scaling limit, and the boundary supercharges preserve each
$\mathcal H_{\Delta_V}$. It would be interesting to construct a two-sided
operator on the chord Hilbert space that reduces to the matter
Casimir in the Schwarzian limit.

An analogy with de Sitter space suggests how to use this operator.
There, the observer's energy is a function of the representation
label, and its Fourier conjugate measures proper time along the
observer's worldline~\cite{Kolchmeyer:2024horizon,Kim:2026worldline}.
Could a function of the matter Casimir generate a similar evolution
inside the BPS wormhole? At fixed $\Delta_V$, this evolution would
give $|\Phi_{\Delta_V,j}\rangle$ only an overall phase. One could
prepare a superposition of BPS wormholes with different matter
weights at the same charge $j$. Measuring their relative phases
would require an operator that connects different $\mathcal H_{\Delta_V}$
sectors, since the length operator preserves each sector. It would
be interesting to identify such an operator and determine whether the
bulk geometry selects a function of the Casimir that generates
translations in the observer's proper time.

\paragraph{Finite-$N$ corrections.}
At finite $N$, the continuum above the BPS gap resolves into
discrete levels. Exact diagonalization could determine how close
to the edge of the BPS window the inverse-cube law
\eqref{eq:berry-edge} holds and test for level repulsion among
the eigenvalues of $iF_{VW}$ within a fixed symmetry sector.

In microscopic $\mathcal N=2$ SYK with generic couplings, the BPS
states concentrate in a narrow window of fermion numbers
$|n_{\rm f}-N/2|\leq p/2$~\cite{Chang:2024fortuity}. As $N$ grows
at fixed $p$, any fixed fermion number eventually falls outside
this window. The BPS states are therefore fortuitous. Their
$Q$-cohomology classes cannot be lifted to arbitrarily large $N$.
The double-scaling limit at fixed $j$ follows the window as it
moves, which explains how the averaged BPS fraction $1/Z_j$ can
nevertheless have a smooth limit.

\section*{Ackowledgements}

We thank Jan Boruch, Yiming Chen, Sean Colin-Ellerin,  Henry Lin, Guanda Lin,  Hong Liu,    Vladimir Narovlansky, Herman Verlinde and Cynthia Yan for helpful discussions. This material is based upon work supported by the U.S. Department of Energy, Office of Science, Office of High Energy Physics, under Award Number DE-SC0011702, by funds from the University of California, and by the John Templeton Foundation under Grant Number 63670.

\paragraph{AI statement.}  We acknowledge the  OpenAI researcher program for providing free access to ChatGPT Pro accounts. ChatGPT-6.3 Astra has helped formalizing the block decomposition of multi-particle sectors into an intertwining map. The authors also used  GPT-6.3 Astra for formatting, editing and cross-checking.

\appendix

\section{Details on the one-particle continuum states}\label{app:Q-def}

For a single neutral matter chord, we derive the continuum
wavefunction \eqref{eq:continuum-one-state} and its normalization
\eqref{eq:overlap} at arbitrary fixed weight $\Delta>0$ and
charge $j\in\mathbb R$. Following
Section~\ref{sec:finite-energy}, we set $x=\cos\theta_L$,
$y=\cos\theta_R$, $D=\Delta+\tfrac12$ and $\rho=q^{2D}$.
We also write $w_n=(q^2;q^2)_n$.

\subsection{The coupled recurrences}

The left Hamiltonian acts on the seeds as
\begin{equation}\label{eq:continuum-seed-action}
 \begin{aligned}
 H_L|S_{m,n}\rangle
 &=|S_{m+1,n}\rangle+q^{-1/4}c_-|S_{m,n}\rangle\\
 &\quad+q^{-1/2}\big[(1-q^{2m})|S_{m-1,n}\rangle
       +\rho q^{2m}(1-q^{2n})|S_{m,n-1}\rangle\big],
 \end{aligned}
\end{equation}
where $c_\pm=q^{(j\pm1)/2}+q^{-(j\pm1)/2}$. Exchanging the two
intervals and sending $j\to-j$ gives the action of $H_R$.
The same relations hold on the descendants $Q_LQ_R|S_{m,n}\rangle$.
Substituting the expansion in \eqref{eq:continuum-one-state}
and using \eqref{eq:one-particle-energies} gives
\begin{equation}\label{eq:Q-recursion}
 \begin{aligned}
 2x Q_{m,n}&=Q_{m+1,n}+(1-q^{2m})Q_{m-1,n}+\rho q^{2m}Q_{m,n+1},\\
 2y Q_{m,n}&=Q_{m,n+1}+(1-q^{2n})Q_{m,n-1}+\rho q^{2n}Q_{m+1,n}.
 \end{aligned}
\end{equation}
Here $Q_{m,n}=Q_{m,n}(x,y;q^2,\rho)$, and terms with negative
indices vanish. The determinant of the two equations for
$Q_{m+1,n}$ and $Q_{m,n+1}$ is $1-\rho^2q^{2(m+n)}>0$.
Thus $Q_{0,0}=1$ fixes the solution recursively.

For real angles the solution can be written as a ratio of two
$q$-Hermite sums \cite{Berkooz:2018jqr}. The denominator is the
Poisson kernel
\begin{equation}
 K(\boldsymbol\theta)
 =\sum_{k\geq0}\frac{\rho^k}{w_k}H_k(x;q^2)H_k(y;q^2)
 =\frac{(\rho^2;q^2)_\infty}
 {(\rho e^{\pm i\theta_L\pm i\theta_R};q^2)_\infty}
 =\gamma_D(\theta_L,\theta_R)^2 .
\end{equation}
Shifting the two polynomial degrees in the numerator gives
\begin{equation}
 Q_{m,n}(x,y;q^2,\rho)=\frac{1}{K(\boldsymbol\theta)}
 \sum_{k\geq0}\frac{\rho^k}{w_k}
 H_{m+k}(x;q^2)H_{n+k}(y;q^2).
\end{equation}
To verify the first equation in \eqref{eq:Q-recursion}, use
$2xH_\ell=H_{\ell+1}+(1-q^{2\ell})H_{\ell-1}$ and split
\[
 1-q^{2(m+k)}=(1-q^{2m})+q^{2m}(1-q^{2k}).
\]
The first term gives $(1-q^{2m})Q_{m-1,n}$. In the second,
$(1-q^{2k})/w_k=1/w_{k-1}$ for $k\geq1$, so shifting the
summation index gives $\rho q^{2m}Q_{m,n+1}$. The second
recurrence follows by symmetry.

\subsection{Operator representation}

To sum the overlaps, we express the two $q$-Hermite factors
in a tensor product of two ordinary chord Hilbert spaces
\cite{Berkooz:2018jqr,Berkooz:2018qkz}. We use round brackets for
the orthonormal number basis and take
\begin{equation}
 (n|\theta)=\frac{H_n(\cos\theta;q^2)}{\sqrt{w_n}},\qquad
 \int_0^\pi\dd\theta\,\mu_0(\theta)|\theta)(\theta|=1,\qquad
 (\theta|\varphi)=\frac{\delta(\theta-\varphi)}{\mu_0(\theta)} .
\end{equation}
Write $|\boldsymbol\theta)=|\theta_L)\otimes|\theta_R)$ and
$|m,n)=|m)\otimes|n)$. With $a|n)=\sqrt{1-q^{2n}}\,|n-1)$
on each factor, the entangler of~\cite{Okuyama:2024yya,xu2024chord} takes the form
\begin{equation}
 \mathcal E_\rho=\frac{1}{(\rho a_La_R;q^2)_\infty}
 =\sum_{k\geq0}\frac{\rho^k}{w_k}a_L^k a_R^k .
\end{equation}
Each term shifts both polynomial degrees by $k$. Consequently
\cite{xu2024von},
\begin{equation}\label{eq:def-Q}
 \frac{Q_{m,n}(x,y;q^2,\rho)}{\sqrt{w_m w_n}}
 =\frac{(m,n|\mathcal E_\rho|\boldsymbol\theta)}
 {K(\boldsymbol\theta)} .
\end{equation}

\subsection{The overlap of seed states $\ket{S_{m,n}}$}

The physical seed states are not orthogonal at fixed $m+n$.
Their inner products
\begin{equation}\label{eq:def-I}
 I(m,n|p,r)=\langle S_{m,n}|S_{p,r}\rangle
\end{equation}
satisfy the recursion relation:
\begin{equation}
 \begin{aligned}
 I(m,n|p,r)
 &=q^{-1/2}(1-q^{2p})I(m-1,n|p-1,r)\\
 &\quad+q^{-1/2}\rho q^{2p}(1-q^{2r})I(m-1,n|p,r-1),
 \end{aligned}
\end{equation}
for $m>0$, together with the reflected relation for $n>0$.
The initial condition is $I(0,0|p,r)=C_{\Delta}\delta_{p0}\delta_{r0}$.
To keep this normalization explicit, define the map
\begin{equation}
 T|m,n)=\frac{q^{(m+n)/4}}{\sqrt{C_{\Delta} w_m w_n}}|S_{m,n}\rangle .
\end{equation}
The Gram matrix of these rescaled seeds is $T^\dagger T$.
Equation~\eqref{eq:def-Q} gives
\begin{equation}
 |\omega_{\Delta,j}(\boldsymbol\theta)\rangle
 =\frac{\sqrt{C_{\Delta}}}{K(\boldsymbol\theta)}
 T\mathcal E_\rho|\boldsymbol\theta).
\end{equation}

In the operator solution of the chord recursion \cite{xu2024von},
$\mathcal E_\rho^\dagger T^\dagger T\mathcal E_\rho$ acts by
multiplication by $K$ in the angle basis. To see this, let
$A_L=q^{1/4}H_L-c_-$ and $A_R=q^{1/4}H_R-c_+$. By
\eqref{eq:continuum-seed-action},
\begin{equation}
 A_LT=T\big(a_L^\dagger+a_L+\rho q^{2\hat n_L}a_R\big),
 \qquad
 A_LT\mathcal E_\rho=T\mathcal E_\rho(a_L^\dagger+a_L).
\end{equation}
The second identity follows from
$[a^k,a^\dagger]=(1-q^{2k})q^{2\hat n}a^{k-1}$, where
$\hat n|n)=n|n)$. The same identities hold with $L$ and $R$
exchanged. Since $A_L$ and $A_R$ are self-adjoint, the transformed
Gram matrix commutes with both $a_L^\dagger+a_L$ and
$a_R^\dagger+a_R$. Its matrix elements in the angle basis are
therefore diagonal. The multiplier is fixed by the vacuum row,
\begin{equation}
 (0,0|\mathcal E_\rho^\dagger T^\dagger T\mathcal E_\rho|m,n)
 =(0,0|\mathcal E_\rho|m,n)=\rho^m\delta_{mn},
\end{equation}
where we used the initial condition for $I$. These are precisely
the $q$-Hermite coefficients of $K(\boldsymbol\theta)$.

One power of $K$ thus cancels between the Gram matrix and the two
wavefunctions. Restoring the two angle measures, we obtain
\begin{equation}\label{eq:continuum-seed-overlap}
 \langle\omega_{\Delta,j}(\boldsymbol\theta)
 |\omega_{\Delta,j}(\boldsymbol\varphi)\rangle
 =\frac{C_{\Delta}\,\delta(\theta_L-\varphi_L)\delta(\theta_R-\varphi_R)}
 {\mu_0(\theta_L)\mu_0(\theta_R)\gamma_D(\theta_L,\theta_R)^2}.
\end{equation}
Multiplying by the two energies as in \eqref{eq:QbQ} gives
the descendant overlap \eqref{eq:overlap}.

This construction also establishes completeness. Since $\rho<1$
and $\|a_La_R\|\leq1$, both $\mathcal E_\rho$ and its inverse
are bounded. The Poisson kernel $K$ is continuous and strictly
positive on the closed angle square. Thus
$T\mathcal E_\rho K^{-1/2}$ is unitary onto the closed span of
the $XX$ seeds. To end in $J_L+J_R=0$ after acting with $Q_LQ_R$,
the input must have two more $X$'s than $O$'s. Alternation forces
one excess $X$ in each interval, so these seeds exhaust the input
space. On this space $Q_LQ_R/\sqrt{H_LH_R}$ is an isometry at
positive energies by \eqref{eq:QbQ}. The $Q_LQ_R$ channel therefore
has multiplicity one and no additional discrete spectrum. Charge
conjugation gives the same conclusion for $\bar Q_L\bar Q_R$.

\section{Solving the BPS equations with matter}\label{app:Solve-half-bps}

We again consider a single neutral matter chord of arbitrary
weight $\Delta>0$, now with the charge $j$ fixed in the BPS
window $|j|<1$. We derive the half-BPS wavefunctions
\eqref{eq:half-BPS-states}--\eqref{eq:omega-half-bps-right}
and the fully BPS wavefunction
\eqref{eq:full-bps-Phi-1}--\eqref{eq:omega-full-bps}.
In $|\Phi_s^{(A)}\rangle$, $A=L,R$ labels the BPS boundary
and $s=\pm1$ labels the energy branch on the opposite
boundary. We first solve the left BPS equations with the right
energy on the $-$ branch. Charge conjugation and reflection
then give the other three families. Imposing the BPS equations
on both boundaries fixes the remaining spectral parameter.

We use the notation of Appendix~\ref{app:Q-def},
\[
 D=\Delta+\tfrac12,\qquad \rho=q^{2D},\qquad
 w_n=(q^2;q^2)_n,\qquad c_\pm=-2x_{j,\pm},
\]
where $x_{j,\pm}$ are defined in \eqref{eq:xj-def}. We impose
the BPS equations at each fixed chord number. Only finitely
many terms in the formal seed contribute to each coefficient.

\subsection{Half-BPS states}

For $|\Phi_-^{(L)}(\theta)\rangle$, the left energy vanishes
and the right energy is $E_R^-(\theta,j)=E_-(\theta)$.
As in \eqref{eq:continuum-one-state}, we start with the
$XX$ seeds $|S^-_{m,n}\rangle=|S_{m,n}\rangle=|m,XX,n,XX,j\rangle$,
where $m,n$ are the left and right chord levels. For a sequence
of coefficients $c_{m,n}$, write
\begin{equation}
 |\omega[c]\rangle=\sum_{m,n\geq0}c_{m,n}|S_{m,n}\rangle,
 \qquad
 |\Phi[c]\rangle=Q_LQ_R|\omega[c]\rangle .
\end{equation}
Nilpotency gives $Q_L|\Phi[c]\rangle=0$. The remaining
conditions in \eqref{eq:BPS-left} and \eqref{eq:energy-right} are
\begin{equation}
 \bar Q_L|\Phi[c]\rangle=0,\qquad
 H_R|\Phi[c]\rangle=E_-(\theta)|\Phi[c]\rangle .
\end{equation}

Since $\bar Q_L$ annihilates each $|S_{m,n}\rangle$, the
supercharge algebra gives
$\bar Q_L|\Phi[c]\rangle=Q_R H_L|\omega[c]\rangle$.
Using \eqref{eq:continuum-seed-action}, we write
\begin{equation}
 \begin{aligned}
 q^{1/2}H_L|\omega[c]\rangle
 &=\sum_{m,n\geq0}\mathcal F_L[c]_{m,n}|S_{m,n}\rangle ,\\
 \mathcal F_L[c]_{m,n}
 &=(1-q^{2m+2})c_{m+1,n}+\rho q^{2m}(1-q^{2n+2})c_{m,n+1}\\
 &\quad+q^{1/2}c_{m-1,n}+q^{1/4}c_-c_{m,n}.
 \end{aligned}
\end{equation}
Coefficients with a negative index vanish. To see how the
left BPS condition constrains this sequence, apply $Q_R$
using \eqref{eq:supercharge-2} and
\eqref{eq:OXR-1}--\eqref{eq:OXR-2}. The result has charge $j-1$,
\begin{equation}\label{eq:S-def}
 \begin{aligned}
 \bar Q_L|\Phi[c]\rangle
 =\sum_{m,n\geq0}\Big[&
 S_{1,mn}|m,XX,n,OX,j-1\rangle
 +S_{2,mn}|m,XX,n,XO,j-1\rangle\\
 &+S_{3,mn}|m,OX,n,XX,j-1\rangle
 +S_{4,mn}|m,XO,n,XX,j-1\rangle\Big],
 \end{aligned}
\end{equation}
where
\begin{equation}
 \begin{aligned}
 S_{1,mn}&=-q^{j/2-1/4+n}\mathcal F_L[c]_{m,n},\\
 S_{2,mn}&=-q^{j/2-1/4}\mathcal F_L[c]_{m,n}
            -q^{-1/2}\mathcal F_L[c]_{m,n-1},\qquad n\geq1,\\
 S_{3,mn}&=q^{j/2-1/4+\Delta+m+n}\mathcal F_L[c]_{m,n},\\
 S_{4,mn}&=q^{j/2-1/4+\Delta+n}\mathcal F_L[c]_{m,n},
            \qquad m\geq1.
 \end{aligned}
\end{equation}
Closing the single $X$ in a level-zero $XX$ word leaves the
empty word, for which $OX$ and $XO$ coincide. We count it
once in \eqref{eq:S-def} by keeping the $OX$ term and setting
$S_{2,m0}=S_{4,0n}=0$. The coefficient $S_{1,mn}$ then forces
$\mathcal F_L[c]_{m,n}$ to vanish at every pair of levels.
Conversely, this suffices to set all four coefficients to zero.
Thus
\begin{equation}\label{eq:Fc}
 \bar Q_L|\Phi[c]\rangle=0
 \quad\Longleftrightarrow\quad
 \mathcal F_L[c]_{m,n}=0\quad\text{for all }m,n\geq0 .
\end{equation}

The left BPS equation leaves the right energy undetermined.
Since $H_R$ commutes with $Q_LQ_R$, it suffices to solve
$H_R|\omega[c]\rangle=E_-(\theta)|\omega[c]\rangle$.
Reflecting \eqref{eq:continuum-seed-action} exchanges $m,n$
and sends $j\to-j$, giving
\begin{equation}\label{eq:HR-half-BPS-basis}
 \begin{aligned}
 H_R|S_{m,n}\rangle
 &=|S_{m,n+1}\rangle+q^{-1/4}c_+|S_{m,n}\rangle\\
 &\quad+q^{-1/2}\big[(1-q^{2n})|S_{m,n-1}\rangle
       +\rho q^{2n}(1-q^{2m})|S_{m-1,n}\rangle\big].
 \end{aligned}
\end{equation}
Collecting the coefficient of $|S_{m,n}\rangle$ gives
\begin{equation}\label{eq:HR-half-BPS-coeff}
 \begin{aligned}
 E_-(\theta)c_{m,n}
 &=c_{m,n-1}+q^{-1/4}c_+c_{m,n}\\
 &\quad+q^{-1/2}\big[(1-q^{2n+2})c_{m,n+1}
       +\rho q^{2n}(1-q^{2m+2})c_{m+1,n}\big].
 \end{aligned}
\end{equation}
By \eqref{eq:Er-def}, $E_-(\theta)=q^{-1/4}(c_++2\cos\theta)$.
The diagonal terms cancel, leaving
\begin{equation}\label{eq:right-recursion-c-half-BPS}
 \begin{aligned}
 2q^{-1/4}\cos\theta\,c_{m,n}
 &=c_{m,n-1}+q^{-1/2}(1-q^{2n+2})c_{m,n+1}\\
 &\quad+q^{-1/2}\rho q^{2n}(1-q^{2m+2})c_{m+1,n}.
 \end{aligned}
\end{equation}

To compare with the continuum solution, set
\[
 c_{m,n}=\frac{q^{(m+n)/4}}{w_m w_n}\,a_{m,n}.
\]
Equations~\eqref{eq:Fc} and \eqref{eq:right-recursion-c-half-BPS}
then become
\begin{align}
 2x_{j,-}a_{m,n}
 &=a_{m+1,n}+(1-q^{2m})a_{m-1,n}+\rho q^{2m}a_{m,n+1},
 \label{eq:left-recursion-a-half-BPS}\\
 2\cos\theta\,a_{m,n}
 &=a_{m,n+1}+(1-q^{2n})a_{m,n-1}+\rho q^{2n}a_{m+1,n}.
 \label{eq:right-recursion-a-half-BPS}
\end{align}
These are the coupled recurrences \eqref{eq:Q-recursion}
at $x=x_{j,-}$ and $y=\cos\theta$. Their determinant
$1-\rho^2q^{2(m+n)}$ is independent of $x,y$, so the same
initial condition $a_{0,0}=1$ fixes the solution even though
$x_{j,-}<-1$. We obtain
\begin{equation}\label{eq:cmn-def}
 c_{m,n}=\frac{q^{(m+n)/4}}{w_m w_n}
 Q_{m,n}(x_{j,-},\cos\theta;q^2,\rho).
\end{equation}
Thus $|\omega[c]\rangle=|\omega_-^{(L)}(\theta)\rangle_{\Delta,j}$
and $|\Phi[c]\rangle=|\Phi_-^{(L)}(\theta)\rangle$ in
\eqref{eq:half-BPS-states} and \eqref{eq:omega-half-bps}.

Charge conjugation exchanges $X$ and $O$ and sends $j\to-j$.
Since $x_{-j,-}=x_{j,+}$, replacing $x_{j,-}$ by $x_{j,+}$
in \eqref{eq:cmn-def} and using
$|S^+_{m,n}\rangle=|m,OO,n,OO,j\rangle$ gives
$|\omega_+^{(L)}(\theta)\rangle_{\Delta,j}$. With the phase
convention of \eqref{eq:half-BPS-states}, the corresponding
descendant is $|\Phi_+^{(L)}(\theta)\rangle
=\bar Q_L\bar Q_R|\omega_+^{(L)}(\theta)\rangle_{\Delta,j}$,
with right energy $E_+(\theta)$.

Reflection exchanges the boundaries and sends $(j,s)$ to
$(-j,-s)$. Using $x_{-j,-s}=x_{j,s}$ and
$Q_{n,m}(x,y;q^2,\rho)=Q_{m,n}(y,x;q^2,\rho)$, we obtain
\begin{equation}
 |\omega_s^{(R)}(\varphi)\rangle_{\Delta,j}
 =\sum_{m,n\geq0}\frac{q^{(m+n)/4}}{w_m w_n}
 Q_{m,n}(\cos\varphi,x_{j,s};q^2,\rho)|S^{-s}_{m,n}\rangle .
\end{equation}
The $XX$ seed therefore gives $|\Phi_+^{(R)}(\varphi)\rangle$
and the $OO$ seed gives $|\Phi_-^{(R)}(\varphi)\rangle$.
With the supercharges ordered as in \eqref{eq:half-BPS-states-right},
these states have left energy $E_s(\varphi)$, as required by
\eqref{eq:energy-left-half-bps}.

\subsection{The fully BPS state}

Starting from $|\Phi_-^{(L)}(\theta)\rangle$, we now impose
the right BPS equations as well. The right energy vanishes
at $\cos\theta=-c_+/2=x_{j,+}$. Since $x_{j,+}<-1$, we
continue the polynomial coefficients in \eqref{eq:cmn-def}
to this value at each fixed pair of levels. This gives
\begin{equation}\label{eq:fully-BPS-negative}
 \begin{aligned}
 |\Phi_{\Delta,j}\rangle&=Q_LQ_R|\omega_{\Delta,j}\rangle,\\
 |\omega_{\Delta,j}\rangle
 &=\sum_{m,n\geq0}\frac{q^{(m+n)/4}}{w_m w_n}
 Q_{m,n}(x_{j,-},x_{j,+};q^2,\rho)|S_{m,n}\rangle ,
 \end{aligned}
\end{equation}
in agreement with \eqref{eq:full-bps-Phi-1} and
\eqref{eq:omega-full-bps}. Nilpotency and $\{Q_L,Q_R\}=0$
give $Q_L|\Phi_{\Delta,j}\rangle=Q_R|\Phi_{\Delta,j}\rangle=0$.

For the barred equations, write $a_{m,n}=Q_{m,n}(x_{j,-},x_{j,+};q^2,\rho)$
and $c_{m,n}=q^{(m+n)/4}a_{m,n}/(w_m w_n)$. The left recurrence
\eqref{eq:left-recursion-a-half-BPS} still holds after continuation,
so
\begin{equation}\label{eq:fully-BPS-left-residual}
 \mathcal F_L[c]_{m,n}
 =\frac{q^{(m+n+1)/4}}{w_m w_n}
 \big[a_{m+1,n}+(1-q^{2m})a_{m-1,n}
 +\rho q^{2m}a_{m,n+1}-2x_{j,-}a_{m,n}\big]=0 .
\end{equation}
Thus $\bar Q_L|\Phi_{\Delta,j}\rangle=0$ by \eqref{eq:Fc}.

For the right equation we use $\bar Q_R|S_{m,n}\rangle=0$.
Anticommuting $\bar Q_R$ past $Q_L$ gives the relative minus sign
in
\[
 \bar Q_R|\Phi_{\Delta,j}\rangle=-Q_L H_R|\omega_{\Delta,j}\rangle .
\]
The right counterpart of $\mathcal F_L$ follows from
\eqref{eq:HR-half-BPS-basis},
\begin{equation}\label{eq:fully-BPS-right-functional}
 \begin{aligned}
 q^{1/2}H_R|\omega[c]\rangle
 &=\sum_{m,n\geq0}\mathcal F_R[c]_{m,n}|S_{m,n}\rangle ,\\
 \mathcal F_R[c]_{m,n}
 &=(1-q^{2n+2})c_{m,n+1}+\rho q^{2n}(1-q^{2m+2})c_{m+1,n}\\
 &\quad+q^{1/2}c_{m,n-1}+q^{1/4}c_+c_{m,n}.
 \end{aligned}
\end{equation}
Evaluating \eqref{eq:right-recursion-a-half-BPS} at
$\cos\theta=x_{j,+}$ gives
\begin{equation}\label{eq:fully-BPS-right-residual}
 \mathcal F_R[c]_{m,n}
 =\frac{q^{(m+n+1)/4}}{w_m w_n}
 \big[a_{m,n+1}+(1-q^{2n})a_{m,n-1}
 +\rho q^{2n}a_{m+1,n}-2x_{j,+}a_{m,n}\big]=0 .
\end{equation}
Hence $\bar Q_R|\Phi_{\Delta,j}\rangle=0$, completing the
four BPS equations \eqref{eq:full-BPS}.

One can also start from the other left half-BPS branch.
Charge conjugation exchanges $x_{j,-}$ and $x_{j,+}$, so the
corresponding formal continuation is
\begin{equation}\label{eq:fully-BPS-positive}
 \left.|\Phi_+^{(L)}(\theta)\rangle\right|_{\cos\theta=x_{j,-}}
 =\bar Q_L\bar Q_R\sum_{m,n\geq0}
 \frac{q^{(m+n)/4}}{w_m w_n}
 Q_{m,n}(x_{j,+},x_{j,-};q^2,\rho)|S^+_{m,n}\rangle .
\end{equation}
Here the barred equations follow from nilpotency and the
unbarred equations from the charge-conjugate recurrences.
By Section~\ref{ssec:bps-matter}, the two continuations must
be proportional. Only the $m=n=0$ seed contributes to the overlap
with $|V\rangle$, giving $-C_\Delta$ for $XX$ and $+C_\Delta$
for $OO$ by \eqref{eq:OXL-2} and \eqref{eq:OXR-2}. Thus, with
the phase fixed by \eqref{eq:fully-BPS-negative},
\[
 \left.|\Phi_+^{(L)}(\theta)\rangle\right|_{\cos\theta=x_{j,-}}
 =-|\Phi_{\Delta,j}\rangle .
\]

The distinction between a formal seed and a physical state
matters when we compute the norm. If we could move the
supercharges from the bra to the ket, we would find
\[
 \|\Phi_{\Delta,j}\|^2
 =\langle\omega_{\Delta,j}|\bar Q_R\bar Q_L|\Phi_{\Delta,j}\rangle=0 .
\]
The seed $|\omega_{\Delta,j}\rangle$ is nonnormalizable, so this
step is invalid. In Section~\ref{sec:one-matter-overlaps} we
compute each contribution at fixed chord number and sum up to
a cutoff. The boundary term survives as we remove the cutoff
and gives the nonzero squared norm in \eqref{eq:overlap-full-bps}.

\section{Details on the BPS Spectrum} \label{app:qfunc}

We fix a one-particle sector $\mathcal H_{\Delta,j}$ with arbitrary
matter weight $\Delta>0$ and charge $j$ in the BPS window $|j|<1$.
We construct the orthonormal basis \eqref{eq:mn-state-def} and
prove the factorization \eqref{eq:factorization} of the seed
wavefunction in this basis. We then
evaluate the boundary term in the fully BPS norm and derive the
half-BPS overlap at fixed chord number.

\subsection{Orthogonality relations}

We prove that the states defined in \eqref{eq:mn-state-def} form an orthonormal basis for the span of the seed states in $\mathcal{H}_{\Delta,j}$. To make the inner product easier to analyze, identify the rescaled seed states with monomials in two variables:
\begin{equation} \label{eq:map2poly}
  \frac{q^{\frac{m+n}{4}}}{\sqrt{C_{\Delta}}}|S_{m,n}\ra \longleftrightarrow z^{m}w^{n},
\end{equation}
Equip the polynomial space with the inner product induced by this identification:
\begin{equation}
  \la z^{m_{1}}w^{n_{1}}|z^{m_{2}}w^{n_{2}}\ra=\frac{q^{\frac{m_{1}+n_{1}}{2}}}{C_{\Delta}}\la S_{m_{1},n_{1}}|S_{m_{2},n_{2}}\ra,
\end{equation}
This prescription extends sesquilinearly to finite linear combinations. States of different total chord number are orthogonal, so polynomials of different total degree are also orthogonal. The polynomial representation turns the action of the physical raising and lowering operators into simple algebraic operations. In particular, $X^\dagger_L O^\dagger_L$ takes $|S_{m,n}\rangle$ to $|S_{m+1,n}\rangle$, while its adjoint is $O_L X_L$. After accounting for the normalization in \eqref{eq:map2poly}, their adjoint relation implies that multiplication by $z$ has as its adjoint the $q$-difference operator $\mathcal{D}$. Thus, for any two polynomials $p_{1,2}(z,w)$,
\begin{equation}
\langle zp_{1}|p_{2}\ra=\la p_{1}|\mathcal{D}p_{2}\ra,
\end{equation}
where 
\begin{equation} \label{eq:mD-def}
  \left(\mathcal{D}p\right)(z,w)=\frac{p(z,w)-p(q^2 z,w)}{z}+\rho\frac{p(q^{2}z,w)-p(q^{2}z,q^{2}w)}{w}, \quad \rho \equiv q^{2\Delta+1}.
\end{equation}
We construct an orthogonal basis by first finding homogeneous polynomials annihilated by $\mathcal{D}$. For a homogeneous polynomial $p(z,w)$ of degree $k$, \eqref{eq:mD-def} gives
\begin{equation}
  \mathcal{D}(zp)=(1-q^{2})p+q^{2}z\mathcal{D}p,\quad\mathcal{D}(wp)=w\mathcal{D}p+\rho q^{2k}(1-q^{2})p.
\end{equation}
If $\mathcal{D}p=0$, these two identities imply
\begin{equation}
  \mathcal{D}[(w-\rho q^{2k}z)p]=0,
\end{equation}
Thus multiplication by $(w-\rho q^{2k} z)$ takes a degree-$k$ polynomial in $\mathrm{ker}(\mathcal{D})$ to one of degree $k+1$ in the same kernel. Starting from the constant polynomial, this construction yields the sequence of homogeneous polynomials
\begin{equation} \label{eq:phin-def}
  \phi_{n}=\prod^{n-1}_{k=0}\left(w-\rho q^{2k}z\right)=\sum^{n}_{\ell=0}\binom{n}{\ell}_{q^{2}}(-\rho)^{n-\ell}q^{(n-\ell)(n-\ell-1)}z^{n-\ell}w^{\ell}.
\end{equation} 
The polynomials $z^m\phi_n$ with $m,n\geq0$ form an orthogonal basis. To see completeness, note from \eqref{eq:phin-def} that the coefficient of $w^n$ in $\phi_n$ is one, while every other term has lower degree in $w$. At each fixed total degree, the change of basis from monomials is therefore triangular with unit diagonal. To prove orthogonality, first note that the overlap vanishes unless $m_1+n_1 = m_2+n_2$. If $m_1>m_2$, transferring each factor of $z$ from the bra to the ket replaces it by $\mathcal{D}$ and gives
\begin{equation}
  \langle z^{m_{1}}\phi_{n_{1}}|z^{m_{2}}\phi_{n_{2}}\ra  = \la\phi_{n_{1}}|\mathcal{D}^{m_{1}}(z^{m_{2}}\phi_{n_{2}})\ra = 0,
\end{equation}
The vanishing follows from $\mathcal{D}(z^{m}\phi_{n})=(1-q^{2m})z^{m-1}\phi_{n}$: after $m_2$ applications, the ket is proportional to $\phi_{n_2}$, which is annihilated by the next application. The case $m_1<m_2$ follows by Hermitian conjugation. When $m_1=m_2$, equality of total degrees also requires $n_1=n_2$. Hence
\begin{equation}
  \langle z^{m_{1}}\phi_{n_{1}}|z^{m_{2}}\phi_{n_{2}}\ra=\delta_{m_{1}m_{2}}\delta_{n_{1}n_{2}}\|z^{m_{1}}\phi_{n_{1}}\|^{2}.
\end{equation}
To determine the norms, first observe that repeated use of the adjoint relation gives
\begin{equation}
  \left\langle z^{k}w^{n-k} | w^{n}\right\rangle =\left\langle w^{n-k} | \mathcal{D}^{k}w^{n}\right\rangle =\rho^{k}\left(q^{2};q^{2}\right)_{n},
\end{equation}
The leading term of $\phi_n$ is $w^n$, and the difference is divisible by $z$. Since $\mathcal{D}$ annihilates $\phi_n$, this difference is orthogonal to $\phi_n$. The squared norm of $\phi_n$ can therefore be computed by pairing $\phi_n$ with $w^n$. Substituting the expansion \eqref{eq:phin-def} into the preceding identity and applying the finite $q$-binomial theorem gives the norm of $\phi_n$. Repeatedly transferring the remaining factors of $z$ to the ket then yields
\begin{equation}
  \|z^{m}\phi_{n}\|^{2}=\left(q^{2};q^{2}\right)_{m}\left(q^{4\Delta+2},q^{2};q^{2}\right)_{n}.
\end{equation}
Normalizing with this result gives the orthonormal states
\begin{equation} \label{eq:map2poly2}
  |m,n\ra\longleftrightarrow\frac{z^{m}\phi_{n}(z,w)}{\sqrt{\left(q^{2};q^{2}\right)_{m}\left(q^{4\Delta+2},q^{2};q^{2}\right)_{n}}},
\end{equation}
Finally, expand $z^m \phi_n (z,w)$ using \eqref{eq:phin-def} and apply \eqref{eq:map2poly} to return to the seed states $|S_{m,n}\rangle$. This gives
\begin{equation}
|m,n\rangle=\frac{q^{(m+n)/4}}{\sqrt{C_{\Delta}\left(q^{2};q^{2}\right)_{m}\left(q^{2},q^{4\Delta+2};q^2\right)_{n}}}\sum^{n}_{\ell=0}\binom{n}{\ell}_{q^{2}}(-q^{2\Delta+1})^{n-\ell}q^{(n-\ell)(n-\ell-1)}\left|S_{m+n-\ell,\ell}\right\rangle .
\end{equation}
This reproduces \eqref{eq:mn-state-def} and establishes the claimed orthonormality.

\subsection{Factorization of physical states}

We next prove \eqref{eq:factorization} by showing that the physical state $\omega^{(L)}_-$ is the image under $U$ of a factorized state in $\mathcal{H}_{\rm aux}$. Since the polynomial representation respects the decomposition by chord number, it suffices to establish the following identity in each sector:
\begin{equation} \label{eq:to-prove-factor}
  q^{N/4}\sum^{N}_{k=0}\frac{Q_{N-k,k}}{\left(q^{2};q^{2}\right)_{N-k}(q^{2};q^{2})_{k}}\left|S_{N-k,k}\right\rangle =\sqrt{C_{\Delta}}\sum^{N}_{n=0}\alpha^{-}_{N-n}p_{n}(\theta)|N-n,n\rangle,
\end{equation}
Here we write $Q_{m,n}=Q_{m,n}(x,y;q^2,\rho)$, with $x=x_{j,-}, y=\cos\theta $. Applying the polynomial representations \eqref{eq:map2poly} and \eqref{eq:map2poly2} to the two sides of \eqref{eq:to-prove-factor} reduces the claim to the polynomial identity
\begin{equation} \label{eq:to-prove-factor2}
\sum^{N}_{k=0}\frac{Q_{N-k,k}}{\left(q^{2};q^{2}\right)_{N-k}(q^{2};q^{2})_{k}}z^{N-k}w^{k}=\sum_{\substack{m+n=N \\ m, n \geq 0}} \frac{\alpha^{-}_{m}p_{n}(\theta)}{\sqrt{(q^2;q^2)_m (q^2,\rho^2;q^2)_n}}z^{m}\phi_{n}.
\end{equation}
To compare the two sides, we expand each monomial in the orthogonal basis constructed above. The defining recurrence for $\phi_n$
\begin{equation}
w\phi_{n}=\phi_{n+1}+\rho q^{2n}z\phi_{n},
\end{equation}
gives, by induction, the expansion
\begin{equation} \label{eq:wk2phi}
  w^{k}=\sum^{k}_{n=0}\binom{k}{n}_{q^{2}}(\rho z)^{k-n}\phi_{n}.
\end{equation}
Substituting \eqref{eq:wk2phi} into the left-hand side of \eqref{eq:to-prove-factor2} and collecting terms gives
\begin{equation}
  \sum_{m+n=N}\frac{K_{m,n}}{\left(q^{2};q^{2}\right)_{m}\left(q^{2};q^{2}\right)_{n}}z^{m}\phi_{n},\quad K_{m,n}\equiv \sum^{m}_{\ell=0}\binom{m}{\ell}_{q^{2}}\rho^{\ell}Q_{m-\ell,n+\ell}.
\end{equation}
It remains to determine $K_{m,n}$. The $q$-binomial identities and the recurrence \eqref{eq:Q-recursion} imply that, for each fixed $n$, these coefficients satisfy
\begin{equation}
  2xK_{m,n}=K_{m+1,n}+\left(1-q^{2m}\right)K_{m-1,n},
\end{equation}
This is the recurrence relation for the $q$-Hermite polynomials. The initial values $K_{0,n}=Q_{0,n}$ and $K_{1,n}=2xQ_{0,n}$ therefore determine $K_{m,n}$ uniquely as a multiple of $H_m(x;q^2)$:
\begin{equation}
  K_{m,n}=H_{m}(x;q^{2})Q_{0,n}= \sqrt{\frac{(q^2;q^2)_m (q^2;q^2)_n}{(\rho^2;q^2)_n}} \alpha^-_m p_n (\theta).
\end{equation}
The second equality follows from the reduction of the bivariate kernel $Q_{0,n}$ to the Al-Salam--Chihara polynomial $P_n$, namely $P_{n}=(\rho^{2};q^{2})_{n}Q_{0,n}$~\cite{Berkooz:2018jqr}, together with the normalizations in \eqref{eq:alpha-def} and \eqref{eq:pn-def}. Substituting this expression for $K_{m,n}$ into the polynomial expansion establishes \eqref{eq:to-prove-factor2}, and hence \eqref{eq:to-prove-factor}. Summing over $N$ then yields \eqref{eq:factorization}.

\subsection{The right boundary term for the fully BPS norm}
\label{app:full-bps-right-sum}

The fully BPS norm in \eqref{eq:Norm-result-1} depends on the sum of
the right-sector weights. We first evaluate the partial sum
\[
 S_M^{(R)}(j)=\sum_{n=0}^M w_n^{(R)}(\alpha^+,\alpha^+)
\]
at fixed charge \(j\). Here \(\alpha_n^+(j)\) is the coefficient
\(p_n(\theta)\) in \eqref{eq:pn-def} evaluated at \(\cos\theta=x_{j,+}\),
with \(\alpha_{-1}^+=0\) and \(\alpha_0^+=1\). Suppressing \(j\) in
the coefficients for now, the right Gram matrix \eqref{eq:G-expression} gives
\begin{equation}
 \begin{aligned}
 q^{1/4}w_n^{(R)}(\alpha^+,\alpha^+)
 &= (1-q^{2\Delta+2n})
    \left[q^{-(1+j)/2}(\alpha_{n-1}^+)^2
         +q^{(1+j)/2}(\alpha_n^+)^2\right]
    +2r_n\alpha_{n-1}^+\alpha_n^+ .
 \end{aligned}
\end{equation}
The right zero-energy condition \(\mathfrak h_R\alpha^+=0\) gives the recurrence
\begin{equation}
 r_{n+1}\alpha_{n+1}^+ + r_n\alpha_{n-1}^+
 +\bigl(c_+-c_-q^{2\Delta+1+2n}\bigr)\alpha_n^+=0 .
\end{equation}
Multiplying by \(\alpha_n^+\) and summing over \(0\le n<M\)
cancels the interior terms in the Gram sum. The upper endpoint gives
\begin{equation}\label{eq:full-bps-right-edge}
 S_M^{(R)}(j)=q^{-1/4}\alpha_M^+
 \left[q^{(1+j)/2}(1-q^{2\Delta+2M})\alpha_M^+
       +r_M\alpha_{M-1}^+\right].
\end{equation}
At \(M=0\), this reduces to the lowest right-sector weight
\(q^{j/2+1/4}(1-q^{2\Delta})\).

To express the endpoint term in terms of the charges \(j\) and \(-j\),
let
\[
 P_n^{(j)}=\sqrt{(q^{4\Delta+2},q^2;q^2)_n}\,\alpha_n^+(j) .
\]
At \(\cos\theta=x_{j,+}\), the Al-Salam--Chihara generating function
\cite{koekoek1996askeyscheme} takes the form
\begin{equation}\label{eq:full-bps-asc-generating}
 F_j(z)=\sum_{n=0}^{\infty}\frac{P_n^{(j)}}{(q^2;q^2)_n}z^n
 =\frac{(-q^{2\Delta+(1+j)/2}z,-q^{2\Delta+(3-j)/2}z;q^2)_\infty}
       {(-q^{(1+j)/2}z,-q^{-(1+j)/2}z;q^2)_\infty}.
\end{equation}
Comparing the products for \(F_j(z)\), \(F_j(q^2z)\), and \(F_{-j}(qz)\)
and cancelling their common factors gives
\begin{equation*}
 (1+q^{-(1+j)/2}z)F_j(z)
 -q^{2\Delta}(1+q^{2\Delta+(3-j)/2}z)F_j(q^2z)
 =(1-q^{2\Delta})F_{-j}(qz).
\end{equation*}
Equating the coefficients of \(z^n\) and restoring the polynomial
normalization gives
\begin{equation}
 (1-q^{2\Delta+2n})\alpha_n^+(j)
 +q^{-(1+j)/2}r_n\alpha_{n-1}^+(j)
 =(1-q^{2\Delta})q^n\alpha_n^+(-j).
\end{equation}
At \(n=M\), the left-hand side is the bracket in
\eqref{eq:full-bps-right-edge} divided by \(q^{(1+j)/2}\).
Thus at every cutoff,
\begin{equation}\label{eq:full-bps-right-boundary}
 S_M^{(R)}(j)=q^{j/2+1/4}(1-q^{2\Delta})q^M
              \alpha_M^+(j)\alpha_M^+(-j).
\end{equation}

For \(|j|<1\) and \(\Delta>0\), the pole of \(F_j(z)\) nearest the
origin is the simple pole at \(z=-q^{(1+j)/2}\). Subtracting its
contribution leaves a function analytic in a larger disk, so this pole
determines the leading large-\(M\) coefficient. Evaluating
\((1+q^{-(1+j)/2}z)F_j(z)\) at the pole and taking
\((q^2;q^2)_M\to(q^2;q^2)_\infty\) yields
\begin{equation}
 \lim_{M\to\infty}(-q^{(1+j)/2})^M P_M^{(j)}
 =\frac{(q^{2\Delta+1+j},q^{2\Delta+2};q^2)_\infty}
       {(q^{1+j};q^2)_\infty}.
\end{equation}
The corresponding pole for \(F_{-j}\) is at \(z=-q^{(1-j)/2}\).
The two pole locations have product \(q\), so the leading powers in
\(P_M^{(j)}P_M^{(-j)}\) cancel the factor \(q^M\) in
\eqref{eq:full-bps-right-boundary}. Including the normalizations of
both polynomials gives
\begin{equation}
 \begin{aligned}
 \lim_{M\to\infty}S_M^{(R)}(j)
 &=\frac{q^{j/2+1/4}(1-q^{2\Delta})}{(q^2,q^{4\Delta+2};q^2)_\infty}
   \prod_{\sigma=\pm1}
   \frac{(q^{2\Delta+1+\sigma j},q^{2\Delta+2};q^2)_\infty}
        {(q^{1+\sigma j};q^2)_\infty}\\
 &=B_{-j}\,
   \frac{(q^{2\Delta},q^{2\Delta+2},q^{2\Delta+1\pm j};q^2)_\infty}
        {(q^{4\Delta+2};q^2)_\infty}.
 \end{aligned}
\end{equation}
The second line uses
\((1-q^{2\Delta})(q^{2\Delta+2};q^2)_\infty=(q^{2\Delta};q^2)_\infty\).
Multiplying by the left-sector factor \(C_{\Delta} B_j\) in
\eqref{eq:Norm-result-1} recovers the norm in \eqref{eq:overlap-full-bps}.
Orthogonality of distinct charge sectors supplies the Kronecker delta in
that overlap.

\subsection{Proof of \eqref{eq:factorized-innerproduct}} \label{app:half-bps-right-sum}

We next prove \eqref{eq:factorized-innerproduct}, which expresses the overlap of the states $\Phi^{L}_- (\theta)$ in each fixed chord number sector in terms of an auxiliary Hilbert space inner product. Define the number projector $\widetilde{\Pi}_{2N}$ on the bosonic subspace of $\mathcal{H}_{\rm aux}$\footnote{Let $(-1)^F = (-1)^{F_L + F_R}$ be the total fermion parity operator on $\aux$. The bosonic subspace is its positive eigenspace and includes both the bosonic--bosonic and fermionic--fermionic sectors.} by
\begin{equation}
  \widetilde{\Pi}_{2N}|m,n)=\delta_{m+n+1,N}|m,n),\quad \widetilde{\Pi}_{2N}|m,\sigma_{1},n,\sigma_{2})=\delta_{m+n,N}|m,\sigma_{1},n,\sigma_{2}),\quad\sigma_{1,2}\in\{+,-\}.
\end{equation}
The $+1$ shift in the first relation accounts for the $2(m+n)+2$ chords carried by the physical state $|m,n\rangle$. Thus the physical and auxiliary projectors are intertwined by $U$:
\begin{equation}
   \Pi_{2N} U = U \widetilde{\Pi}_{2N }, \quad N=0,1,2\dots. 
\end{equation}
In terms of the one-sided projectors $\pi^{s}_n$ defined in \eqref{eq:pi-def}, the auxiliary projector can be written as
\begin{equation}
\widetilde{\Pi}_{2 N}=\sum_{\substack{m,n \in \frac{1}{2} \mathbb{Z}_{\geq0} \\ m+n=N}} \pi_m^{(L)} \otimes \pi_n^{(R)} .
\end{equation}
Introduce the operators
\begin{equation}
  A=Q_{L}Q_{R}, \quad \widetilde{A}=\mq_{L}\mq_{R}+q^{\Delta+\frac{1}{2}+\hat{n}_{R}}\widetilde{H}_{L},
\end{equation}
and consider the following identity on the bosonic--bosonic sector:
\begin{equation} \label{eq:to-prove-AA}
  U^{\da}A^{\da}\Pi_{2N}AU|_{\mathcal{H}^{B}_{L}\otimes\mathcal{H}^{B}_{R}}=\widetilde{A}^{\da}\widetilde{\Pi}_{2N}\widetilde{A}|_{\mathcal{H}^{B}_{L}\otimes\mathcal{H}^{B}_{R}}, \quad N=0,1,2,\dots 
\end{equation}
We first derive the overlap formula assuming \eqref{eq:to-prove-AA}, and then prove this operator identity below. Using the factorization \eqref{eq:factorization}, we obtain
\begin{equation} \label{eq:innerproduct-relation}
  \begin{split}
    & \langle\Pi_{2N}\Phi^{(L)}_{-}(\theta)|\Pi_{2N}\Phi^{(L)}_{-}(\varphi)\ra	=\langle\omega^{(L)}_{-}(\theta)|A^{\da}\Pi_{2N}A|\omega^{(L)}_{-}(\varphi)\ra \\ 
	& =C_{\Delta}(\alpha_{-},\theta|\widetilde{A}^{\da}\widetilde{\Pi}_{2N}\widetilde{A}|\alpha_{-},\varphi)
  \end{split}
\end{equation}
Since $\widetilde{H}_L$ annihilates $|\alpha^-)_L$, the second term in $\widetilde{A}$ does not contribute:
\begin{equation}\label{eq:Atilde-action}
  \tilde{A}|\alpha_{-},\varphi)=\mq_{L}\mq_{R}|\alpha_{-},\varphi),
\end{equation}
Substituting \eqref{eq:Atilde-action} and its Hermitian conjugate into \eqref{eq:innerproduct-relation}, resolving the auxiliary projector into one-sided projectors, and using the definition \eqref{eq:w-def} gives
\begin{equation}
  \langle\Pi_{2N}\Phi^{(L)}_{-}(\theta)|\Pi_{2N}\Phi^{(L)}_{-}(\varphi)\ra=C_{\Delta}\sum_{\substack{m+n=N\\m,n\geq0}}w^{(L)}_{m}\left(\alpha^{-},\alpha^{-}\right)w^{(R)}_{n}(\theta,\varphi).
\end{equation}
This is the factorized form of the overlap required for \eqref{eq:factorized-innerproduct}.

\paragraph{Proof of \eqref{eq:to-prove-AA}} First omit the number projector. Using supersymmetry and the Hamiltonian intertwining relations, we obtain
\begin{equation} \label{eq:AA-relation-1}
  \begin{split}
      U^{\da}A^{\da}AU	|_{\mathcal{H}^{B}_{L}\otimes\mathcal{H}^{B}_{R}} & =U^{\da}\{Q_{L},\overline{Q}_{L}\}\{Q_{R},\overline{Q}_{R}\}U=U^{\da}H_{L}H_{R}U\\ 
	& =\widetilde{H}_{L}\widetilde{H}_{R}=\widetilde{A}^{\da}\widetilde{A}|_{\mathcal{H}^{B}_{L}\otimes\mathcal{H}^{B}_{R}},
  \end{split}
\end{equation}
Here all operator equalities are understood on the bosonic--bosonic sector. The remaining task is to establish the corresponding identity with a projector onto each intermediate chord number sector. For this purpose, decompose $A$ and $\widetilde{A}$ into components that raise half the total chord number by one, preserve it, or lower it by one:
\begin{equation}
  \ensuremath{A=A_{+}+A_{0}+A_{-}},\quad\ensuremath{\widetilde{A}=\widetilde{A}_{+}+\widetilde{A}_{0}+\widetilde{A}_{-}}.
\end{equation}
Since $U$ preserves chord number, each component has a definite number shift on both sides. It therefore suffices to establish, on the same bosonic--bosonic sector, the component identities
\begin{equation} \label{eq:AA-relation2}
  U^\dagger A^{\da}_{i}A_{j} U = \widetilde{A}^{\da}_{i}\widetilde{A}_{j},\quad i,j\in\{+,0,-\}.
\end{equation}
Hermitian conjugation exchanges the indices $i$ and $j$, so it suffices to check the following six pairs:
\begin{equation}
 (i,j)\in\{\underbrace{(+,+),\,(0,0),\,(-,-)}_{\text{number preserving}},\, \underbrace{(+,0),\,(0,-)}_{\text{number decreasing by } 1},\,\underbrace{(+,-)}_{\text{number decreasing by } 2}\},
\end{equation}
The remaining three identities follow by taking Hermitian conjugates. The six pairs above fall into three groups according to their net number shift. For states $|u), |v)$ of definite number in $\mathcal{H}_{L}^B \otimes \mathcal{H}_R^B$, the corresponding matrix elements can be nonzero only when the number of $u$ equals that of $v$, is one less, or is two less, respectively. Thus the three groups occupy distinct blocks in the number basis. Restricting \eqref{eq:AA-relation-1} to each block equates the sums of the terms within that group. The last group contains only one term, so it immediately gives $U^\dagger A^{\dagger}_{+}A_- U = \widetilde{A}_+^\dagger \widetilde{A}_-$. In the number-preserving group, checking two identities determines the third; in the group that decreases number by one, checking either identity determines the other. We therefore need only verify the following three pairs:
\begin{equation} \label{eq:ij-reduced-set}
  (i,j)\in\{(+,+),\,(-,-),\,(+,0)\}.
\end{equation}
These three identities can be checked directly from the operator definitions. The components of $A$ are
\begin{equation}
  \ensuremath{A_{+}=O^{\dagger}_{L}O^{\dagger}_{R},\quad A_{-}=X_{L}X_{R},\quad A_{0}=\left(q^{j/2-1/4}O^{\dagger}_{L}X_{R}+q^{-j/2+1/4}X_{L}O^{\dagger}_{R}\right)}.
\end{equation}
On a bosonic seed with \(m+n=M\) their products give
\begin{equation} \label{eq:AA-relations-proved1}
\ensuremath{\begin{aligned}U^\dagger A^{\dagger}_{+}A_{+}U\widetilde{\Pi}_{2M+2} & =q^{-3/2}\left(1-q^{2\Delta+2M+4}\right)\widetilde{\Pi}_{2M+2},\\
U^\dagger A^{\dagger}_{-}A_{-}U\widetilde{\Pi}_{2M+2} & =q^{1/2}\left(1-q^{2\Delta+2M}\right)\widetilde{\Pi}_{2M+2},\\
U^\dagger A^{\dagger}_{+}A_{0}U & =q^{\frac{j}{2}-\frac{3}{4}}\left(\widetilde{H}_{R}\right)_{-}+q^{-\frac{j}{2}-\frac{3}{4}}\left(\widetilde{H}_{L}\right)_{-},
\end{aligned}
}
\end{equation}
where $(\cdot)_-$ denotes the component that decreases half the total chord number by one. For comparison, consider the auxiliary subspace $\widetilde{\Pi}_{2M+2} \left(\mathcal{H}_L^B \otimes \mathcal{H}_R^B\right)$. Evaluating the diagonal products on its basis states $|m,n)$ and computing the mixed product from the definition of $\widetilde{A}$ gives
\begin{equation} \label{eq:AA-relations-proved2}
  \begin{split}
    \widetilde{A}^{\da}_{+}\widetilde{A}_{+}|m,n) &	=\left[q^{-\frac{3}{2}}\left(1-q^{2\Delta+2n+2}\right)+q^{2\Delta+\frac{1}{2}+2n}\left(1-q^{2m+2}\right)\right]|m,n) , \\
    & =q^{-\frac{3}{2}}(1-q^{2\Delta+2M+4})|m,n), \\
      \widetilde{A}^{\da}_{-}\widetilde{A}_{-}|m,n)	& =\left[q^{\frac{1}{2}}(1-q^{2\Delta+2n})+q^{2\Delta+\frac{1}{2}+2n}(1-q^{2m})\right]|m,n) \\
	& =q^{\frac{1}{2}}(1-q^{2\Delta+2M})|m,n), \\
\widetilde{A}^{\da}_{+}\widetilde{A}_{0} & =q^{\frac{j}{2}-\frac{3}{4}}\mathfrak{h}_{R,-}+q^{-\frac{j}{2}-\frac{3}{4}}\left(1-q^{2\Delta+2\hat{n}_{R}+2}\right)h_{L,-} \\
 & +q^{2\Delta+\frac{5}{4}}\left(q^{-\frac{j}{2}}+q^{\frac{j}{2}-1}\right)q^{2\hat{n}_{R}}h_{L,-}   \\
 & =q^{\frac{j}{2}-\frac{3}{4}}\left(\widetilde{H}_{R}\right)_{-}+q^{-\frac{j}{2}-\frac{3}{4}}\left(\widetilde{H}_{L}\right)_{-}.
  \end{split}
\end{equation}
To complete the proof, one compares \eqref{eq:AA-relations-proved1} with \eqref{eq:AA-relations-proved2} for the three pairs in \eqref{eq:ij-reduced-set}. Equality of these expressions establishes the corresponding cases of \eqref{eq:AA-relation2}; the number-block decomposition and Hermitian conjugation then give the remaining cases, yielding \eqref{eq:to-prove-AA}.

\section{Derivations of crossed four-point functions}
\label{app:crossed-derivations}

We derive the crossed four-point functions of Section~\ref{sec:correlators}.
For the fully BPS correlator \eqref{eq:full-bps-crossed-six-j} and
the half-BPS correlators $\mathcal F^{(LL)}_{j,ss}$ and
$\mathcal F^{(LR)}_{j,s\bar s}$, the two seeds have the same
orientation. We can therefore evaluate the matrix element of
$q^{\Delta_W\widehat N}$ directly in the auxiliary inner product
at fixed chord number. For $\mathcal F^{(LR)}_{j,ss}$ and
$\mathcal F^{(LL)}_{j,s\bar s}$, the seeds have opposite orientations.
In Appendix~\ref{app:cr4pt-lr-equal} we use the supercharge algebra
to reduce these overlaps to a common seed basis.

\subsection{Deriving \texorpdfstring{$\mathcal{F}_j(\Delta_V,\Delta_W)$}{F (fully BPS)}}
\label{app:full-bps-cr4pt}

In the \(2N\)-chord sector, the insertion in \eqref{eq:full-BPS-cr4pt}
acts by multiplication by \(q^{2\Delta_W N}\). Since \(N=m+n\), the
weight factors between the left and right auxiliary spaces. Applying the
sector decomposition used in \eqref{eq:Norm-result-1} gives
\begin{equation}
 \mathcal F_j(\Delta_V,\Delta_W)
 = C_{\Delta_V}
 \left[\sum_{m\ge0}q^{2\Delta_W m}w_m^{(L)}(\alpha^-,\alpha^-)\right]
 \left[\sum_{n\ge0}q^{2\Delta_W n}w_n^{(R)}(\alpha^+,\alpha^+)\right].
 \label{eq:full-bps-crossed-convolution}
\end{equation}
For \(\Delta_V>0\) and \(|j|<1\), the unweighted sums are finite, and
their terms are nonnegative. The factorization therefore holds for
all \(\Delta_W\ge0\).

For \(\Delta_W>0\), summation by parts replaces each weight by its
partial sum and supplies a factor \(1-q^{2\Delta_W}\). On the left, the partial norm is
\(q^{1/4-j/2}\) times the boundary term in
\eqref{eq:zero-BPS-finite-cutoff-norm}. The continuous \(q\)-Hermite Poisson kernel
\cite[Eq.~(C.37)]{Boruch:2023bte} and \eqref{eq:bps-2pt-final} then give \(q^{1/4-j/2}G_{\Delta_W,j}\)
for the first bracket. On the right, the finite-cutoff identity
\eqref{eq:full-bps-right-boundary} gives
\begin{equation}
 \begin{aligned}
 \mathcal F_j(\Delta_V,\Delta_W)
 &= C_{\Delta_V} q^{1/2}(1-q^{2\Delta_V})(1-q^{2\Delta_W})G_{\Delta_W,j}\\
 &\quad{}\times\sum_{n\ge0}q^{(2\Delta_W+1)n}
                  \alpha_n^+(j)\alpha_n^+(-j).
 \end{aligned}
 \label{eq:full-bps-crossed-kernel}
\end{equation}
The right partial norms are bounded, so
\(q^n\alpha_n^+(j)\alpha_n^+(-j)\) is bounded by
\eqref{eq:full-bps-right-boundary}. This ensures absolute convergence
of the bilinear series at the BPS angles.

To evaluate the series, use the normalized Al-Salam--Chihara
polynomials in \eqref{eq:pn-def}. For \(\alpha_n^+(j)\), the
polynomial is evaluated at \(\cos\chi_+\) with parameters
\(q^{2\Delta_V+1}e^{\pm i\chi_-}\). Charge reflection interchanges the
roles of \(\chi_+\) and \(\chi_-\) in \(\alpha_n^+(-j)\).
With the vertex normalization in \eqref{eq:continuum-vertex}, the
bilinear kernel of Ref.~\cite{xu2024chord} then gives
\begin{equation}
 \sum_{n\ge0}q^{(2\Delta_W+1)n}\alpha_n^+(j)\alpha_n^+(-j)
 =\frac{1}{\gamma_{\Delta_V+\frac12}(\chi_-,\chi_+)^2}
 \left\{\begin{matrix}
 \Delta_V+\tfrac12 & \chi_- & \chi_+\\
 \Delta_W+\tfrac12 & \chi_- & \chi_+
 \end{matrix}\right\}_{q^2}.
 \label{eq:full-bps-crossed-racah}
\end{equation}
Here the symmetry of \(\gamma_u\) in its two angles cancels the two
vertices of dimension \(\Delta_W+\tfrac12\) in the bilinear kernel.
Finally, the two contractions in the seed norm
\(C_{\Delta_V}=\langle S_{0,0}|S_{0,0}\rangle\) contribute \(q^{1/2}\)
and \(-q^{1/2}q^{2\Delta_V}\), respectively, by \eqref{eq:OXL-2} and
\eqref{eq:OXR-2}. Substituting this normalization, \eqref{eq:bps-2pt-final}, and the bilinear kernel in \eqref{eq:full-bps-crossed-kernel}
yields \eqref{eq:full-bps-crossed-six-j}.

Both limits quoted in the main text follow directly from
\eqref{eq:full-bps-crossed-convolution}. As \(\Delta_W\to0^+\),
the weights increase to one, and the two sums reproduce the norm
\eqref{eq:overlap-full-bps}. As \(\Delta_W\to\infty\), only \(m=n=0\)
survives. The two Gram weights in \eqref{eq:G-expression} then give
\(C_{\Delta_V} q^{1/2}(1-q^{2\Delta_V})=q(1-q^{2\Delta_V})^2\).

\subsection{Deriving \texorpdfstring{$\mathcal{F}^{(LL)}_{j,ss}(\Delta_V,\Delta_W|\theta,\varphi)$}{F (LL, equal branches)}}
\label{app:cr4pt-ll}

We derive \eqref{eq:cr4pt-half-bps-result} for $s=-1$.
Both states in \eqref{eq:cr4pt-half-def} are then left half-BPS
descendants of $XX$ seeds. In \eqref{eq:factorized-innerproduct}
the insertion weights each partition $m+n=k$ of the chord level
by $q^{2\Delta_W(m+n)}$. The sum over $k$
therefore factorizes. The left boundary is
BPS on both sides of the $W$ chord, so its contribution is the same
as in the fully BPS calculation \eqref{eq:full-bps-crossed-convolution}.
We are left with
\begin{equation}\label{eq:cr4pt-half-factorized}
 \mathcal F^{(LL)}_{j,--}
 =C_{\Delta_V} q^{1/4-j/2}G_{\Delta_W,j}
 \sum_{n\ge0}q^{2\Delta_W n}w_n^{(R)}(\theta,\varphi).
\end{equation}
To evaluate the right sum, we use the polynomials $p_n$ of
\eqref{eq:pn-def} and introduce
\begin{equation}
 \mathcal R_u=\sum_{n\ge0}q^{2un}p_n(\theta)p_n(\varphi).
\end{equation}
Both diagonal entries of $G_R(n)$ in \eqref{eq:G-expression}
contain $1-q^{2\Delta_V}q^{2n}$. The factor $q^{2n}$ shifts $u$
by one. After reindexing the term proportional to
$p_{n-1}(\theta)p_{n-1}(\varphi)$ in \eqref{eq:w-def}, the
diagonal contribution therefore involves only $\mathcal R_{\Delta_W}$
and $\mathcal R_{\Delta_W+1}$.

The three-term recurrence for the Al-Salam--Chihara polynomials
reduces the off-diagonal contribution to the same two sums,
\begin{equation}
 \begin{aligned}
 &\sum_{n\ge1}q^{2\Delta_W n}r_n
 \big[p_{n-1}(\theta)p_n(\varphi)+p_n(\theta)p_{n-1}(\varphi)\big]\\
 &\qquad=\frac{2q^{2\Delta_W}}{1+q^{2\Delta_W}}
 \big[(\cos\theta+\cos\varphi)\mathcal R_{\Delta_W}
       +q^{2\Delta_V+1}c_-\,\mathcal R_{\Delta_W+1}\big].
 \end{aligned}
\end{equation}
Combining the two contributions in \eqref{eq:cr4pt-half-factorized}
gives
\begin{equation}\label{eq:cr4pt-half-polynomials}
 \begin{aligned}
 \mathcal F^{(LL)}_{j,--}
 &=C_{\Delta_V} q^{-j/2}G_{\Delta_W,j}
 \Big[a_-(\theta,\varphi)\mathcal R_{\Delta_W}\\
 &\hspace{18mm}{}-q^{2\Delta_V+(1+j)/2}
 \frac{1-q^{2\Delta_W}}{1+q^{2\Delta_W}}
 (1-q^{2\Delta_W+1-j})\mathcal R_{\Delta_W+1}\Big].
 \end{aligned}
\end{equation}
Both polynomials in $\mathcal R_u$ have parameters
$q^{2D}e^{\pm i\chi_-}$. The Al-Salam--Chihara bilinear identity
then gives, in our vertex normalization~\cite{xu2024chord},
\begin{equation}\label{eq:half-bps-kernel-expansion}
 \mathcal K^{(LL)}_{--}(D,u)=\gamma_u(\chi_-,\chi_-)^2\,\mathcal R_u .
\end{equation}
Using this identity for $u=\Delta_W$ and $\Delta_W+1$ in
\eqref{eq:cr4pt-half-polynomials}, we simplify the vertex ratios
with \eqref{eq:bps-2pt-final} and \eqref{eq:continuum-vertex}.
This gives \eqref{eq:cr4pt-half-bps-result} for $s=-1$.
Charge conjugation $j\to-j$ gives the $s=+1$ result.

As a check, removing the $W$ chord must restore the half-BPS overlaps
\eqref{eq:overlap-half-bps}. In \eqref{eq:cr4pt-half-polynomials}
the coefficient of $\mathcal R_{\Delta_W+1}$ vanishes as
$\Delta_W\to0^+$, while completeness gives
$\mathcal R_{\Delta_W}\to\delta(\theta-\varphi)/\mu_{\Delta_V,j}(\theta)$.
On the support of the delta function,
$q^{-1/4}a_-(\theta,\theta)\to E_-(\theta)$ and
$q^{-j/2}G_{\Delta_W,j}\to q^{-1/4}B_j$, reproducing the
continuum normalization.

\subsection{Deriving \texorpdfstring{$\mathcal{F}^{(LR)}_{j,ss}(\Delta_V,\Delta_W|\theta,\varphi)$
and $\mathcal{F}^{(LL)}_{j,s\bar s}(\Delta_V,\Delta_W|\theta,\varphi)$}{F (LR, equal branches) and F (LL, opposite branches)}}
\label{app:cr4pt-lr-equal}

We derive the first line of \eqref{eq:cr4pt-lr-result} for $s=-1$.
Writing $A=Q_LQ_R$, $B=\bar Q_L\bar Q_R$ and $z=q^{2\Delta_W}$,
we obtain from \eqref{eq:half-BPS-states} and \eqref{eq:half-BPS-states-right}
\[
 \mathcal F^{(LR)}_{j,--}
 =\langle\omega_-^{(L)}(\theta)|A^\dagger z^{\widehat N/2}B
 |\omega_-^{(R)}(\varphi)\rangle .
\]
Reflection pairs an $XX$ seed on the bra with an $OO$ seed on the
ket. To use the orthonormal basis of \eqref{eq:mn-state-def}, we
first show how the operator between the seeds converts $OO$ to $XX$.

The overall minus sign follows from reversing the order of the
two supercharges on the bra, $A^\dagger=\bar Q_R\bar Q_L=-B$.
Decompose $B=B_-+B_0+B_+$ according to whether it lowers, preserves
or raises $\widehat N/2$. Taking into account the shift $j\to j+1$
by $\bar Q_R$ in \eqref{eq:supercharge-2}, we find $B_-=O_LO_R$
and $B_+=X_L^\dagger X_R^\dagger$. Since $|S^+_{m,n}\rangle$
has $2(M+1)$ open supercharge chords at total level $M=m+n$,
the three terms acquire different powers of $z$,
\begin{equation}\label{eq:cr4pt-lr-levels}
 A^\dagger z^{\widehat N/2}B|S^+_{m,n}\rangle
 =-z^M B(B_-+zB_0+z^2B_+)|S^+_{m,n}\rangle .
\end{equation}

The terms with the lowest and highest powers of $z$ have equal
coefficients. Indeed, moving
$O_i$ past $X_k^\dagger$ gives $-q^{1/2}$ for $i=k$ and
$-q^{-1/2}$ for $i\ne k$, by $\bar Q_i^2=0$ and
\eqref{eq:superchord-1}, respectively. These factors cancel in
$B_-B_+=B_+B_-$. Each term of $B_0$ contains one $O$ annihilator
and one $X$ creator, so $B_0B_\pm=B_\pm^2=0$ by nilpotency.
It follows that
\[
 BB_-=BB_+=B_+B_-,\qquad BB_0=-2B_+B_- ,
\]
where the last equality uses $B^2=0$. Thus the three contributions
in \eqref{eq:cr4pt-lr-levels} occur in the ratio $1:-2:1$ before
weighting by $z$, giving a double zero $(1-z)^2$ at $z=1$.

To evaluate $B_+B_-$, recall that the letters on each side of $V$
alternate. Closing an outermost $O$ away from $V$ would expose
an $X$ at that end, where $B_+$ must create another $X$.
The only surviving contractions therefore remove the two $O$
chords adjacent to $V$. When each annihilator acts on its own
side, $O_R$ contributes $q^{n+1/2}$ and $O_L$ contributes $q^m$.
Exchanging the contractions reverses the fermionic sign and
makes each chord cross $V$ once. By \eqref{eq:OXL-2} and
\eqref{eq:OXR-2}, the two contributions sum to
\[
 B_+B_-|S^+_{m,n}\rangle
 =q^{m+n+1/2}(1-q^{2\Delta_V})|S^-_{m,n}\rangle
 =C_{\Delta_V}q^M|S^-_{m,n}\rangle .
\]
Combining the two steps, we obtain the fixed-level identity
\begin{equation}\label{eq:cr4pt-lr-mixed-seed}
 A^\dagger z^{\widehat N/2}B|S^+_{m,n}\rangle
 =-C_{\Delta_V}(1-z)^2(qz)^M|S^-_{m,n}\rangle .
\end{equation}
The resulting seed has the same level $M$, so the overlap vanishes
unless the two seeds have equal total levels. The factor $q^M$
from the two contractions changes the weight of each level from
$q^{2\Delta_W M}$ to $q^{2(\Delta_W+1/2)M}$. This accounts for
the shift $u=\Delta_W+\tfrac12$ in the $6j$-symbol.

We can now evaluate the overlap entirely in the $XX$ basis.
For left and right angles $\xi,\psi$, respectively, write
\[
 h_m(\xi)=\frac{H_m(\cos\xi;q^2)}{\sqrt{(q^2;q^2)_m}},\qquad
 p_n(\psi\mid\xi)=
 \frac{P_n(\cos\psi\mid\rho e^{i\xi},\rho e^{-i\xi};q^2)}
      {\sqrt{(\rho^2,q^2;q^2)_n}},\qquad \rho=q^{2D}.
\]
The change of basis \eqref{eq:mn-state-def} preserves $M$.
Applying the polynomial identity \eqref{eq:to-prove-factor2} with
$x=\cos\xi$ and $y=\cos\psi$ gives the seed coefficients
$\sqrt{C_{\Delta_V}}\,h_m(\xi)p_n(\psi\mid\xi)$ in this orthonormal
basis.
The angles read from left to right are $(\chi_-,\theta)$ on the
bra and $(\varphi,\chi_-)$ on the ket. Thus
\begin{equation}\label{eq:cr4pt-lr-sums}
 \begin{aligned}
 \mathcal F^{(LR)}_{j,--}
 &=-C_{\Delta_V}^2(1-z)^2
 \left[\sum_{m\ge0}q^{2um}h_m(\chi_-)h_m(\varphi)\right]\\
 &\qquad{}\times
 \left[\sum_{n\ge0}q^{2un}p_n(\theta\mid\chi_-)
                              p_n(\chi_-\mid\varphi)\right].
 \end{aligned}
\end{equation}
The $q$-Hermite Poisson kernel gives $\gamma_u(\chi_-,\varphi)^2$
for the first sum. The second sum supplies the $6j$-symbol and
the remaining vertex factors. Indeed, in the normalization of
\eqref{eq:cr4pt-half-kernel}, the bilinear identity for
Al-Salam--Chihara polynomials~\cite{Berkooz:2018jqr,xu2024chord} reads
\begin{equation}\label{eq:cr4pt-lr-bilinear}
 \mathcal K^{(LR)}_{st}(D,u)
 =\gamma_u(\chi_s,\varphi)^2
 \sum_{n\ge0}q^{2un}p_n(\theta\mid\chi_s)p_n(\chi_t\mid\varphi).
\end{equation}
The two sums in \eqref{eq:cr4pt-lr-sums} therefore give
$\mathcal K^{(LR)}_{--}(D,\Delta_W+\tfrac12)$. Charge conjugation
exchanges $X$ and $O$ and sends $j\to-j$, completing the derivation
of the first line of \eqref{eq:cr4pt-lr-result}. As a check, the
kernel stays finite as $\Delta_W\to0^+$. The double zero then
reproduces the vanishing overlap of the left and right half-BPS states.

For $\mathcal F^{(LL)}_{j,s\bar s}$ the seed orientations are
again opposite. Replacing the ket angles $(\varphi,\chi_s)$ by
$(\chi_{\bar s},\varphi)$ in the two sums gives \eqref{eq:cr4pt-mixed}.

\subsection{Deriving \texorpdfstring{$\mathcal{F}^{(LR)}_{j,s\bar s}(\Delta_V,\Delta_W|\theta,\varphi)$}{F (LR, opposite branches)}}
\label{app:cr4pt-lr-opposite}

We now derive the second line of \eqref{eq:cr4pt-lr-result}.
For $\mathcal F^{(LR)}_{j,-+}$ both states are $Q_LQ_R$
descendants of $XX$ seeds. Only the bra obeys the left BPS
condition. This suffices for the factorization of the overlap
in \eqref{eq:to-prove-AA}. Indeed, the two terms in
$\widetilde A$ map a bosonic seed into orthogonal fermion--fermion
and boson--boson sectors, respectively. The term proportional to
$h_L$ annihilates the bra seed, so only the first sector contributes.

With the notation of \eqref{eq:cr4pt-lr-sums}, set
\[
 h_m=h_m(\chi_-),\qquad h'_m=h_m(\varphi),\qquad
 p_n=p_n(\theta\mid\chi_-),\qquad p'_n=p_n(\chi_+\mid\varphi).
\]
With $z=q^{2\Delta_W}$, the two sums in the auxiliary inner product give
\begin{equation}
 \mathcal F^{(LR)}_{j,-+}=C_{\Delta_V}L(z)R(z),\qquad
 L(z)=\sum_{m\ge0}z^m w_m^{(L)}(h,h'),\qquad
 R(z)=\sum_{n\ge0}z^n w_n^{(R)}(p,p').
\end{equation}
To isolate the two kernels, define
\[
 P(z)=\sum_{m\ge0}z^m h_m h'_m,\qquad
 T(z)=\sum_{n\ge0}z^n p_n p'_n .
\]
The Poisson kernel and \eqref{eq:cr4pt-lr-bilinear} give
$P(q^{2u})T(q^{2u})=\mathcal K^{(LR)}_{-+}(D,u)$.

The two right polynomials now have different parameters. Adding
their three-term recurrences as in Appendix~\ref{app:cr4pt-ll}
therefore gives
\begin{equation}
 \begin{aligned}
 &\sum_{n\ge1}z^n r_n(p_{n-1}p'_n+p_np'_{n-1})\\
 &\qquad=\frac{2z}{1+z}\big[(\cos\theta+\cos\chi_+)T(z)
 -\rho(\cos\chi_-+\cos\varphi)T(q^2z)\big].
 \end{aligned}
\end{equation}
The $q$-Hermite recurrence gives the left off-diagonal sum
$2z(\cos\chi_-+\cos\varphi)P(z)/(1+z)$. Adding the diagonal terms
of \eqref{eq:G-expression} and writing $a_L=q^{(j-1)/2}$,
$a_R=qa_L$ and $\mathcal B(w,\psi)=1+2w\cos\psi+w^2$, we find
\begin{equation}
 \begin{aligned}
 q^{1/4}L(z)&=\frac{\mathcal B(a_Lz,\varphi)}{a_L(1+z)}P(z),\\
 q^{1/4}R(z)&=\frac{a_R}{1+z}
 \big[\mathcal B(z/a_R,\theta)T(z)
 -q^{2\Delta_V}\mathcal B(z/a_L,\varphi)T(q^2z)\big].
 \end{aligned}
\end{equation}
To combine $T(q^2z)$ with the left sum, we use the product
formula for $P(z)=\gamma_{\Delta_W}(\chi_-,\varphi)^2$ in
\eqref{eq:continuum-vertex}. Removing the first factor of each
$q$-Pochhammer symbol gives
\[
 \mathcal B(a_Lz,\varphi)\mathcal B(z/a_L,\varphi)P(z)
 =(1-z^2)(1-q^2z^2)P(q^2z).
\]
Thus the two products give kernels at $u=\Delta_W$ and
$u=\Delta_W+1$. Identifying $\mathcal B(a_Lz,\varphi)=b_-(\varphi)$
and $\mathcal B(z/a_R,\theta)=b_+(\theta)$ gives the second line
of \eqref{eq:cr4pt-lr-result} for $s=-1$. Charge conjugation
gives the result for $s=+1$.

\section{Decomposing a two-particle sector into one-particle representations}
\label{app:example-decompose}

We give the details of the two-particle decomposition
\eqref{eq:mpchord-fusion} for the ordered pair $V,W$ at fixed $j$.
We first verify the one-particle action and construct the primary
with a single interior $X$. We then derive the expansion
\eqref{eq:mpseed-expansion}--\eqref{eq:mpseed-coefficients} and
show how to separate two primaries of identical weights.

Let $P_{\leq k}$ be the orthogonal projector onto $F_k$. Since
$F_k$ is invariant under both the creators and their adjoints,
$P_{\leq k}$ commutes with all boundary operators. We can therefore
pass from the full two-particle space to the quotient by the map
\begin{equation}
 \Upsilon_k:\mathcal H^{\mathrm{open}}_{VW}\longrightarrow F_k/F_{k-1},
 \qquad \Upsilon_k\psi=[P_{\le k}\psi]_k ,
 \qquad [\eta]_k:=\eta+F_{k-1}.
 \label{eq:mpchord-intertwiner}
\end{equation}
On $F_k$ this is the quotient map, and its restriction to
$F_k\ominus F_{k-1}$ is unitary for the quotient inner product.
For $A=X,O$ and $s=L,R$, let $A_{s,k}$ and $A_{s,k}^\dagger$
denote the induced operators on the quotient. Invariance of
$F_{k-1}$ makes $A_{s,k}[\eta]_k=[A_s\eta]_k$ well defined, and
similarly for the creator. Thus $\Upsilon_k$ intertwines the
boundary actions,
\begin{equation}
 \Upsilon_k A_s=A_{s,k}\Upsilon_k,\qquad
 \Upsilon_k A_s^\dagger=A_{s,k}^\dagger\Upsilon_k .
 \label{eq:mpchord-generators}
\end{equation}

For $|w|=k$, identify $[\,|u_L\,V\,w\,W\,u_R\rangle\,]_k$ with
$|u_L\,M_w\,u_R\rangle$. The eigenvalue of $\hat n_A$ on this
word is $n_A(u_L)+\Delta_{A,w}+n_A(u_R)$, with $\Delta_{A,w}$
given in \eqref{eq:mpchord-weights}. The left creator acts on
$u_L$ alone, while the right creator passes $u_L$ and $M_w$,
acquiring the sign $(-1)^{F^{(L)}+\epsilon_w}$ in
\eqref{eq:OXR-1}. For $X_L$ the terms in \eqref{eq:OXL-2} that
delete a letter of $w$ vanish in the quotient. The two remaining
terms give
\begin{equation}
 \left.X_{L,k}\right|_w
 =q^{(\hat n_X^{(R)}-\hat n_O^{(R)}+\Delta_{X,w}-\Delta_{O,w})/2}
    X_L^{(L)}
 +(-q^{1/2})^{\hat n_{\mathrm{tot}}^{(L)}}
    (-1)^{\epsilon_w}q^{(\Delta_{X,w}+\Delta_{O,w})/2} X_L^{(R)} .
 \label{eq:mpchord-left-action}
\end{equation}
The first term counts the excess of \(X\) over \(O\) chords to the
right of the left interval. In the second term the chord crosses
\(VwW\), contributing \(q^{\Delta_V}(-q^{1/2})^k q^{\Delta_W}\).
For comparison, applying the right parity convention in
\eqref{eq:OXR-2} gives
\begin{equation}
 \begin{aligned}
 \left.X_{R,k}\right|_w
 &=(-1)^{F^{(L)}+\epsilon_w}
 q^{(\hat n_X^{(L)}-\hat n_O^{(L)}+\Delta_{X,w}-\Delta_{O,w})/2}
 X_R^{(R)}\\
 &\quad+(-1)^{F^{(R)}}(-q^{1/2})^{\hat n_{\mathrm{tot}}^{(R)}}
 q^{(\Delta_{X,w}+\Delta_{O,w})/2}X_R^{(L)} .
 \end{aligned}
\end{equation}
Exchanging $X$ and $O$ gives $O_{L,k}$ and $O_{R,k}$.

The primary $[\,|VwW\rangle\,]_k$ has the orthogonal lift
$\chi_w=(1-P_{\leq k-1})|VwW\rangle$.\footnote{This is a Gram--Schmidt
step in the chord inner product. Words with different numbers
of interior chords can overlap. For example,
$\langle XVW|VXW\rangle=q^{\Delta_V}$ in
\eqref{eq:mpchord-first-gram}. Subtracting the projection of
$|VwW\rangle$ onto $F_{k-1}$ gives the unique representative
of the same quotient class that is orthogonal to $F_{k-1}$.}
Since $\Upsilon_k$ is injective on $F_k\ominus F_{k-1}$,
\eqref{eq:mpchord-generators} implies $A_s\chi_w=0$ for
$A=X,O$ and $s=L,R$ in the original space.

At fixed weights we diagonalize the primary Gram matrix and
normalize the combinations of positive norm. Commuting the
annihilators through the exterior creators using
\eqref{eq:superchord-1} and \eqref{eq:superchord-2} reduces each
descendant inner product to the one-particle inner product times
the inner product of the primaries. Thus distinct orthonormal
primaries generate orthogonal copies.

Each copy has a one-dimensional lowest eigenspace of
$\hat n_X+\hat n_O$. A projection commuting with the superchord
algebra, including the number operators, acts as zero or the
identity on this eigenspace. Since the primary generates the copy
under boundary creation, the projection acts in the same way on
the entire copy. This proves irreducibility. Every finite word
lies in some $F_k$, so the completed direct sum exhausts the
two-particle space.

The simplest charged primary illustrates the projection in the
chord inner product. For $w=X$, set $e_L=|XVW\rangle$,
$e_I=|VXW\rangle$ and $e_R=|VWX\rangle$. In this grade $F_0$
is spanned by $e_L,e_R$. With $r_V=q^{\Delta_V}$ and
$r_W=q^{\Delta_W}$, the Gram matrix in the order $L,I,R$ is
\begin{equation}
 G=\begin{pmatrix}1&r_V&r_Vr_W\\ r_V&1&r_W\\ r_Vr_W&r_W&1\end{pmatrix}.
 \label{eq:mpchord-first-gram}
\end{equation}
The orthogonal representative of $\Upsilon_1e_I$ and its norm are
\begin{equation}
 \chi_X=(1-P_{\le0})e_I
 =e_I-\frac{r_V(1-r_W^2)e_L+r_W(1-r_V^2)e_R}{1-r_V^2r_W^2},
 \qquad
 \|\chi_X\|^2=\frac{(1-r_V^2)(1-r_W^2)}{1-r_V^2r_W^2}.
 \label{eq:mpchord-first-primary}
\end{equation}
The norm is positive for $\Delta_V,\Delta_W>0$. Orthogonality to
the two exterior descendants implies $X_L\chi_X=X_R\chi_X=0$,
and there are no $O$ chords to remove. Thus $\chi_X$ is a primary
of weights $(D+1,D)$. Exchanging $X$ and $O$ gives its charge
conjugate.

\paragraph{Seeds with three unpaired $X$ chords.}
Extending the notation of Section~\ref{sec:bps-spectrum}, write
\[
 |S_{n_L,m,n_R}\rangle
 =|n_L,XX,m,XX,n_R,XX,j\rangle .
\]
Here $n_L,m,n_R$ count $XO$ pairs to the left of $V$, between
$V$ and $W$, and to the right of $W$, respectively. Each
interval also contains an unpaired $X$, so
$\hat n_X-\hat n_O=3$ on these states. An alternating word
can have at most one more $X$ than $O$. Thus every word in
this eigenspace must begin and end with $X$ in all three
intervals. In particular, the only possible interior words are
\[
 w_n=(XO)^n X,\qquad k=|w_n|=2n+1,\qquad
 (\Delta_{X,w_n},\Delta_{O,w_n})=(D+n+1,D+n),\qquad
 \epsilon_{w_n}=1,
\]
where $D=\Delta_V+\Delta_W$ as in \eqref{eq:mpchord-weights}.

The seed associated with $w_n$ has an extra $X$ on each side.
Since the projection commutes
with the boundary creators by \eqref{eq:mpchord-generators},
\begin{equation}
 \begin{aligned}
 |\sigma_n\rangle
 &=(1-P_{\le 2n})|S_{0,n,0}\rangle
   =X_R^\dagger X_L^\dagger\chi_{w_n},\\
 |S^{(n)}_{n_L,n_R}\rangle
 &=(X_L^\dagger O_L^\dagger)^{n_L}
   (X_R^\dagger O_R^\dagger)^{n_R}|\sigma_n\rangle .
 \end{aligned}
 \label{eq:mpseed-construction}
\end{equation}
After $X_L^\dagger$ acts on the odd primary, the word has
even parity, so $X_R^\dagger$ appends the last $X$ with a plus
sign. For $n=0$, adding the exterior $X$'s kills both subtraction
terms in $\chi_X$ in \eqref{eq:mpchord-first-primary}, leaving
$|\sigma_0\rangle=|S_{0,0,0}\rangle=|XVXWX\rangle$.

\paragraph{One-particle expansion.}
The intertwiner \eqref{eq:mpchord-intertwiner} identifies each
projected seed with a one-particle word,
\[
 \Upsilon_{2n+1}|S^{(n)}_{n_L,n_R}\rangle
 = [\,|S_{n_L,n,n_R}\rangle\,]_{2n+1}
 \ \longleftrightarrow\
 |(XO)^{n_L}X\,M_{w_n}\,(XO)^{n_R}X\rangle .
\]
In the quotient, the boundary operators act on $Vw_nW$ as
on a single effective insertion $M_{w_n}$. The brackets denote
the quotient class, and $|S^{(n)}_{n_L,n_R}\rangle$ is its
unique representative orthogonal to $F_{2n}$, the span of words
with at most $2n$ interior chords. It therefore equals
$|S_{n_L,n,n_R}\rangle$ plus terms with fewer interior pairs.

Let $\mathcal S_M$ be the subspace spanned by the seeds
$|S_{n_L,m,n_R}\rangle$ with $M=n_L+m+n_R$ pairs and three
unpaired $X$'s. In the original word basis, its dimension is
the number of ways to distribute $M$ pairs among three intervals,
$\binom{M+2}{2}$.

We can count the same states by grouping the descendants
according to their primary. For each $0\leq n\leq M$, only
$\chi_{w_n}$ contributes at interior length $2n+1$. Adding
one $X$ on each side gives $|\sigma_n\rangle$, leaving $M-n$
pairs to distribute between the two exterior intervals.
Thus \eqref{eq:mpseed-construction} gives $M-n+1$ independent
descendants of this single primary in $\mathcal S_M$.
The change of basis is triangular in the number of interior
pairs, and the boundary creators preserve each
$F_{2n+1}\ominus F_{2n}$. We therefore obtain the orthogonal
direct sum
\[
 \mathcal S_M
 =\bigoplus_{n=0}^{M}
 \operatorname{span}\bigl\{|S^{(n)}_{a,b}\rangle:\ a+b=M-n\bigr\},
 \qquad
 \dim\mathcal S_M=\sum_{n=0}^M(M-n+1)=\binom{M+2}{2}.
\]

The parameters $\rho_V=q r_V^2$, $\rho_W=q r_W^2$ and
$\rho_n=\rho_V\rho_W q^{2n}=q^{\Delta_{X,w_n}+\Delta_{O,w_n}+1}$
in \eqref{eq:mpseed-coefficients} are the lowering parameters
of \eqref{eq:mD-def} for $V$, $W$ and $M_{w_n}$, respectively.
Since exterior pair creation commutes with the projections,
it suffices to derive \eqref{eq:mpseed-expansion} for $n_L=n_R=0$.

To derive \eqref{eq:mpseed-coefficients}, set
$B_L=\sqrt q\,O_LX_L$, $B_R=\sqrt q\,O_RX_R$, and
$b_h=1-q^{2h}$. After an $X$ is deleted, only that interval
can lose an $O$ without violating alternation. For $h\geq1$,
the two ways to close the $X$ in an interval with $h$ pairs
give a combined local coefficient $q^{-1/2}b_h$ for $O_LX_L$.
Each of the two chords crosses every letter and matter
insertion on the way to that interval. For example, crossing
the left interval and $V$ gives
$q^{2n_L+1}q^{2\Delta_V}=q^{2n_L}\rho_V$. Thus
\eqref{eq:OXL-2} gives
\[
 \begin{aligned}
 B_L|S_{n_L,m,n_R}\rangle
 &=b_{n_L}|S_{n_L-1,m,n_R}\rangle
   +\rho_V q^{2n_L} b_m|S_{n_L,m-1,n_R}\rangle\\
 &\quad+\rho_m q^{2n_L}b_{n_R}|S_{n_L,m,n_R-1}\rangle .
 \end{aligned}
\]
Terms with a negative index vanish. Equation~\eqref{eq:OXR-2}
gives the reflected rule for $B_R$, with $n_L$ and $n_R$
interchanged and $\rho_V$ and $\rho_W$ exchanged.

Projecting onto $F_{2n+1}\ominus F_{2n}$ at $m=n$ removes
the middle term, since it has only $2n-1$ interior letters.
The two surviving terms give the one-particle action
\[
 \begin{aligned}
 B_L|S^{(n)}_{p,s}\rangle
 &=b_p|S^{(n)}_{p-1,s}\rangle
   +\rho_n q^{2p}b_s|S^{(n)}_{p,s-1}\rangle,\\
 B_R|S^{(n)}_{p,s}\rangle
 &=\rho_n q^{2s}b_p|S^{(n)}_{p-1,s}\rangle
   +b_s|S^{(n)}_{p,s-1}\rangle .
 \end{aligned}
\]
Applying $B_L$ and $B_R$ to the expansion of
$|S_{0,n+p+s+1,0}\rangle$ and matching the coefficient of
$|S^{(n)}_{p,s}\rangle$ gives
\begin{align}
 \rho_V b_{n+p+s+1} C_{n,p,s}
 &=b_{p+1}C_{n,p+1,s}
   +\rho_n q^{2p} b_{s+1} C_{n,p,s+1},
 \label{eq:mpseed-Crec-L}\\
 \rho_W b_{n+p+s+1} C_{n,p,s}
 &=\rho_n q^{2s} b_{p+1} C_{n,p+1,s}
   +b_{s+1} C_{n,p,s+1}.
 \label{eq:mpseed-Crec-R}
\end{align}
The determinant is
$b_{p+1}b_{s+1}(1-\rho_n^2 q^{2(p+s)})>0$.
Solving for $C_{n,p+1,s}$ gives
\[
 \frac{C_{n,p+1,s}}{C_{n,p,s}}
 =\rho_V\frac{b_{n+p+s+1}}{b_{p+1}}\,
   \frac{1-\rho_W^2q^{2(n+p)}}{1-\rho_n^2q^{2(p+s)}} .
\]
The ratio for $C_{n,p,s+1}$ follows by exchanging $p$ with $s$ and
$V$ with $W$. Iterating from $C_{n,0,0}=1$ gives
\eqref{eq:mpseed-coefficients} in either order.

\paragraph{One interior pair.}
For $m=1$ and $n_L=n_R=0$, the only lower representation
is the one generated by $\chi_X$. In the basis
$|S_{1,0,0}\rangle,|S_{0,1,0}\rangle,|S_{0,0,1}\rangle$,
the chord inner product gives
\begin{equation}
 G^{(1)}
 =\|\sigma_0\|^2 q^{-1/2}(1-q^2)
 \begin{pmatrix}
 1&\rho_V&\rho_0\\ \rho_V&1&\rho_W\\ \rho_0&\rho_W&1
 \end{pmatrix}.
 \label{eq:mpseed-first-Gram}
\end{equation}
Indeed, the first and last rows follow by moving the exterior
pair creators to the ket as $B_L/\sqrt q$ and $B_R/\sqrt q$.
For the middle entry, contracting the four $X$'s and the single
$O$ in $|XVXOXWX\rangle$ with their counterparts in the bra
gives $q(1-q^2)(1-r_V^2)(1-r_W^2)$. This agrees with
\eqref{eq:mpseed-first-Gram} since
\[
 \|\sigma_0\|^2
 = q^{3/2}(1-q^{2D})\|\chi_X\|^2
 = q^{3/2}(1-r_V^2)(1-r_W^2)
\]
by \eqref{eq:superchord-1} and \eqref{eq:mpchord-first-primary}.
The matrix in \eqref{eq:mpseed-first-Gram} thus has the same
form as \eqref{eq:mpchord-first-gram}, with the single-letter
factors $r_V,r_W$ replaced by the pair factors $\rho_V,\rho_W$.
Projecting out the two exterior descendants gives
\begin{align}
 |\sigma_1\rangle
 &=|S_{0,1,0}\rangle
 -\frac{\rho_V(1-\rho_W^2)|S_{1,0,0}\rangle
       +\rho_W(1-\rho_V^2)|S_{0,0,1}\rangle}{1-\rho_0^2},
 \label{eq:mpseed-first-lowest}\\
 \|\sigma_1\|^2
 &=\|\sigma_0\|^2 q^{-1/2}(1-q^2)
   \frac{(1-\rho_V^2)(1-\rho_W^2)}{1-\rho_0^2}>0 .
 \label{eq:mpseed-first-norm}
\end{align}
The coefficients of the subtracted terms are $C_{0,1,0}$ and
$C_{0,0,1}$, as required by \eqref{eq:mpseed-expansion}.
Thus $|S_{0,1,0}\rangle$ has components in the representations
of both $w_0=X$ and $w_1=XOX$.

\paragraph{Two primaries of equal weights.}
The preceding seeds select a unique interior word at each
allowed length. At $k=2$ the two words $XO$ and $OX$ both
give even primaries of weights $(D+1,D+1)$. We now illustrate
the additional orthogonalization in Section~\ref{sec:multiparticle}.
Let $i\le h$ label two positions in the order $L<I<R$ of
\eqref{eq:mpchord-first-gram}. Write $|i,h;XO\rangle$ for the
word with $X$ in interval $i$ and $O$ in interval $h$, in that
order, and define
\[
 |i,h;\pm\rangle
 =\frac{|i,h;XO\rangle\pm|i,h;OX\rangle}{\sqrt2}.
\]
The two signs are orthogonal by the symmetry exchanging $X$
and $O$. In each sign sector, five of the six states span the
part of $F_1$ at this grade. Only $(i,h)=(I,I)$ has both
letters in the interior. The two projected primaries are
therefore
\[
 \chi_{2,\pm}=(1-P_{\le1})|I,I;\pm\rangle
          =\frac{\chi_{XO}\pm\chi_{OX}}{\sqrt2}.
\]
To check that both survive the projection, let $G$ be the
single-letter Gram matrix \eqref{eq:mpchord-first-gram}.
Preserving the order of the two letters gives a noncrossing
pair of opposite orientations, whereas reversing the order
gives a crossing. The Gram matrices are consequently
\[
 (K_\pm)_{ih,i'h'}
 =q^{-1/2}\bigl(G_{ii'}G_{hh'}\mp q\,G_{ih'}G_{hi'}\bigr).
\]
Let $K_\pm^{(1)}$ denote the submatrix obtained by removing
the row and column for $(I,I)$. Taking the Schur complement
of this block gives
\[
 \|\chi_{2,\pm}\|^2
 =\frac{\det K_\pm}{\det K_\pm^{(1)}}
 =\frac{(1\mp q)(1-r_V^2)(1-r_W^2)
          (1\pm q r_V^2)(1\pm q r_W^2)}
        {\sqrt q\,(1\pm q r_V^2r_W^2)(1-q^2r_V^2r_W^2)} .
\]
Both squared norms are positive for $0<q<1$ and $\Delta_V,\Delta_W>0$.
Their nonzero difference equals twice the overlap of $\chi_{XO}$
and $\chi_{OX}$. Thus the projection alone leaves the two
lifts nonorthogonal. Their normalized sum and difference
generate the two orthogonal copies of
$\mathcal H^{\mathrm{open},0}_{D+1,D+1}$ in \eqref{eq:mpchord-fusion}.

\section{Schwarzian limit of the curvature moment}\label{app:berry-limit}

We derive the spectral formulas \eqref{eq:berry-JT-T} and
\eqref{eq:berry-JT-X} for the uncrossed and crossed contributions
to the second moment of the Berry curvature \eqref{eq:berry-JT}.
At fixed $|j|<1$, both contributions require the Schwarzian limit
of the DSSYK spectral densities. The crossed contribution also
requires the limit of the $6j$-symbol. We then take $|j|\to1^-$
and show that the uncrossed disk alone fixes the coefficient of
$\mathcal E_{\rm gap}^{-3}$ in \eqref{eq:berry-edge}, which reduces
to \eqref{eq:berry-edge-marginal} for $\Delta_V=\Delta_W=1$.

To evaluate the densities and vertices in \eqref{eq:continuum-zero-norm},
\eqref{eq:continuum-vertex} and \eqref{eq:half-bps-measure}, we set
$\theta=\pi-\epsilon k$ and $\varphi=\pi-\epsilon k'$ and take
$Q=q^2=e^{-\epsilon}\to1^-$ using
\[
 (Q^z;Q)_\infty
 =\frac{(1-Q)^{1-z}(Q;Q)_\infty}{\Gamma_Q(z)},\qquad
 \Gamma_Q(z)\longrightarrow\Gamma(z).
\]
The four denominator arguments of $\gamma_u(\chi_s,\theta)^2$
are $Q^{u\pm\eta_s\pm ik}$. We use $\Gamma(u\pm\eta_s\pm ik)$
to denote the product over all independent choices of signs.
Using \eqref{eq:zero-BPS-norm} and writing
$\mathcal A_j=\Gamma\bigl(\tfrac{1\pm j}{2}\bigr)$, we obtain
\begin{equation}\label{eq:berry-densities}
 \begin{aligned}
 \frac{Z_j}{\epsilon}\mu_0(\theta)
 &\longrightarrow \rho_0(k)=\frac{\mathcal A_j}{2\pi\Gamma(\pm 2ik)},\\
 \frac{\gamma_u(\chi_s,\theta)^2}{Z_j\epsilon^{2u-2}}
 &\longrightarrow v_{u,s}(k)=
 \frac{\Gamma(u\pm\eta_s\pm ik)}{\mathcal A_j\Gamma(2u)},\\
 \epsilon^{-2a}\mu_a^{(s)}(\theta)
 &\longrightarrow \rho_a^{(s)}(k)=\rho_0(k)\,v_{a+1/2,s}(k).
 \end{aligned}
\end{equation}
Together with $|\dd\theta|=\epsilon\,\dd k$ and
$1-q^{2a}\sim\epsilon a$, these limits give \eqref{eq:berry-JT-T}.

For the crossed disk we first take $u>\max(\eta_s,\eta_t)$.
Set $D=\Delta_V+\tfrac12$ and write $p_n(k,\eta)$ for the
normalized polynomial \eqref{eq:pn-def} at $\theta=\pi-\epsilon k$
with parameters $-Q^{D\pm\eta}$. In these variables the bilinear
identity \eqref{eq:cr4pt-lr-bilinear} becomes
\begin{equation}\label{eq:berry-asc}
 \mathcal K^{(LR)}_{st}(D,u)
 =\gamma_u(\chi_s,\varphi)^2
 \sum_{n\ge0}Q^{un}p_n(k,\eta_s)p_n(i\eta_t,ik').
\end{equation}
The second polynomial exchanges the BPS and finite-energy angles.
For $\epsilon n\to y>0$, the Al-Salam--Chihara generating function
\cite{koekoek1996askeyscheme} yields
\begin{equation}\label{eq:berry-plimit}
 \begin{aligned}
 (-1)^n\epsilon^{\Delta_V}\sqrt{\Gamma(2D)}\,p_n(k,\eta)
 &\longrightarrow U_D(y;k,\eta),\\
 U_D(y;k,\eta)&=(1-e^{-y})^{\Delta_V} e^{-iky}
 {}_2F_1(D+ik+\eta,D+ik-\eta;2D;1-e^{-y}).
 \end{aligned}
\end{equation}

By \eqref{eq:sch-scaling}, $y$ is the length $l_R$. The sum in
\eqref{eq:berry-asc} therefore gives the overlap
\[
 \mathcal I_{st}(D,u)\equiv
 \int_0^\infty e^{-uy}U_D(y;k,\eta_s)U_D(y;i\eta_t,ik')\,\dd y .
\]
Substituting $v_{u,s}(k')$ from \eqref{eq:berry-densities} and using
the reflection formula $\mathcal A_j^{-1}=\cos(\pi j/2)/\pi$, we find
\begin{equation}\label{eq:berry-JT-kernel}
 \frac{\mathcal K^{(LR)}_{st}(D,u)}
 {Z_j\epsilon^{2u-2D-2}}
 \longrightarrow
 \kappa_{st}(D,u)\equiv
 \frac{\cos(\pi j/2)\,\Gamma(u\pm\eta_s\pm ik')}
 {\pi\,\Gamma(2D)\Gamma(2u)}\,\mathcal I_{st}(D,u).
\end{equation}
Dividing out the vertex ratio in \eqref{eq:cr4pt-half-kernel}
cancels $\Gamma(2u)$ and gives the Schwarzian limit of the $6j$-symbol,
\begin{equation}\label{eq:berry-six-j-limit}
 \begin{aligned}
 \frac{\epsilon^2}{Z_j}
 \left\{\begin{matrix}
 D & \chi_s & \theta\\
 u & \chi_t & \varphi
 \end{matrix}\right\}_{q^2}
 &\longrightarrow
 \frac{\cos(\pi j/2)}{\pi\,\Gamma(2D)^2}\,\mathcal I_{st}(D,u)\\
 &\quad{}\times\left[
 \Gamma(D\pm\eta_s\pm ik)\,\Gamma(D\pm\eta_t\pm ik')
 \frac{\Gamma(u\pm\eta_s\pm ik')}{\Gamma(u\pm\eta_t\pm ik)}
 \right]^{1/2}.
 \end{aligned}
\end{equation}

In \eqref{eq:cr4pt-lr-result} we use $C_{\Delta_V}\sim\epsilon\Delta_V$
and $\epsilon^{-2}b_s(\pi-\epsilon k)\to k^2+(\Delta_W-\eta_s)^2$.
For $t=-s$, the factor $k'^2+(\Delta_W-\eta_s)^2$ shifts
$\Gamma(\Delta_W-\eta_s\pm ik')$ to $\Gamma(1+\Delta_W-\eta_s\pm ik')$.
Since $\eta_s+\eta_{-s}=\tfrac12$, both branch choices then share
the same Gamma product. Including the sign $-st$ in \eqref{eq:berry-otoc},
we obtain
\begin{equation}\label{eq:berry-LRscale}
 \frac{-st\,\mathcal F^{(LR)}_{j,st}(\Delta_V,\Delta_W|\theta,\varphi)}
 {Z_j\epsilon^{2\Delta_W-2\Delta_V+2}}\longrightarrow\mathcal B_{st}(k,k'),
\end{equation}
where
\begin{equation}\label{eq:berry-JT-B}
 \begin{aligned}
 &\mathcal B_{st}(k,k')
 =\frac{\cos(\pi j/2)\,\Gamma(\Delta_W+\tfrac12\pm\eta_t\pm ik')}
 {8\pi\,\Gamma(2\Delta_V)\Gamma(2\Delta_W)}\\
 &\qquad{}\times
 \begin{cases}
 2\Delta_V\Delta_W\,\mathcal I_{ss}(D,\Delta_W+\tfrac12), & t=s,\\[4pt]
 \begin{aligned}
 &\big[k^2+(\Delta_W-\eta_t)^2\big]\,\mathcal I_{st}(D,\Delta_W)\\
 &\quad{}-\big[k'^2+(\Delta_W+\eta_s)^2\big]\,\mathcal I_{st}(D,\Delta_W+1),
 \end{aligned} & t=-s .
 \end{cases}
 \end{aligned}
\end{equation}
Since $B_{\pm j}/Z_j\to1$ and $q^{2\Delta_V\Delta_W}\to1$, this gives
\eqref{eq:berry-JT-X}.

For $t=-s$, the integral $\mathcal I_{st}(D,\Delta_W)$ requires
analytic continuation when $\Delta_W\leq\eta_t$. We subtract
the growing term $e^{\eta_t y}(1-e^{-y})^{\Delta_V}
\Gamma(2D)\Gamma(2\eta_t)/\Gamma(D+\eta_t\pm ik')$ from
$U_D(y;i\eta_t,ik')$. The remaining integral converges for all
$u>0$. We add the subtracted term back using Gauss summation
with $z=u-\eta_t$,
\[
 \int_0^\infty e^{-zy}(1-e^{-y})^{\Delta_V} U_D(y;k,\eta_s)\,\dd y
 =\frac{\Gamma(2D)\Gamma(z\pm ik)}
 {\Gamma(D+z\pm\eta_s)},\qquad \operatorname{Re}z>0 .
\]
At $u=\Delta_W$, the factor $k^2+z^2$ in \eqref{eq:berry-JT-B}
shifts $\Gamma(z\pm ik)$ to $\Gamma(1+z\pm ik)$, cancelling the
remaining threshold pole.

Finally, let $j\to1^-$ and set $\delta=\eta_-=\sqrt{\mathcal E_{\rm gap}}$.
For $k=\delta x$ and fixed $a>0$, \eqref{eq:berry-densities} gives
$\mathcal A_j\sim1/(2\delta)$, $\rho_0(k)\sim k^2/(\pi\delta)$ and
$a\,\rho_a^{(+)}(k)\sim k^2\mathcal V(a)/\pi$. Thus
\begin{equation}\label{eq:berry-edge-T}
 \mathcal T^{\rm JT}_j
 \sim\frac{\mathcal V(\Delta_V)\mathcal V(\Delta_W)}{\pi\delta^6}
 \int_0^\infty\frac{x^2\,\dd x}{(1+x^2)^5}
 =\frac{5\,\mathcal V(\Delta_V)\mathcal V(\Delta_W)}{256\,\delta^6}.
\end{equation}

In the crossed disk the two intermediate energies vary independently.
Only the $(++)$ term in \eqref{eq:berry-JT-X} allows both to approach
the BPS bound as $j\to1^-$. The other three terms are subleading
because the $-$ branch remains gapped.\footnote{Split each energy
integral at any fixed $0<\Lambda<1/4$. For $j$ sufficiently close
to one, $\mathcal E_+(0)=\delta^2<\Lambda<\mathcal E_-(0)$.
The parts of \eqref{eq:berry-JT-T} below and above $\Lambda$ obey
$\mathcal T_{<}=O(\delta^{-6})$ and $\mathcal T_{>}=O(\delta)$.
The first estimate follows from \eqref{eq:berry-edge-T}. Above
$\Lambda$ the integral stays finite after extracting the factor
$\mathcal A_j^{-1}=O(\delta)$ from $1/\rho_0(k)$.
By Cauchy--Schwarz in \eqref{eq:berry-orderings}, the crossed
contribution with one energy on either side of $\Lambda$ is at most
$O(\sqrt{\mathcal T_{<}\mathcal T_{>}})=O(\delta^{-5/2})$,
and the part with both energies above $\Lambda$ is bounded by
$\mathcal T_{>}$.}

To compare with \eqref{eq:berry-JT-T-factors}, write $a=\Delta_V$
and $b=\Delta_W$. Let $\{6j\}_{++}(k,k')$ denote the limit in
\eqref{eq:berry-six-j-limit}, including the normalization
$\epsilon^2/Z_j$, for $s=t=+$, $D=a+\tfrac12$ and $u=b+\tfrac12$.
Using \eqref{eq:berry-densities} to express the vertex ratio in
\eqref{eq:cr4pt-half-kernel} in terms of the half-BPS densities gives
\[
 \mathcal B_{++}(k,k')
 =(ab)^2
 \left[\frac{\rho_b^{(+)}(k)\rho_b^{(+)}(k')}
             {\rho_a^{(+)}(k)\rho_a^{(+)}(k')}\right]^{1/2}
 \{6j\}_{++}(k,k').
\]
Each positive-energy segment lies between a $V$ and a $W$ insertion.
Substituting into \eqref{eq:berry-JT-X}, we see that each segment
carries the geometric mean of their two-point spectral weights,
\begin{equation}\label{eq:berry-JT-X-factors}
 \begin{aligned}
 \mathcal X^{\rm JT}_{j,++}
 &=ab\int_0^\infty\!\!\int_0^\infty
 \underbrace{\frac{\sqrt{ab\,\rho_a^{(+)}(k)\rho_b^{(+)}(k)}}
                  {\mathcal E_+(k)}\,\dd k}_{\text{spectral weight at }k}\quad
 \underbrace{\frac{\sqrt{ab\,\rho_a^{(+)}(k')\rho_b^{(+)}(k')}}
                  {\mathcal E_+(k')}\,\dd k'}_{\text{spectral weight at }k'}\\
 &\qquad{}\times
 \underbrace{\frac{1}{\mathcal E_+(k)^2\mathcal E_+(k')^2}}
            _{\text{two }R^2\text{ factors}}\quad
 \underbrace{\{6j\}_{++}(k,k')}_{\text{normalized }6j\text{-symbol}} .
 \end{aligned}
\end{equation}
Setting $k=\delta x$ and $k'=\delta x'$, we find
\[
 \frac{\sqrt{ab\,\rho_a^{(+)}(k)\rho_b^{(+)}(k)}}
      {\mathcal E_+(k)}\,\dd k
 \sim \delta\,\frac{\sqrt{\mathcal V(a)\mathcal V(b)}}{\pi}
       \frac{x^2\,\dd x}{1+x^2},
 \qquad
 \frac{1}{\mathcal E_+(k)^2\mathcal E_+(k')^2}
 =\frac{\delta^{-8}}{(1+x^2)^2(1+x'^2)^2}.
\]
Each spectral weight supplies a factor of $\sqrt{\mathcal E_{\rm gap}}$,
while the two factors of $R^2$ supply $\mathcal E_{\rm gap}^{-4}$.
Together they give the same $\mathcal E_{\rm gap}^{-3}$ dependence
as in the uncrossed disk.

It remains to determine the threshold behavior of the normalized
$6j$-symbol. In \eqref{eq:berry-otoc} the two half-BPS projectors
and the disk normalization give $Z_j/B_{-j}^2\sim 1/Z_j$, the same
factor that appears in the uncrossed disk \eqref{eq:berry-toc}.
Relative to the neutral sector, \eqref{eq:zero-BPS-norm} gives
\[
 \lim_{\epsilon\to0^+}\frac{Z_0}{Z_j}
 =\frac{\mathcal A_0}{\mathcal A_j}
 =\cos(\pi j/2)=\sin(2\pi\delta)\sim2\pi\delta .
\]
In \eqref{eq:berry-JT-T-factors} this cosine is absorbed into
$1/\rho_0(k)$, whereas in \eqref{eq:berry-JT-X-factors} it appears
in the $6j$-symbol \eqref{eq:berry-six-j-limit}.
The Gamma functions and the length integral have finite, nonzero
limits for fixed $a,b>0$. Since $\eta_+\to\tfrac12$, we obtain
\[
 \{6j\}_{++}(\delta x,\delta x')
 \sim \delta\,\frac{\Gamma(a)^4}{2\Gamma(2a)^2}\,
 \mathcal I_\star(a,b).
\]
Here $\mathcal I_\star$ is the limiting length integral
$\mathcal I_{++}(a+\tfrac12,b+\tfrac12)$. With $r=e^{-y}$ it becomes
\[
 \mathcal I_\star(a,b)=\int_0^1 r^{b-1}(1-r)^{2a}
 {}_2F_1(a,a+1;2a+1;1-r)\,{}_2F_1(a,a;2a+1;1-r)\,\dd r .
\]
The $6j$-symbol thus supplies one more factor of
$\delta=\sqrt{\mathcal E_{\rm gap}}$, reducing the divergence of
the crossed contribution to $\mathcal E_{\rm gap}^{-5/2}$.
At leading order the $6j$-symbol is independent of $x,x'$, so the
two integrals in \eqref{eq:berry-JT-X-factors} factorize.\footnote{For
both energies below a fixed $0<\Lambda<1/4$, the length integrand
is bounded by a constant times $(1+y)e^{-by}$. Both densities
vanish quadratically at threshold, so each rescaled momentum
integral is dominated by a constant times $x^2/(1+x^2)^3$.}
Using $\int_0^\infty x^2(1+x^2)^{-3}\,\dd x=\pi/16$ for each, we find
\begin{equation}\label{eq:berry-edge-X}
 \mathcal X^{\rm JT}_j
 \sim \mathcal X^{\rm JT}_{j,++}
 \sim \frac{\mathcal V(a)\mathcal V(b)}{128\,\delta^5}\,
 \mathcal C_{\rm X}(a,b),\qquad
 \mathcal C_{\rm X}(a,b)=
 \frac{ab\,\Gamma(a)^4}{4\,\Gamma(2a)^2}\,\mathcal I_\star(a,b).
\end{equation}

To make the symmetry under exchange of the two insertions explicit, we
use Euler's integral to take the Mellin transform of the second
hypergeometric function. For $0<\operatorname{Re}z<a$,
\[
 \int_0^\infty r^{z-1}{}_2F_1(a,a;2a+1;1-r)\,\dd r
 =\frac{\Gamma(2a+1)\Gamma(z)\Gamma(1+z)\Gamma(a-z)^2}
 {\Gamma(a)^2\Gamma(a+1)^2}.
\]
Inserting the inverse transform into $\mathcal I_\star$ and
evaluating the remaining $r$ integral by Gauss summation gives
\begin{equation}\label{eq:berry-crossed-coefficient}
 \mathcal C_{\rm X}(a,b)
 =ab\int_{c-i\infty}^{c+i\infty}\frac{\dd z}{2\pi i}\,
 \frac{\Gamma(z)\Gamma(1+z)\Gamma(a-z)^2\Gamma(b-z)^2}
 {\Gamma(a+b-z)\Gamma(1+a+b-z)},\qquad 0<c<\min(a,b).
\end{equation}
For $a=b=1$ the integrand reduces to
$\pi^2 z/[\sin^2(\pi z)(1-z)^2(2-z)]$. Closing the contour
to the left gives
$\mathcal C_{\rm X}(1,1)=2\sum_{n=1}^\infty
[n^{-3}-n^{-2}+(n+1)^{-2}]=2[\zeta(3)-1]$, so
\begin{equation}\label{eq:berry-edge-X-marginal}
 \mathcal X^{\rm JT}_j(1,1)
 \sim\frac{\zeta(3)-1}{64\,\mathcal E_{\rm gap}^{5/2}} .
\end{equation}
For all fixed $a,b>0$, the crossed term is suppressed by one
power of $\delta$ relative to \eqref{eq:berry-edge-T}. Substituting
both terms into \eqref{eq:berry-JT} gives \eqref{eq:berry-edge}.

\bibliographystyle{JHEP}
\bibliography{ref.bib}

\end{document}